\documentclass[a4paper,11pt]{article}
\pdfoutput=1
\usepackage{amsmath,amssymb,graphicx}
\usepackage[numbers,sort&compress]{natbib}
\usepackage[colorlinks=true,allcolors=blue,linktocpage=true,pdfa=true]{hyperref}

\makeatletter
\newcommand\acknowledgments{\section*{Acknowledgments}}
\renewcommand{\abstract}[1]{\gdef\@abstract{#1}}
\newtoks\auth@toks
\renewcommand{\author}[2][]{%
  \if!#1!%
    \auth@toks=\expandafter{\the\auth@toks#2\ }%
  \else
    \auth@toks=\expandafter{\the\auth@toks#2$^{#1}$\ }%
  \fi
}

\newtoks\affil@toks
\newcommand{\affiliation}[2][]{%
  \if!#1!%
    \affil@toks=\expandafter{\the\affil@toks{\item[]#2}}%
  \else
    \affil@toks=\expandafter{\the\affil@toks{\item[$^{#1}$]#2}}%
  \fi
}

\newtoks\email@toks\newcounter{email@counter}%
\newcommand{\emailAdd}[1]{%
\ifnum\theemail@counter>0\email@toks=\expandafter{\the\email@toks, \@email{#1}}%
\else\email@toks=\expandafter{\the\email@toks\@email{#1}}%
\fi\stepcounter{email@counter}}
\newcommand{\@email}[1]{\href{mailto:#1}{\tt #1}}

\renewcommand{\maketitle}{%
  \pagestyle{empty}\thispagestyle{titlepage}\setcounter{page}{0}
  \null\par\smallskip
  \vskip3pt plus 2pt minus 1pt
  \vskip21pt plus0.4fil minus15pt
  {\LARGE\flushleft\sffamily\bfseries\@title\par}
  \vskip23pt plus0.06fil minus13pt
  \hrule height 1.5pt
  \vskip23pt plus0.06fil minus13pt
  {\bfseries\raggedright\sffamily\the\auth@toks\par}
  \vskip5pt plus4pt minus4pt
  \begin{list}{}{%
    \setlength{\leftmargin}{0.28cm}%
    \setlength{\labelsep}{0pt}%
    \setlength{\itemsep}{-3pt}%
    \setlength{\topsep}{-\parskip}}
    \itshape\small\the\affil@toks
  \end{list}
  \vskip3pt plus3pt
  \noindent\hspace{0.28cm}\begin{minipage}[l]{.9\textwidth}
    \begin{flushleft}
      \textit{E-mail:} \the\email@toks
    \end{flushleft}
  \end{minipage}
  \vskip16pt plus9pt minus10pt\filbreak
  \noindent{\renewcommand\baselinestretch{.9}\textsc{Abstract:}}\ \@abstract
  \vskip16pt plus9pt minus13pt
  \newpage
  \pagestyle{myplain}\pagenumbering{roman}\hrule
  \tableofcontents
  \bigskip\medskip\hrule\bigskip\bigskip
  \setcounter{footnote}{0}
  \pagestyle{myplain}\pagenumbering{arabic}
}

\renewcommand{\baselinestretch}{1.1}\normalsize
\divide\@tempdima\baselineskip
\@tempcnta=\@tempdima
\skip\@mpfootins = \skip\footins
\renewcommand{\@dotsep}{10000}

\newcommand\ps@myplain{
\pagenumbering{arabic}
\renewcommand\@oddfoot{\hfill-- \thepage\ --\hfill}
\renewcommand\@oddhead{}}
\let\ps@plain=\ps@myplain

\newcommand\ps@titlepage{\renewcommand\@oddfoot{}\renewcommand\@oddhead{}}

\numberwithin{equation}{section}

\renewcommand\section{\@startsection{section}{1}{\z@}%
                                   {-3.5ex \@plus -1.3ex \@minus -.7ex}%
                                   {2.3ex \@plus.4ex \@minus .4ex}%
                                   {\normalfont\large\bfseries}}
\renewcommand\subsection{\@startsection{subsection}{2}{\z@}%
                                   {-2.3ex\@plus -1ex \@minus -.5ex}%
                                   {1.2ex \@plus .3ex \@minus .3ex}%
                                   {\normalfont\normalsize\bfseries}}
\renewcommand\subsubsection{\@startsection{subsubsection}{3}{\z@}%
                                   {-2.3ex\@plus -1ex \@minus -.5ex}%
                                   {1ex \@plus .2ex \@minus .2ex}%
                                   {\normalfont\normalsize\bfseries}}
\renewcommand\paragraph{\@startsection{paragraph}{4}{\z@}%
                                   {1.75ex \@plus1ex \@minus.2ex}%
                                   {-1em}%
                                   {\normalfont\normalsize\bfseries}}
\renewcommand\subparagraph{\@startsection{subparagraph}{5}{\z@}%
                                   {1.75ex \@plus1ex \@minus .2ex}%
                                   {-1em}%
                                   {\normalfont\normalsize\itshape}}

\def\fnum@figure{\textbf{\figurename\nobreakspace\thefigure}}
\def\fnum@table{\textbf{\tablename\nobreakspace\thetable}}

\long\def\@makecaption#1#2{%
  \vskip\abovecaptionskip
  \sbox\@tempboxa{\small #1. #2}%
  \ifdim \wd\@tempboxa >\hsize
    \small #1. #2\par
  \else
    \global \@minipagefalse
    \hb@xt@\hsize{\hfil\box\@tempboxa\hfil}%
  \fi
  \vskip\belowcaptionskip}

\renewenvironment{thebibliography}[1]{%
\begin{oldthebibliography}{#1}%
\small%
\raggedright%
\setlength{\itemsep}{5pt plus 0.2ex minus 0.05ex}%
}%
{%
\end{oldthebibliography}%
}
\makeatother

\usepackage[T1]{fontenc}
\usepackage{lmodern}
\usepackage{amsmath,amssymb}
\hypersetup{pdftitle={We Keep, We Lose, We Gain: Scale Separation along Holographic RG Flows},pdfauthor={Steven Weilong Hsia and Ahmed Rakin Kamal}}
\usepackage[svgnames]{xcolor}
\usepackage{tikz}
\usetikzlibrary{arrows.meta}
\allowdisplaybreaks
\title{\boldmath We Keep, We Lose, We Gain: Scale Separation along Holographic RG Flows}
\author[a]{Steven Weilong Hsia}
\author[a]{and Ahmed Rakin Kamal}
\affiliation[a]{Department of Theoretical Physics and Astrophysics, Faculty of Science, Masaryk University,\protect\\ Kotl\'{a}\v{r}sk\'{a} 2, 611 37 Brno, Czech Republic}
\emailAdd{hsiasteven000@gmail.com} \emailAdd{ahmedrakinkamaltunok@gmail.com}

\abstract{How does scale separation evolve along holographic RG flows? We consider massive type IIA on a toroidal $G_2$ orientifold in the smeared approximation. We recover the scale-separated AdS$_3$ vacuum known in the literature and identify a second supersymmetric vacuum at precisely the same quantised fluxes. We construct a BPS domain wall connecting the two vacua and show that scale separation is preserved throughout the flow. For other choices of fluxes, we find that scale separation can be lost towards the IR, with a KK tower becoming light, or emerge, with a tower initially at the AdS scale becoming parametrically heavy. In all cases, all fluxes remain fixed along each flow.}

\begin{document}
\maketitle
\flushbottom

\section{Introduction}

Critical superstring theory is formulated in ten dimensions. Compactifying the extra dimensions gives rise to a number of scalar fields in the lower-dimensional theory, the moduli, whose expectation values determine, among other things, the size and shape of the internal space and the string coupling. Understanding how these fields acquire a potential and whether they can all be stabilised has been a longstanding problem in string theory (see e.g.~\cite{McAllister:2023vgy,Cicoli:2023opf,Tomasiello:2022dwe}).

Even if all the moduli are stabilised, at what energies can we trust an effective theory of the light fields? In an AdS vacuum of radius $L$, we would like the lightest Kaluza--Klein (KK) mass to satisfy $m_{\rm KK}\gg m_{AdS}$ or $m_{\rm KK}L\gg1$, so that the lower-dimensional effective theory describes physics at the AdS scale without exciting the KK tower. In familiar examples, however, the fluxes fix the radius of the internal sphere to be of order $L$ (e.g. $\mathrm{AdS}_5\times S^5$). The corresponding KK tower thus remains at the AdS scale. Of particular interest are families of vacua in which $m_{\rm KK}L$ can be made arbitrarily large while keeping the string coupling and the curvature small. This is what we generally understand by parametric scale separation~\cite{VanRiet:2023pnx,Coudarchet:2023mfs}.

The strong form of the AdS distance conjecture~\cite{Lust:2019zwm} predicts that, as the cosmological constant of a supersymmetric AdS vacuum approaches zero, the mass scale of an infinite tower of states decreases as $1/L$. If this is the KK tower, the conjecture obstructs parametric scale separation. A particularly interesting challenge to this expectation comes from the massive type IIA vacua of DeWolfe, Giryavets, Kachru and Taylor (DGKT)~\cite{DeWolfe:2005uu}. The four-form flux is unconstrained by the O6 tadpole and can be taken arbitrarily large. In the smeared approximation, this gives $m_{\rm KK}L\sim N^{1/2}$ at large four-form flux $N$, precisely where the internal volume becomes large and the string coupling becomes small.\footnote{For the stability of non-supersymmetric scale-separated AdS vacua supported by fluxes and Casimir energy, see~\cite{Aparici:2025kjj,Aparici:2026qme}. Other parametrically scale-separated constructions have also been explored in massive type IIA compactifications and related settings~\cite{Carrasco:2023newfamilies,Tringas:2025anisotropic,Aggarwal:2026smooth}.} In the type IIB constructions of Refs.~\cite{Kachru:2003aw,Balasubramanian:2005zx,Cicoli:2024bwq}, the hierarchy is numerical. An analogous parametric limit at fixed tadpole has yet to be established~\cite{Coudarchet:2023mfs}.\footnote{In time-dependent compactifications~\cite{Marconnet:2022fmx,Marconnet:2025vhj,Kamal:2025qia}, $|H|/m_{\rm KK}$ can decrease as the moduli roll~\cite{Andriot:2025cyi}. At the transition from expansion to contraction, $H=0$ and hence $|H|/m_{\rm KK}=0$, even though $|\dot H|/m_{\rm KK}^2$ can remain of order one~\cite{Arko:2026zuk}.}

In three dimensions, Ref.~\cite{Farakos:2020phe} constructed supersymmetric AdS$_3$ vacua of massive type IIA on $X_7=T^7/(\mathbb Z_2)^3$, a toroidal $G_2$ orientifold with O2- and O6-planes.\footnote{For a discussion of partially smeared O2- and O6-planes in warped AdS$_3$ solutions with $\mathcal N=(1,1)$ supersymmetry, see Ref.~\cite{Macpherson:2021lbr}.} The O6 tadpoles fix the product of the Romans mass and the three-form flux, while the O2 tadpole constrains only one linear combination of the seven four-form fluxes. We parameterise the fluxes as
\begin{equation}
 F_0=m=\frac{M}{2\pi},\qquad
 H_3=h\sum_{i=1}^7\Phi_i,\qquad
 F_4=f\sum_{i=1}^7 n_i\Psi_i,
 \qquad h=(2\pi)^2K,\quad f=(2\pi)^3N,
 \label{eq:intro-flux-ansatz}
\end{equation}
where $\Phi_i$ and $\Psi_i$ are dual bases of invariant three- and four-forms, normalised such that
\begin{equation}
 \int_{T^7}\Phi_i\wedge\Psi_j=\delta_{ij}.
\end{equation}
Flux quantisation requires $M,K,N\in\mathbb Z_{>0}$ and $Nn_i\in\mathbb Z$. The integrated Bianchi identities impose the tadpole conditions
\begin{equation}
 MK=16,\qquad KN\sum_{i=1}^7n_i+Q_2=0,
 \label{eq:intro-tadpoles}
\end{equation}
where $Q_2$ is the net O2/D2 source charge. The original flux choice of Ref.~\cite{Farakos:2020phe},
\begin{equation}
 (n_1,\ldots,n_7)=(-1,-1,-1,-1,-1,-1,6),
 \label{eq:intro-original-flux}
\end{equation}
has $\sum_i n_i=0$ and hence $Q_2=0$. At fixed $M$ and $K$, we can therefore increase the common four-form flux scale $N$ without changing the source charges. In the smeared approximation, this gives $L_s/R\sim N^{1/2}$ and $g_s\sim N^{-3/4}$, where $g_s=e^\phi$ is the string coupling. Further aspects of these vacua have been studied, including the backreaction of the sources~\cite{Emelin}, the ten-dimensional supersymmetry conditions~\cite{VanHemelryck}, the dependence on the fluxes~\cite{FMT}, the associated brane configurations~\cite{Arboleya:2026irl}, and the stabilisation of blow-up moduli in related resolved $G_2$ orbifolds~\cite{Aggarwal:2026jan}.

This raises the question of whether the known solution is the only supersymmetric AdS vacuum for this choice of fluxes. Since the four-form fluxes through the first six four-cycles are equal, supersymmetry imposes the same quadratic equation on the volumes of the dual three-cycles. This equation has two positive roots. Taking the larger root for all six cycles gives the known vacuum $A$ of Refs.~\cite{Farakos:2020phe,VanHemelryck}. Choosing the smaller root for one of the six cycles instead gives a second, inequivalent supersymmetric vacuum $B$ at precisely the same quantised fluxes. Both vacua are parametrically scale separated. At $B$, the first KK mode is about $45\%$ lighter in AdS units than at $A$, while the central charges satisfy
\begin{equation}
 \frac{c_B}{c_A}\simeq 1.26912.
 \label{eq:intro-central-charge-ratio}
\end{equation}
Thus the same fluxes admit vacua with different internal geometries and different central charges.

Since $c_B>c_A$, the holographic $c$-theorem implies that any RG flow connecting these vacua must run from $B$ in the UV to $A$ in the IR. We prove the existence of a regular BPS domain wall connecting the two vacua and construct its profile numerically. Along the wall, the moduli run while all flux integers and source charges remain fixed. To see whether scale separation persists along the flow, let us write the domain wall metric in the three-dimensional Einstein frame as
\begin{equation}
 ds_3^2=d\rho^2+e^{2A(\rho)}(-dt^2+d\xi^2),
 \label{eq:intro-wall-metric}
\end{equation}
where $\rho$ is the proper radial distance, chosen to increase towards the IR, and $A(\rho)$ is the warp factor. In this frame the first KK mode along the $k$th circle has mass
\begin{equation}
 m_{{\rm KK},k}=\frac{2\pi}{\tau R_k},
\end{equation}
where $R_k$ is the string-frame circumference of the circle, $R^7=\prod_{i=1}^7R_i$ and $\tau=R^7/g_s^2$ is the Weyl factor. At fixed $\rho$ the lightest KK mode comes from the longest circle and has mass $m_{1,E}=2\pi/(\tau R_{\max})$. Since $|A'|=1/L$ at either AdS vacuum, it is natural to follow the ratio
\begin{equation}
 \frac{m_{1,E}}{|A'|}
 =\frac{2\pi}{\tau R_{\max}|A'|},
 \label{eq:intro-local-gap}
\end{equation}
along the wall, where $A'=dA/d\rho$. At either fixed point $m_{1,E}=m_1$, so this ratio reduces to the KK gap $m_1L$ in AdS units. For the original choice of fluxes we show that $m_{1,E}/|A'|$ grows as $N^{1/2}$ uniformly along the wall. Scale separation is therefore preserved throughout the flow. A generic small splitting of the six equal four-form fluxes that preserves $\sum_i n_i=0$ gives six inequivalent UV vacua with different central charges. At any fixed choice of the split fluxes, each admits a supersymmetric flow to the same IR vacuum.

We next ask whether scale separation can instead be lost towards the IR. To see this, we consider an anisotropic family in which three of the four-form flux quanta grow more slowly with $N$ than the other four,
\begin{equation}
 (n_1,\ldots,n_7)=(-\epsilon,-\epsilon,-\epsilon,-1,-1,-1,3+3\epsilon),
 \qquad \epsilon=N^{-p},\qquad 0<p<\frac12.
 \label{eq:intro-anisotropic-flux}
\end{equation}
For general real $p$ we impose flux quantisation by taking $N\epsilon=\lfloor N^{1-p}\rfloor$, leaving the large-$N$ scalings unchanged. The first three invariant cycles share the seventh circle. As this circle grows towards the IR, its KK tower can become light while the other six remain parametrically heavy. Along the entire flow we find
\begin{equation}
 \frac{m_{{\rm KK},k}}{|A'|}\gtrsim N^{\frac{1-p}{2}}
 \quad (k=1,\ldots,6),
 \qquad
 \frac{m_{{\rm KK},7}}{|A'|}\gtrsim N^{\frac{1-3p}{2}}.
 \label{eq:intro-loss-estimates}
\end{equation}
For $p<1/3$ all seven KK towers therefore remain parametrically heavy. In the IR the first KK mass on the seventh circle scales as $N^{(1-3p)/2}$ in AdS units. This tower reaches the AdS scale for $p=1/3$ and becomes parametrically lighter for $p>1/3$. As in the previous example, the fluxes and source charges remain fixed along each individual wall.

Finally, on a more interesting front, we ask whether scale separation can emerge in the IR when a KK tower is at the AdS scale in the UV. We keep the Romans mass and the three-form flux fixed. Imposing tadpole cancellation, we prove that if $Q_2$ stays fixed or grows more slowly than $\max_i|Nn_i|$, the UV and IR KK gaps of a regular BPS wall obey
\begin{equation}
 (m_1L)_{\rm IR}\lesssim (m_1L)_{\rm UV}.
 \label{eq:intro-endpoint-bound}
\end{equation}
Thus a finite KK gap in the UV cannot become parametrically large in the IR under these conditions. More generally, a parametric increase in the KK gap requires a positive net two-brane charge $Q_2\gtrsim K\max_i|Nn_i|$. To see how scale separation can arise, let us take
\begin{equation}
\begin{aligned}
(n_1,\ldots,n_7)
    &=(-5,-5,-9,-10-\epsilon,-9,-1,-1),\\
\epsilon&=N^{-1/2},\qquad
N=k^2,\qquad k\geq5,\quad k\in\mathbb Z.
\end{aligned}
\label{eq:intro-generating-flux}
\end{equation}
Here $N$ is the smallest four-form flux in absolute value, as in Section~\ref{sec:candidate}. For $M=K=4$, the tadpole condition then gives $Q_2=160N+4\sqrt N$. Along the corresponding fixed-flux BPS walls, the UV gap remains finite while the IR gap grows as $N^{1/2}$. After any fixed positive fraction of the total decrease in the holographic $c$-function, the first KK masses on all seven circles are of order $N^{1/2}$ in units of $|A'|$.

\begin{figure}[h]
\centering
\definecolor{keepcolor}{HTML}{27856A}
\definecolor{losecolor}{HTML}{C45D3B}
\definecolor{gaincolor}{HTML}{3E70A5}
\begin{tikzpicture}[
    x=1.05cm,y=1.05cm,
    >=Stealth,
    axis/.style={
        draw=black!75,
        line width=0.65pt,
        -{Stealth[length=2mm,width=1.5mm]}
    },
    threshold/.style={draw=black!45,densely dashed,line width=0.6pt},
    keepcurve/.style={draw=keepcolor,line width=1.8pt,line cap=round},
    losecurve/.style={draw=losecolor,line width=1.8pt,line cap=round},
    gaincurve/.style={draw=gaincolor,line width=1.8pt,line cap=round},
    paneltitle/.style={font=\small\bfseries},
    ticklabel/.style={font=\scriptsize}
]

\node[font=\small,anchor=south] at (-0.88,2.38) {$m_{1,E}/|A'|$};

\begin{scope}
    \node[paneltitle,text=keepcolor] at (1.58,2.72) {Keep};
    \draw[axis] (0,0.12) -- (0,2.42);
    \draw[axis] (0,0.12) -- (3.18,0.12);
    \draw[threshold] (0.04,1.08) -- (3.10,1.08);
    \node[ticklabel,anchor=east] at (-0.08,1.08) {AdS scale};
    \draw[keepcurve]
        (0.18,1.91) .. controls (1.02,1.91) and (2.18,1.86) .. (2.98,1.86);
    \node[ticklabel,anchor=north] at (0.18,0.02) {UV};
    \node[ticklabel,anchor=north] at (2.98,0.02) {IR};
\end{scope}

\begin{scope}[xshift=4.05cm]
    \node[paneltitle,text=losecolor] at (1.58,2.72) {Lose};
    \draw[axis] (0,0.12) -- (0,2.42);
    \draw[axis] (0,0.12) -- (3.18,0.12);
    \draw[threshold] (0.04,1.08) -- (3.10,1.08);
    \draw[losecurve]
        (0.18,1.91) .. controls (0.98,1.82) and (1.76,0.91) .. (2.98,0.48);
    \node[ticklabel,anchor=north] at (0.18,0.02) {UV};
    \node[ticklabel,anchor=north] at (2.98,0.02) {IR};
\end{scope}

\begin{scope}[xshift=8.10cm]
    \node[paneltitle,text=gaincolor] at (1.58,2.72) {Gain};
    \draw[axis] (0,0.12) -- (0,2.42);
    \draw[axis] (0,0.12) -- (3.18,0.12);
    \draw[threshold] (0.04,1.08) -- (3.10,1.08);
    \draw[gaincurve]
        (0.18,1.08) .. controls (1.02,1.08) and (2.02,1.62) .. (2.98,2.24);
    \node[ticklabel,anchor=north] at (0.18,0.02) {UV};
    \node[ticklabel,anchor=north] at (2.98,0.02) {IR};
\end{scope}

\end{tikzpicture}
\caption{Schematic behaviour of the first KK mass in units of $|A'|$ along the RG flow. The dashed line marks $m_{1,E}/|A'|\sim1$. All KK towers remain parametrically heavy in the left panel. In the middle panel one tower becomes light towards the IR, while in the right panel a tower initially at the AdS scale becomes parametrically heavy.}
\label{fig:intro-scale-separation-flows}
\end{figure}
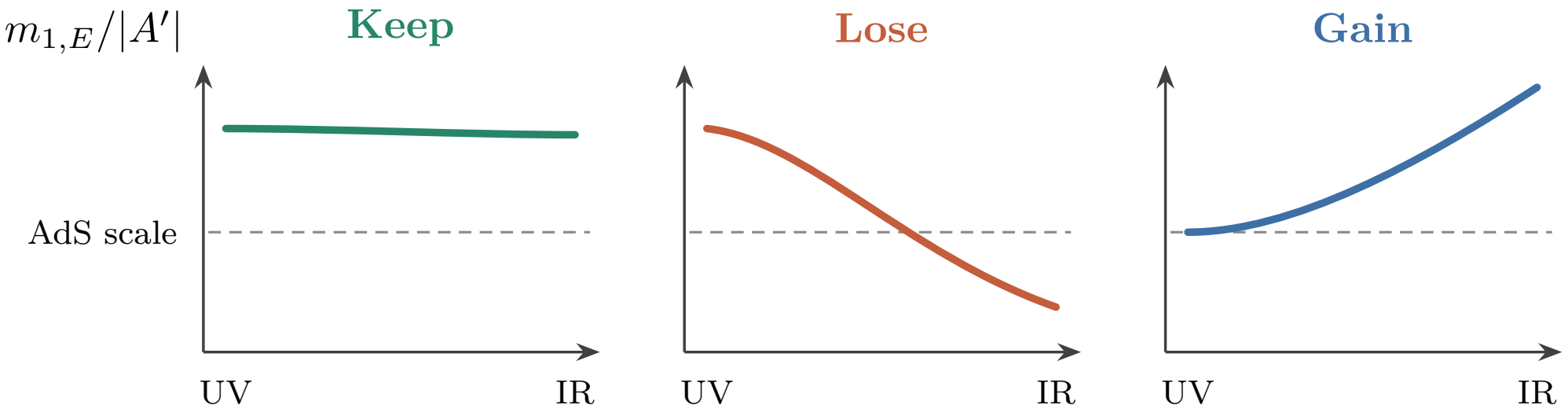

All three behaviours in Figure~\ref{fig:intro-scale-separation-flows} arise in the 3D $\mathcal N=1$ truncation of IIA with smeared sources. The paper is organised as follows:
\begin{itemize}
 \setlength{\itemsep}{0pt}
 \setlength{\parskip}{0pt}
 \item Section~\ref{sec:model} reviews the compactification and recovers the known vacuum $A$.
 \item Section~\ref{sec:extrema} identifies the second vacuum $B$ at the same quantised fluxes.
 \item Section~\ref{sec:flow} constructs the supersymmetric flows that preserve scale separation.
 \item Section~\ref{sec:loss} shows how the seventh KK tower can become light towards the IR.
 \item Section~\ref{sec:bound} derives the charge bound and shows how scale separation can emerge.
\end{itemize}

\section{Massive type IIA on the toroidal \texorpdfstring{$G_2$}{G2} orientifold}
\label{sec:model}
We first review the construction of Ref.~\cite{Farakos:2020phe}. We consider massive type IIA supergravity with Romans mass $F_0=m$. In the ten-dimensional Einstein frame, the bosonic action is
\begin{equation}
\begin{aligned}
 S_{\rm IIA} &= \frac{1}{2\kappa_{10}^2}\int d^{10}x\,\sqrt{-g}\,\bigg[R-\frac12(\partial\phi)^2
 -\frac12 e^{-\phi}|H_3|^2
 -\frac12\sum_{p=0,2,4}e^{\frac{5-p}{2}\phi}|F_p|^2\bigg]\\
 &\quad
 + S_{\rm CS}+S_{\rm loc}\,,
\end{aligned}
\end{equation}
where $\phi$ is the dilaton, $H_3$ and $F_p$ are the NSNS and RR field strengths, respectively, and $|F_p|^2=F_{M_1\ldots M_p}F^{M_1\ldots M_p}/p!$. The last two terms denote the Chern--Simons and localized source actions. For the O2/O6 orientifold considered here, the Bianchi identities and the equations of motion take the form
\begin{equation}
\begin{aligned}
 dH_3&=0\,,\qquad dF_0=0\,, & dF_2&=mH_3+j_3\,,\\
 dF_4&=-H_3\wedge F_2\,, & dF_6&=H_3\wedge F_4+j_7\,.
\end{aligned}
\end{equation}
Here $F_6$ is dual to $F_4$, and $j_3$ and $j_7$ are the O6/D6 and O2/D2 source currents, respectively. Relative to Ref.~\cite{VanHemelryck} we reverse the signs of $F_4$, $F_6$ and $j_7$, keeping $H_3$, $F_0$ and $F_2$ unchanged. Integrating the $F_2$ Bianchi identity over each internal three-cycle fixes the integral of $mH_3$ over that cycle. By contrast, the O2 tadpole constrains only $\int_{X_7}H_3\wedge F_4$. 

Following Ref.~\cite{Farakos:2020phe}, we compactify on $X_7=T^7/(\mathbb Z_2)^3$, with $y^a\sim y^a+1$ and $\alpha'=1$. The three generators reflect the coordinates $(1234)$, $(1256)$ and $(1357)$, respectively. The orientifold involution $\sigma$ reflects all seven coordinates, so its fixed points give the O2 loci of the reduced model. Each of the seven non-trivial orbifold elements $g$ reflects four coordinates. In $\sigma g$ these four reflections cancel, leaving precisely the four directions of the corresponding O6 locus. Both types of plane fill the three non-compact dimensions. We smear the charge and tension of each source over its transverse directions. See Refs.~\cite{BainesVanRiet,Emelin} for a discussion of when the smearing approximation is justified. Appendix~\ref{app:toroidal} describes the fixed loci and derives the tadpole conditions. 

We parametrise the ten-dimensional string frame metric as
\begin{equation}
 ds_{10,s}^2=\tau^{-2}ds_{3,E}^2+R^2d\widetilde s_7^2,\qquad
 R^7=\prod_{i=1}^7 R_i,\qquad g_s=e^\phi,\qquad
 \tau=\frac{R^7}{g_s^2}.
 \label{eq:metricR}
\end{equation}
Here $R^2d\widetilde s_7^2=\sum_i R_i^2(dy^i)^2$ and the metric with a tilde has unit volume. In particular, $R$ is the geometric mean of the seven lengths. The coefficient of the three-dimensional Ricci scalar in the reduction of $\sqrt{-g_{10,s}}e^{-2\phi}{\cal R}_{10,s}$ is $R^7g_s^{-2}\tau^{-3}\tau^2$. This fixes the Weyl rescaling in
\eqref{eq:metricR}. To separate the overall volume from the shape of the torus, it is convenient to use the volumes of the seven invariant three-cycles $\Sigma_i$. We label the corresponding triples in the same order as in Appendix~\ref{app:toroidal},
\begin{equation}
 (127),\ (347),\ (567),\ (136),\ (235),\ (145),\ (246)\,.
\end{equation}
For the cycle sums we use $\sum_i\equiv\sum_{i=1}^7$ and $\sum_j\equiv\sum_{j=1}^6$ unless limits are indicated. We absorb the signs of \eqref{eq:appPhi} into the basis three-forms $\Phi_i$ and choose the dual four-forms $\Psi_i$ such that $\int_{T^7}\Phi_i\wedge\Psi_k=\delta_{ik}$. The associative three-form then reads
\begin{equation}
 \Phi=\sum_{i=1}^7 s_i\Phi_i\,,\qquad
 s_i=\mathrm{Vol}_s(\Sigma_i)=\prod_{a\in I_i}R_a\,.
\end{equation}
For instance, $s_1=R_1R_2R_7$. Since each direction occurs in exactly three triples, $\prod_i s_i=(\prod_i R_i)^3=R^{21}$. Factoring out the common scale thus gives
\begin{equation}
 t_i=\frac{s_i}{R^3}\,,\qquad \prod_{i=1}^7 t_i=1\,.
 \label{eq:shapesR}
\end{equation}
The six independent $t_i$ determine the shape of the torus completely. Each pair of distinct directions occurs in exactly one triple, so $\prod_{i:\,a\in I_i}t_i=(R_a/R)^2$. The $t_i$ are also independent of the choice of frame. In the ten-dimensional Einstein frame,
\begin{equation}
 s_i^E=g_s^{-3/4}s_i\,,\qquad
 \mathcal V_E=g_s^{-7/4}R^7\,,\qquad
 \frac{s_i^E}{\mathcal V_E^{3/7}}=\frac{s_i}{R^3}=t_i\,.
\end{equation}

For the flux ansatz, we take
\begin{equation}
 F_0=m,\quad H_3=h\sum_i\Phi_i,\quad F_4=f\sum_i n_i\Psi_i,
 \quad
 m=\frac{M}{2\pi},\quad h=(2\pi)^2K,\quad f=(2\pi)^3N .
 \label{eq:periods}
\end{equation}
We take $M,K,N$ to be positive integers, with $Nn_i\in\mathbb Z$. In the smeared ansatz $F_2=0$ and the internal component of $F_6$ vanishes, while its electric component is dual to the internal $F_4$. In terms of the signed net source currents, the internal Bianchi identities read
\begin{equation}
 dF_2=mH_3+j_3,\qquad
 dF_6=H_3\wedge F_4+j_7.
 \label{eq:modelbianchi}
\end{equation}
We take the integrated six-brane source charge on each transverse three-cycle to be $-16$ in this normalisation. Integrating the two identities then gives
\begin{equation}
 MK=16,\qquad KN\sum_i n_i+Q_2=0 .
 \label{eq:tadR}
\end{equation}
Here $Q_2$ denotes the net O2/D2 source charge in the same normalisation. The flux term in the second equation follows directly from $\int H_3\wedge F_4=hf\sum_i n_i$. Taking $Q_2=0$ leaves $\sum_i n_i=0$. If we now choose $n_1=\cdots=n_6=-1$, the last coefficient is fixed to be $+6$. In other words, the tadpole fixes the sum, whereas the equality of the first six coefficients is a choice. We set $u_i=\log t_i$, so that the constraint in \eqref{eq:shapesR} becomes $\sum_i u_i=0$. With the Einstein term normalised to unity, the scalar field space has line element
\begin{equation}
 d\mathcal S^2=14(d\log R)^2+2(d\log\tau)^2+\sum_{i=1}^7 du_i^2\,,\qquad \sum_{i=1}^7 du_i=0\,.
 \label{eq:kin}
\end{equation}
Each direction appears in three triples and each pair of distinct directions appears once. Using $\prod_i R_i=R^7$, we thus find
\begin{equation}
 \begin{aligned}
 du_k&=\sum_{a\in I_k}d\log(R_a/R)\,,\qquad \sum_i d\log(R_i/R)=0\,,\\
 \sum_i du_i^2&=2\sum_i\bigl[d\log(R_i/R)\bigr]^2=2\sum_i(d\log R_i)^2-14(d\log R)^2\,.
 \end{aligned}
\end{equation}
The term proportional to $(d\log\tau)^2$ arises from the dilaton kinetic term and the Weyl rescaling to the three-dimensional Einstein frame. We denote the eight independent scalar coordinates by $q^I$, with $G_{IJ}dq^I dq^J=d\mathcal S^2$. 

In three-dimensional $\mathcal N=1$ supergravity, the scalar potential $U$ is determined by a real superpotential $W$.\footnote{Our quantities $U$ and $W$ to be eight times the corresponding quantities in Ref.~\cite{Farakos:2020phe}.} The three-dimensional action then reads
\begin{equation}
 \begin{aligned}
 S_3&=\frac{1}{16\pi G_3}\int d^3x\sqrt{-g}\,\left[\mathcal R_3-\frac12G_{IJ}\partial_\mu q^I\partial^\mu q^J-U\right],\\
 U&=\frac12 G^{IJ}\partial_I W\partial_J W-\frac12 W^2\,.
 \end{aligned}
 \label{eq:action}
\end{equation}
In evaluating $U$, we must take into account the constraint $\sum_i u_i=0$.\footnote{The first term of $U$ in \eqref{eq:action} is $\frac12 G^{IJ}\partial_I W\partial_J W$. The contribution of the six independent shape moduli to this term is
\begin{equation}
 \frac12\sum_{i=1}^7\left(\frac{\partial W}{\partial u_i}\right)^2-\frac{1}{14}\left(\sum_{i=1}^7\frac{\partial W}{\partial u_i}\right)^2\,.
 \label{eq:projection}
\end{equation}
The second term removes the common rescaling of all seven cycles, which is already accounted for by $R$.} In terms of the string-frame variables, we have
\begin{equation}
  W=\frac{g_s^3}{R^7}\left[m+\frac{h}{g_sR^3}\sum_i\frac1{t_i}+\frac{f}{R^4}\sum_i n_it_i\right].
 \label{eq:W}
\end{equation}
The inverse and direct powers of $t_i$ follow from $|\Phi_i|=1/s_i$ and $|\Psi_i|=s_i/R^7$, respectively. Substituting \eqref{eq:W} into \eqref{eq:action}, we obtain
\begin{align}
 2U={}&\frac{g_s^6m^2}{R^{14}}+\frac{g_s^4h^2}{R^{20}}\sum_i t_i^{-2}+\frac{g_s^6f^2}{R^{22}}\sum_i n_i^2t_i^2
 -\frac{2g_s^5mh}{R^{17}}\sum_i t_i^{-1}-\frac{2g_s^5hf}{R^{21}}\sum_i n_i\,.
 \label{eq:modelpotential}
\end{align}
Using the tadpole conditions \eqref{eq:tadR}, we identify the last two terms with the calibrated net six-brane and two-brane tensions, respectively. For $Q_2=0$ the latter vanishes since $\sum_i n_i=0$.\footnote{The no-scale Minkowski solution of Ref.~\cite{Farakos:2020phe} has $m=0$ and D6-branes cancel the O6 charge. The three- and four-form flux terms then combine with the O2 contribution into a perfect square. This solution cannot be obtained by setting $m=0$ here, since $MK=16$.} For later convenience, let us also introduce the dimensionless combinations
\begin{equation}
 a=\frac{hR}{fg_s}\,,\qquad b=\frac{mR^4}{f}\,.
 \label{eq:ab}
\end{equation}
The superpotential \eqref{eq:W} then takes the form
\begin{equation}
 W=\frac{fg_s^3}{R^{11}}\left(b+a\sum_{i=1}^7\frac{1}{t_i}+\sum_{i=1}^7 n_it_i\right).
 \label{eq:Wab}
\end{equation}
At a supersymmetric vacuum, $\partial_I W=0$. Extremising \eqref{eq:Wab} with respect to $g_s$ and $R$ at fixed $t_i$, we find
\begin{equation}
 a\sum_{i=1}^7\frac{1}{t_i}=\frac{3b}{2}\,,\qquad \sum_{i=1}^7 n_it_i=-2b\,.
 \label{eq:sumst}
\end{equation}
Thus, once the shape moduli are known, we can read off $R$, $g_s$ and the value of $W$ at the extremum,
\begin{equation}
 g_sR^3=\frac{2h}{3m}\sum_i t_i^{-1}\,,\qquad
 R^4=-\frac{f}{2m}\sum_i n_it_i\,,\qquad
 W_*=\frac{mg_s^3}{2R^7}\,.
 \label{eq:reconstructionR}
\end{equation}
Since $U_*=-W_*^2/2=-2/L^2$, the AdS radius is $L=2/W_*$, or $L_s=L/\tau=4/(mg_s)$ in string units. For $n_1=\cdots=n_6=-1$ and $n_7=6$, the first six four-form fluxes are equal. Following Ref.~\cite{Farakos:2020phe}, let us also take the volumes of the corresponding three-cycles to be equal. Then $t_1=\cdots=t_6=r$ and $\prod_i t_i=1$ fixes $t_7=r^{-6}$. The two sums in \eqref{eq:sumst} become $6/r+r^6$ and $6(r^{-6}-r)$, respectively. The remaining equation $\partial_r W=0$ gives
\begin{equation}
 a(r^5-r^{-2})=1+6r^{-7}\,.
\end{equation}
Eliminating $a$ and $b$ using \eqref{eq:sumst}, we find $r^{14}-6r^7-9=0$. The positive root gives $r^7=3(1+\sqrt2)$, or $r\simeq1.326913$. In particular, $r$ is independent of $N$. At fixed $M$ and $K$, it follows from \eqref{eq:reconstructionR} that $R^4\sim N$ while $g_sR^3$ is fixed. Hence $g_s\sim N^{-3/4}$ and $L_s/R\sim N^{1/2}$, so that the large flux limit gives both weak coupling and scale separation.

\section{Two supersymmetric vacua at identical flux}
\label{sec:extrema}

In Section~\ref{sec:model} we took the first six three-cycles to have equal volumes. Does this follow from supersymmetry, or is it an additional assumption which can be relaxed? Let us keep the fluxes fixed, with $n_1=\cdots=n_6=-1$ and $n_7=6$, and vary all seven $t_i$ subject to $\prod_i t_i=1$.

The constraint $\sum_i u_i=0$ in \eqref{eq:kin} allows us to vary any pair as $u_k\to u_k+\epsilon$ and $u_i\to u_i-\epsilon$, keeping the remaining shape moduli, $R$ and $g_s$ fixed. Requiring \eqref{eq:Wab} to be stationary under this variation gives
\begin{equation}
 n_kt_k-\frac{a}{t_k}=n_it_i-\frac{a}{t_i}.
\end{equation}
Summing over $i$ at fixed $k$, using \eqref{eq:sumst} and relabelling $k$ as $i$ gives
\begin{equation}
 7\left(n_it_i-\frac{a}{t_i}\right)=-2b-\frac{3b}{2}
 \qquad\Longrightarrow\qquad
 n_it_i^2+\frac b2 t_i-a=0 .
 \label{eq:cyclequadratic}
\end{equation}

\subsection{The two solutions}

Since $n_j=-1$ for $j=1,\ldots,6$, the first six cycle volumes satisfy the same quadratic equation,
\begin{equation}
 t_j^2-\frac b2 t_j+a=0
 \qquad\Longrightarrow\qquad
 t_\pm=\frac{b\pm\sqrt{b^2-16a}}{4}.
 \label{eq:cyclepm}
\end{equation}
Since $a,b>0$, both roots are positive whenever they are real. Thus two cycles with equal flux can have different volumes even though $a$ and $b$ are common to all seven cycles. Comparing the coefficients in \eqref{eq:cyclepm}, we find
\begin{equation}
 t_++t_-=\frac b2,\qquad t_+t_-=a .
 \label{eq:sumproduct}
\end{equation}
For the seventh cycle $n_7=6$ and hence
\begin{equation}
 6t_7^2+(t_++t_-)t_7-t_+t_-=0,\qquad
 t_7=\frac{\sqrt{b^2+96a}-b}{24},
 \label{eq:seventhcycle}
\end{equation}
where we have kept only the positive root. Let $k$ of the six $t_j$ take the smaller root $t_-$. The second equation in \eqref{eq:sumst} then gives
\begin{equation}
\begin{aligned}
 -(6-k)t_+-kt_-+6t_7&=-2b=-4(t_++t_-),\\
 \Rightarrow\qquad 6t_7&=2t_+-4t_--k(t_+-t_-).
\end{aligned}
\label{eq:rootk}
\end{equation}
For $k=2$ this gives $6t_7=-2t_-<0$. Since $t_+\geq t_-$, increasing $k$ cannot restore positivity. The same equation excludes coincident roots. We are left with $k=0$ and $k=1$.

\subsubsection*{The symmetric vacuum $A$}
Let us first take $t_1=\cdots=t_6=t_+$. For $k=0$, \eqref{eq:rootk} gives $t_+=3t_7+2t_-$. Substituting this in \eqref{eq:seventhcycle} we find
\begin{equation}
 6t_7^2+(3t_7+3t_-)t_7-(3t_7+2t_-)t_-=0
 \qquad\Longrightarrow\qquad 9t_7^2=2t_-^2 .
\end{equation}
Thus $t_-=3t_7/\sqrt{2}$ and $t_+=3(1+\sqrt{2})t_7$. Although none of the six cycles takes the value $t_-$, it enters through $a$ and $b$ in \eqref{eq:sumproduct}. Using $t_+^6t_7=1$, we finally obtain
\begin{equation}
 A:\qquad t_1=\cdots=t_6=t_+=\big[3(1+\sqrt{2})\big]^{1/7},
 \qquad t_7=t_+^{-6}.
 \label{eq:rootA}
\end{equation}
We recover the solution of Refs.~\cite{Farakos:2020phe,VanHemelryck} reviewed in Section~\ref{sec:model}, with $t_+=r\simeq1.326913$ and $t_7\simeq0.183208$.

\subsubsection*{The asymmetric vacuum $B$}
Let us now choose $t_1=\cdots=t_5=t_+$ and $t_6=t_-$. In this case \eqref{eq:rootk} gives $t_+=6t_7+3t_-$. Proceeding as before, we get
\begin{equation}
\begin{aligned}
 0&=6t_7^2+(6t_7+4t_-)t_7-(6t_7+3t_-)t_-\\
  &=12t_7^2-2t_-t_7-3t_-^2 .
\end{aligned}
\end{equation}
Solving the quadratic for $t_-/t_7$ gives
\begin{equation}
 \frac{t_-}{t_7}=\frac{-1+\sqrt{37}}{3},\qquad
 \frac{t_+}{t_7}=6+3\frac{t_-}{t_7}=5+\sqrt{37}.
\end{equation}
The volume constraint now reads $t_+^5t_-t_7=1$. Consequently,
\begin{equation}
 t_+^7=\frac{t_+}{t_-}\frac{t_+}{t_7}
      =\frac{7+\sqrt{37}}{2}(5+\sqrt{37})=6(6+\sqrt{37}).
\end{equation}
We thus find a second supersymmetric solution at the same values of $m$, $h$ and $f$,
\begin{equation}
 \begin{aligned}
 B:\qquad t_1=\cdots=t_5=t_+&=\big[6(6+\sqrt{37})\big]^{1/7},\\
 t_6=t_-&=\frac{2t_+}{7+\sqrt{37}},\qquad
 t_7=\frac{t_+}{5+\sqrt{37}} .
 \end{aligned}
 \label{eq:rootB}
\end{equation}
Numerically, $t_1=\cdots=t_5\simeq1.843995$, $t_6\simeq0.281897$ and $t_7\simeq0.166384$. In particular, imposing $t_1=\cdots=t_6$ at the level of the superpotential would have missed this solution. Signed permutations of the coordinates preserving $\Phi$ and the seventh cycle relate all six choices of the smaller cycle, so $A$ and $B$ exhaust the inequivalent positive supersymmetric solutions in this truncation for this flux choice. 

For both solutions the first equation in \eqref{eq:sumst} follows from the second. Indeed, summing $a/t_i=n_it_i+b/2$ from \eqref{eq:cyclequadratic} gives $a\sum_i t_i^{-1}=-2b+7b/2=3b/2$. From \eqref{eq:ab} and \eqref{eq:sumproduct} we obtain
\begin{equation}
 a=t_+t_-,\qquad b=2(t_++t_-),\qquad
 R=\left(\frac{fb}{m}\right)^{1/4},\qquad
 g_s=\frac{hR}{fa}.
 \label{eq:fieldsR}
\end{equation}
Thus the same flux integers admit two different sets of cycle volumes. We next compare the corresponding AdS radii and Kaluza--Klein scales.

\subsection{The Kaluza--Klein scale and central charges}
\label{sec:charges}

Let us first compare the Kaluza--Klein scale at the two vacua. The values of $a$ and $b$ differ at $A$ and $B$ but are independent of $N$ in both cases. At fixed $M$ and $K$, $f\propto N$ and hence
\begin{equation}
 R=\left(\frac{fb}{m}\right)^{1/4}\propto N^{1/4},\qquad
 g_s=\frac{hR}{fa}\propto N^{-3/4},\qquad
 L_s=\frac{L}{\tau}=\frac{4}{mg_s}\propto N^{3/4}.
\end{equation}
Since all the $t_i$ are fixed, every internal length $R_k$ scales as $R$. Thus $m_{\rm KK}^{(s)}\sim R^{-1}$ in string frame and both vacua exhibit the same parametric scale separation,
\begin{equation}
 m_{\rm KK}^{(s)}L_s\propto N^{1/2}\,.
 \label{eq:scaling}
\end{equation}

To compare the two gaps at the same flux, we need the values of $a$ and $b$ at each vacuum. At $A$ we can use $t_1=\cdots=t_6=r$ and $t_7=r^{-6}$ directly in \eqref{eq:sumst}. This gives
\begin{equation}
 b_A=3(r-r^{-6})\simeq3.43111341,\qquad
 a_A=\frac{3b_A}{2(6/r+r^6)}\simeq0.51569647 .
\end{equation}
For the solution \eqref{eq:rootB} the sixth cycle contributes separately, giving
\begin{equation}
 b_B=\frac{5t_1+t_6-6t_7}{2}\simeq4.25178281,\qquad
 a_B=\frac{3b_B}{2(5/t_1+1/t_6+1/t_7)}\simeq0.51981621 .
\end{equation}
In the order $A,B$, the flux sums $-\sum_i n_it_i$ are $6.862226821$ and $8.503565627$. The inverse-period sums are $9.980037553$ and $12.269094483$. Substituting these values in \eqref{eq:fieldsR}, we find at fixed flux
\begin{equation}
 \frac{R_B}{R_A}=\left(\frac{b_B}{b_A}\right)^{1/4}\simeq1.05508,
 \qquad
 \frac{(L_s/R)_B}{(L_s/R)_A}
 =\frac{a_B}{a_A}\sqrt{\frac{b_A}{b_B}}\simeq0.90550 .
 \label{eq:fixedscales}
\end{equation}
Similarly, $g_{s,B}/g_{s,A}\simeq1.04671$ and $L_{s,B}/L_{s,A}\simeq0.95537$. Although the two vacua exhibit the same parametric scale separation, \eqref{eq:fixedscales} shows that $L_s/R$ differs at fixed flux. Here $R$ is the geometric mean of the seven internal lengths. Let us now see how the shape of the torus affects the KK gap. As we show in Appendix~\ref{app:spinTwo}, the first cosine mode along the longest circle survives both projections and is therefore the lightest massive mode. Thus
\begin{equation}
 m_1L=m_1^{(s)}L_s=2\pi\frac{L_s/R}{R_{\max}/R},\qquad
 \frac{R_{\max}}R=
 \begin{cases}
 r^{3/2}\simeq1.52849 &(A),\\
 t_1^{3/2}\simeq2.50403 &(B).
 \end{cases}
 \label{eq:longest}
\end{equation}
The change in shape thus gives a further reduction of the gap at $B$,
\begin{equation}
 \frac{(m_1L)_B}{(m_1L)_A}
 =\frac{a_B}{a_A}\sqrt{\frac{b_A}{b_B}}\,
   \frac{(R_{\max}/R)_A}{(R_{\max}/R)_B}
 \simeq0.55272847 .
 \label{eq:gapcomparison}
\end{equation}
The first KK mode is therefore about $45\%$ lighter in AdS units at $B$ than at $A$, even though $m_1L\propto N^{1/2}$ at both vacua.

Let us now compute the central charges. At either vacuum, \eqref{eq:sumst} reduces the bracket in \eqref{eq:Wab} to $b+3b/2-2b=b/2$. Using \eqref{eq:fieldsR}, we obtain
\begin{equation}
 W_*=\frac{fg_s^3}{R^{11}}\,\frac b2
    =\frac{mg_s^3}{2R^7}
    =\frac{m^2h^3}{2ba^3f^4}.
 \label{eq:wstar}
\end{equation}
This agrees with \eqref{eq:reconstructionR}. Since $L=2/W_*$, we can find the central charge of the putative dual CFT ~\cite{BrownHenneaux},
\begin{equation}
 c=\frac{3L}{2G_3}=\frac{3}{G_3W_*}
   =\frac{6}{G_3m}\frac{(R^4)^4}{(g_sR^3)^3}
   =\frac{6f^4}{G_3m^2h^3}\,ba^3 .
\end{equation}
The Einstein-frame Newton constant $G_3$ is the same at both vacua. At fixed $M$ and $K$, the central charge therefore scales as $c\propto f^4\propto N^4$ on either of them. Using the values of $a$ and $b$ above, we find
\begin{equation}
 c_A\simeq 2.823376491\,\frac{f^4}{G_3m^2h^3}\,,\qquad
 c_B\simeq 3.583206054\,\frac{f^4}{G_3m^2h^3}\,.
\end{equation}
Their ratio at fixed flux is therefore
\begin{equation}
 \frac{c_B}{c_A}=\frac{b_Ba_B^3}{b_Aa_A^3}\simeq1.269120879 .
 \label{eq:ratio}
\end{equation}
Although the string-frame AdS radius is smaller at $B$, the central charge is larger. This indicates a very interesting possibility. By the two-dimensional $c$-theorem~\cite{Zam}, an RG flow connecting the two fixed points must run from $B$ in the UV to $A$ in the IR. To establish that such a flow exists, we must construct a domain wall interpolating between the two vacua.

\section{Flows which preserve scale separation}
\label{sec:flow}\label{sec:wall}

The AdS/CFT dictionary relates the radial coordinate in the bulk to the energy scale of the dual field theory. An RG flow from $B$ to $A$ is therefore described by a domain wall which approaches the two AdS$_3$ geometries at its ends. We are interested in a flow which preserves supersymmetry. Although both vacua are critical points of $W$, it is not a priori clear that a single solution of the first-order equations interpolates between them.

We require the flow to preserve the Poincar\'e symmetry of the two-dimensional field theory. The scalars then depend only on the proper distance $\rho$ transverse to the wall and the three-dimensional Einstein-frame metric takes the form
\begin{equation}
 ds_3^2=d\rho^2+e^{2A(\rho)}(-dt^2+d\xi^2).
\end{equation}
Here $A(\rho)$ denotes the warp factor. We choose $\rho$ to increase towards the IR and denote derivatives with respect to $\rho$ by a prime. In the conventions of \eqref{eq:action}, supersymmetry implies
\begin{equation}
 q^{I\prime}=G^{IJ}\partial_J W,\qquad A'=-\frac W2,\qquad
 A''=-\tfrac12|\nabla W|^2 .
 \label{eq:bps}
\end{equation}
The first two equations are the BPS equations. The third follows from $W'=\partial_I W\,q^{I\prime}=|\nabla W|^2\geq0$. Since $W_B=2/L_B>0$, we have $W\geq W_B$ and hence $A'<0$ everywhere along the wall. We can thus use $A$ as a radial coordinate, with the UV at $A\to+\infty$ and the IR at $A\to-\infty$. In terms of $A$, the scalar equations and the holographic $c$-function read~\cite{Zam,FGPW}
\begin{equation}
 \frac{dq^I}{dA}=-2G^{IJ}\partial_J\log W,\qquad
 c_{\rm flow}=\frac{3}{G_3W},\qquad
 \frac{d\log c_{\rm flow}}{dA}=2|\nabla\log W|^2 .
 \label{eq:cfunc}
\end{equation}
The last equality in \eqref{eq:cfunc} gives $d\log c_{\rm flow}/dA\geq0$. Since $A$ decreases towards the IR, $c_{\rm flow}$ decreases from $c_B$ to $c_A$, in agreement with \eqref{eq:ratio}. At either fixed point $W_*=2/L$ and we recover $c=3L/(2G_3)$.

Since $|A'|=1/L$ at either vacuum, it is natural to measure the KK masses in units of $|A'|$ along the wall. The first harmonic on the $k$th circle has Einstein-frame mass $2\pi/(\tau R_k)$. Using $c_{\rm flow}=3/(2G_3|A'|)$ in \eqref{eq:cfunc}, we find
\begin{equation}
 \frac{d}{dA}\log\!\left(\frac{2\pi}{\tau R_k|A'|}\right)
 =-\frac{d\log(\tau R_k)}{dA}+\frac12 G_{IJ}\frac{dq^I}{dA}\frac{dq^J}{dA}.
 \label{eq:gaprate}
\end{equation}
The second term has a definite sign, whereas the first depends on how the dilaton and the internal radii vary along the flow. Thus the KK gap can increase even as $c_{\rm flow}$ decreases. Indeed, using \eqref{eq:gapcomparison} and \eqref{eq:ratio}, we see that $|A'|$ is a factor of $c_B/c_A\simeq1.27$ larger at $A$ than at $B$, while the first KK mass in Einstein frame is larger by a factor of $(c_B/c_A)(m_1L)_A/(m_1L)_B\simeq2.30$.

\subsection{The wall between the two vacua}
\label{sec:wallbvp}\label{sec:riccati}

At $B$ the sixth three-cycle is smaller than the other five, while at $A$ all six have equal volumes. Let us follow the ratio $t_1/t_6$ along the flow. Although the fluxes are fixed, $a$ and $b$ vary through their dependence on $R$ and $g_s$. Using \eqref{eq:kin} and \eqref{eq:Wab} in \eqref{eq:bps} and imposing $\prod_i t_i=1$, we obtain
\begin{equation}
 \frac{d\log t_k}{d\rho}=\frac{fg_s^3}{R^{11}}
 \left[n_kt_k-\frac a{t_k}-\frac17\sum_i\left(n_it_i-\frac a{t_i}\right)\right].
 \label{eq:shapeflow}
\end{equation}
The last term subtracts the average over the seven cycles, so that $\sum_k d\log t_k/d\rho=0$. Interestingly, the same quadratic which determines the supersymmetric vacua also governs the evolution of the cycle volumes. Combining \eqref{eq:shapeflow} with the equations for $R$ and $g_s$, we find
\begin{align}
 \frac{d}{d\rho}\left(\frac{t_i}{\sqrt a}\right)
 &=\frac{fg_s^3}{R^{11}\sqrt a}\left(n_it_i^2+\tfrac b2t_i-a\right),
 \label{eq:riccati}\\
 \frac{d}{d\rho}\log\frac{b}{\sqrt a}
 &=\frac{fg_s^3}{R^{11}}\left(\tfrac{3b}2-a\sum_i t_i^{-1}\right).
 \label{eq:bflow}
\end{align}
At either vacuum the right-hand sides vanish by \eqref{eq:cyclequadratic} and \eqref{eq:sumst}. For two cycles carrying equal flux, $n_i=n_k$, subtracting the corresponding equations in \eqref{eq:shapeflow} gives
\begin{equation}
 \frac{d}{d\rho}\log\frac{t_i}{t_k}
 =\frac{fg_s^3}{R^{11}}(t_i-t_k)\left(n_i+\frac{a}{t_it_k}\right).
 \label{eq:ordering}
\end{equation}
Thus if $t_i=t_k$ at any regular point, the two volumes remain equal by uniqueness of the first-order solution. In particular, the sixth cycle can reach the common volume of the first five only asymptotically in the IR. Since $t_1=\cdots=t_5$ at both vacua, we can consistently impose this equality along the wall. We are then left with four independent fields,
\begin{equation}
 R,\quad g_s,\quad t_1,\quad t_6,\qquad
 t_1=\cdots=t_5,\qquad t_7=(t_1^5t_6)^{-1}.
 \label{eq:4basis}
\end{equation}
If we start exactly at $B$, the scalar derivatives in \eqref{eq:cfunc} vanish and the scalars remain at $B$. To determine how the scalars can leave $B$ and approach $A$, we write $q^I=q_*^I+\delta q^I$ and linearise \eqref{eq:cfunc} about each vacuum,
\begin{equation}
 \frac{d\,\delta q^I}{dA}=-\mathcal H^I{}_J\delta q^J,\qquad
 \mathcal H^I{}_J=2G^{IK}\partial_K\partial_J\log W\big|_* .
 \label{eq:wallH}
\end{equation}
For an eigenvector $e^I$ of $\mathcal H$ with eigenvalue $\lambda$, the corresponding combination of scalars behaves as $G_{IJ}e^I\delta q^J\propto e^{-\lambda A}$. Thus only modes with $\lambda>0$ decay towards the UV and only those with $\lambda<0$ decay towards the IR.

In the four-field truncation \eqref{eq:4basis}, three modes decay towards $B$ and two towards $A$. At the UV cutoff we set the projection onto the single growing mode to zero. At the IR cutoff we impose the same condition on the two growing modes. This gives three boundary conditions for the four first-order equations. Specifying the amplitude of the slowest decaying mode ($\lambda\simeq0.72016$) at the UV cutoff fixes the freedom to shift $A$ by a constant.

We prove in Appendices~\ref{app:continuation} and~\ref{app:neutralexist} that a regular supersymmetric wall connects the two vacua. We determine its profile by solving \eqref{eq:cfunc} numerically with the above boundary conditions.

\begin{figure}[!tbp]
 \centering
 \includegraphics[width=.90\linewidth]{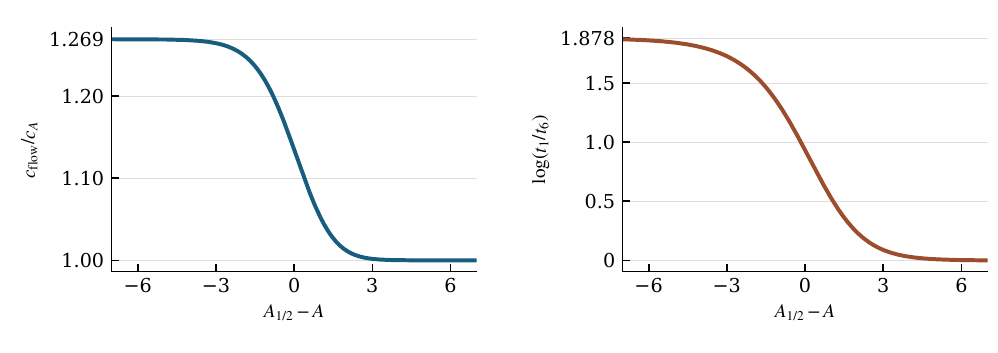}
 \caption{The holographic $c$-function in units of $c_A$ (left) and $\log(t_1/t_6)$ (right) along the $B\to A$ flow. The IR lies to the right. We choose the origin of the horizontal axis such that $c_{\rm flow}(A_{1/2})=(c_A+c_B)/2$.}
 \label{fig:wall}
\end{figure}

As shown in Figure~\ref{fig:wall}, $c_{\rm flow}/c_A$ decreases from $1.269121$ to unity. At the same time $\log(t_1/t_6)$ decreases from $1.87815$ to zero. The sixth three-cycle, initially smaller than the other five, thus approaches their common volume in the IR.

In standard quantisation the leading UV fall-off corresponds to a source for a relevant operator of dimension $\Delta_+=2-\lambda\simeq1.27984$. In the IR we find $\log(t_1/t_6)\propto e^{1.09384 A}$. The approach to $A$ is therefore governed by an irrelevant operator of dimension $\Delta_+\simeq3.09384$. We derive these fall-offs in Appendix~\ref{app:wallboundary} and check the numerical solution in the full eight-field system in Appendix~\ref{app:originalwall}. Figure~\ref{fig:originalRG} summarises the flow from $B$ to $A$.

\begin{figure}[!htbp]
 \centering
 \begin{tikzpicture}[font=\small,>=stealth,
  vacuum/.style={draw=MidnightBlue,fill=MidnightBlue!6,rounded corners=3pt,align=center,minimum width=6.2cm,inner sep=5pt},
  feature/.style={draw=Teal!75!black,fill=Teal!4,rounded corners=3pt,align=center,minimum width=5.1cm,inner sep=5pt},
  flow/.style={->,semithick,MidnightBlue}]
  \node[vacuum] (uv) at (0,0) {\textbf{Asymmetric UV vacuum $B$}\\$c_B\simeq1.26912\,c_A$};
  \node[align=center] (wall) at (0,-1.85) {\textbf{Supersymmetric domain wall at fixed flux}};
  \node[feature] (charge) at (-2.85,-3.15) {Central charge decreases\\by $21.2\%$};
  \node[feature] (shape) at (2.85,-3.15) {The first six volumes become equal\\$t_6/t_1\longrightarrow 1$};
  \node[vacuum] (ir) at (0,-5.45) {\textbf{Symmetric IR vacuum $A$}\\$c=c_A$};
  \draw[flow] (uv) -- node[right=4pt,black] {Relevant deformation, $\Delta\simeq1.27984$} (wall);
  \draw[flow] (wall.south) -- ++(0,-0.23) -| (charge.north);
  \draw[flow] (wall.south) -- ++(0,-0.23) -| (shape.north);
  \draw[semithick,MidnightBlue] (charge.south) -- (-2.85,-4.06) -- (2.85,-4.06) -- (shape.south);
  \draw[flow] (0,-4.06) -- node[right=4pt,black] {Irrelevant mode, $\Delta\simeq3.09384$} (ir.north);
 \end{tikzpicture}
 \caption{The supersymmetric flow from $B$ to $A$ for $n_1=\cdots=n_6=-1$ and $n_7=6$. We give the operator dimensions in standard quantisation.}
 \label{fig:originalRG}
\end{figure}
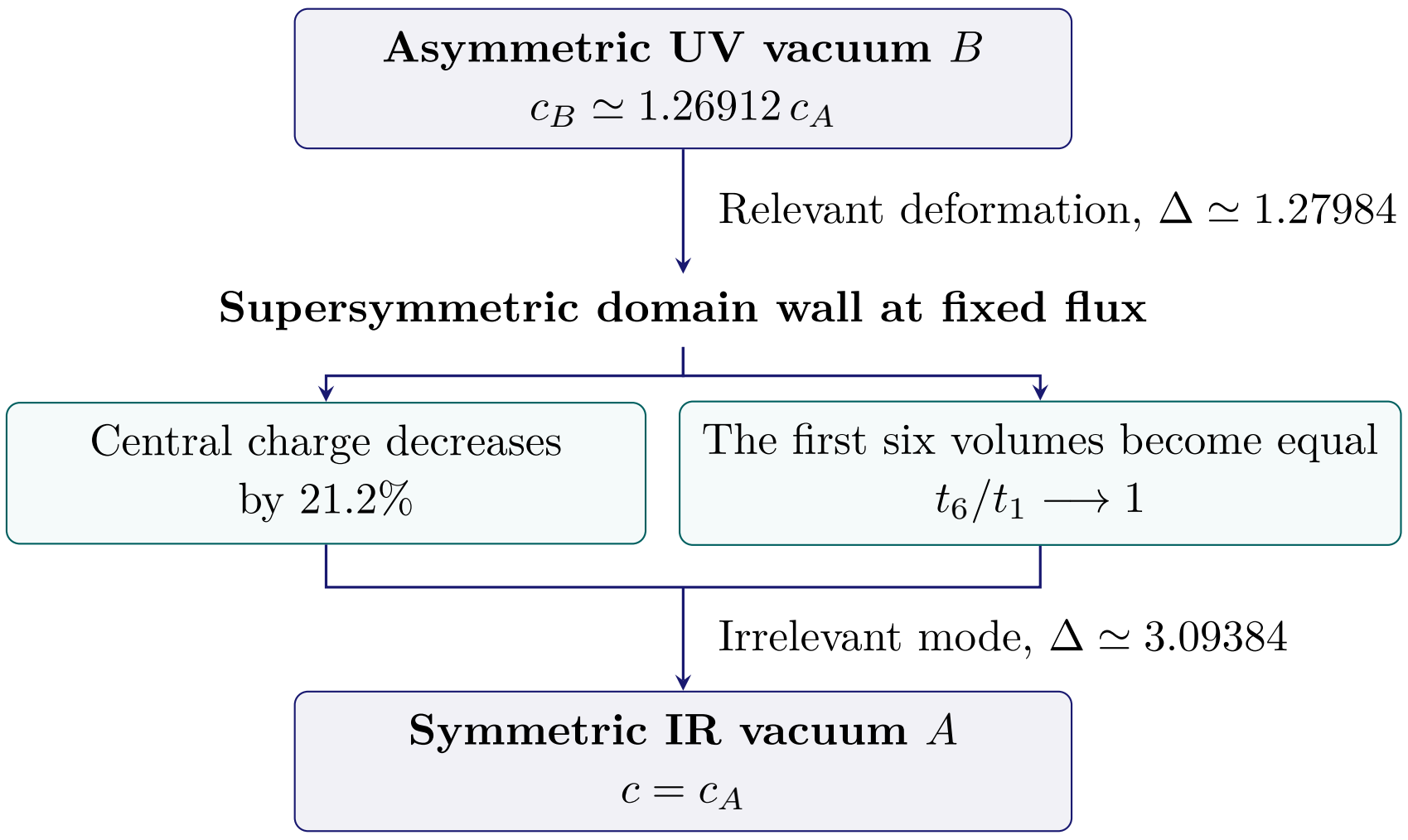

\subsection{Scale separation along the flow}
\label{sec:preservation}

The first KK mode is parametrically heavy at both ends of the wall. This alone does not tell us how light it can become in the interior, where both the internal radii and the dilaton vary. Let us therefore follow its mass in units of $|A'|$ along the solution of Section~\ref{sec:wallbvp}. Using \eqref{eq:fieldsR} in \eqref{eq:Wab} we can write the superpotential as
\begin{equation}
 W=\frac{m^2h^3}{f^4}\,
 \frac{b+a\sum_i t_i^{-1}+\sum_i n_it_i}{a^3b^2}.
 \label{eq:shift}
\end{equation}
At fixed $M,K$ and $n_i$, the dependence on $N$ appears only through the overall factor $f^{-4}$. This factor drops out of $\partial_I\log W$ in \eqref{eq:cfunc}. Moreover, changing $N$ at fixed $a,b,t_i$ simply shifts $\log R$ and $\log g_s$ by constants and leaves the scalar metric \eqref{eq:kin} unchanged. We thus need to solve for $a,b,t_i$ as functions of $A$ only once. After fixing the origin at $A_{1/2}$, the same profiles give a solution for every allowed $N$, with $R\propto N^{1/4}$, $g_s\propto N^{-3/4}$ and $W\propto N^{-4}$ at each point. In varying $N$ we are comparing different walls, with all fluxes held fixed along each of them.

At fixed $\rho$ the longest circle sets the mass of the first KK mode, $m_{1,E}=2\pi/(\tau R_{\max})$. Using $|A'|=W/2$ we obtain
\begin{equation}
 \frac{m_{1,E}}{|A'|}=\frac{4\pi}{\tau R_{\max}W}
 =\frac{4\pi}{K}\sqrt{\frac{N}{M}}\,
 \frac{a\sqrt b}{(R_{\max}/R)\bigl(b+a\sum_i t_i^{-1}+\sum_i n_it_i\bigr)} .
 \label{eq:uniformgap}
\end{equation}
Here $(R_{\max}/R)^2=\max_k\prod_{i:\,k\in I_i}t_i$. Apart from the explicit factor of $\sqrt N$, the right-hand side of \eqref{eq:uniformgap} is a positive continuous function of $A$ on a regular wall, with finite nonzero limits at both vacua. It is therefore bounded above and away from zero. Hence the KK gap grows as $\sqrt N$ everywhere along the wall. Since $|A''|/(A')^2=2|\nabla\log W|^2$ is also bounded independently of $N$, the tower remains heavy compared to the radial curvature scale. Determining the fluctuation spectrum of the full wall would in addition require solving the radial wave equation.

For the solution of Section~\ref{sec:wallbvp}, the smallest KK gap on the numerical grid is $0.55273$ times its IR value, in agreement with the UV prediction in \eqref{eq:gapcomparison}. Thus the first KK mode is heavier in AdS units at the IR endpoint, even though the central charge is smaller. The $\sqrt N$ scaling follows from keeping the flux ratios fixed as we vary $N$. In particular, we never had to assume that the first six fluxes were equal.

\subsection{At the End of Many Roads}
\label{sec:sixwalls}\label{sec:network}

At equal flux we could have chosen any of the first six cycles to be the smaller one at $B$. The six choices were related by symmetry. Let us now split the six fluxes slightly while keeping their sum fixed,
\begin{equation}
 n=\tfrac{1}{100}(-105,-103,-101,-99,-97,-95,600),\qquad N\in100\mathbb Z_{>0}.
 \label{eq:splitintegers}
\end{equation}
All seven $Nn_i$ are integers and $\sum_i n_i=0$, so the D2 tadpole is unchanged. From \eqref{eq:cyclequadratic} the two roots for each of the first six cycles now satisfy
\begin{equation}
 \frac{t_j^\pm}{b}=\frac{1\pm\sqrt{1-16|n_j|a/b^2}}{4|n_j|}\,,\qquad j=1,\ldots,6\,,
\end{equation}
while $t_7$ still has only one positive root. For each choice of signs, $\sum_i n_it_i=-2b$ gives a single equation for $16a/b^2$. Once this ratio is known, $\prod_i t_i=1$ fixes $b$ and hence all seven volumes.

Choosing all six larger roots gives a unique vacuum $A$. The six volumes at $A$ are now unequal. For instance, $t_1\simeq1.23668$ and $t_6\simeq1.42472$. In the limit in which the six fluxes coincide, $A$ reduces to the symmetric vacuum of Section~\ref{sec:extrema}.

At fixed $a,b$, replacing $t_j^+$ by $t_j^-$ increases $\sum_i n_it_i$ by $\tfrac12\sqrt{b^2-16|n_j|a}$. We must therefore solve for $a$ and $b$ afresh for each choice of $j$. With a single smaller root we obtain one solution $B_j$ for each $j$. With two or more smaller roots, the sum exceeds $-2b$ for all allowed $a,b$ (Appendix~\ref{app:count}). Thus the same fluxes admit seven supersymmetric vacua.

For example, the smaller cycle at $B_1$ has $t_1\simeq0.28644$, while at $B_6$ it is the sixth cycle with $t_6\simeq0.27754$. By \eqref{eq:ratio} the corresponding central charges are
\begin{equation}
 \frac{c_{B_j}}{c_A}=\frac{b_{B_j}a_{B_j}^3}{b_Aa_A^3}\,,\qquad
 \frac{c_{B_1}}{c_A}\simeq1.22535\,,\qquad
 \frac{c_{B_6}}{c_A}\simeq1.31888\,.
\end{equation}
The common $N^4$ dependence cancels in the ratios. The difference arises entirely from the values of the moduli at the two vacua.

To see why the six $B_j$ are inequivalent, let us vary $n_j$ and $n_k$ continuously by opposite amounts at fixed $m,h,f$. Since $\partial_I W=0$ at a supersymmetric vacuum, only the explicit flux dependence of $W$ contributes to the variation of $W_*$. Using \eqref{eq:Wab} and \eqref{eq:wstar}, we find
\begin{equation}
 d\log c=-d\log W_*=\frac{2}{b}(t_k-t_j)\,dn_j\,,\qquad dn_k=-dn_j\,.
\end{equation}
At $n_j=n_k$ the two central charges agree by permutation symmetry of the scalar equations. At $B_j$ we have $t_j^-<4a/b<t_k^+$, as follows by rationalising the roots above. Thus increasing $n_j$ raises $c_{B_j}$ and lowers $c_{B_k}$, where the smaller cycle is instead $k$. The ordering $n_1<\cdots<n_6$ in \eqref{eq:splitintegers} therefore gives $c_{B_1}<\cdots<c_{B_6}$ (Table~\ref{tab:network}).

\begin{table}[!tbp]
 \centering
 \begin{tabular}{c|rrrrrr}
    & $B_1$ & $B_2$ & $B_3$ & $B_4$ & $B_5$ & $B_6$ \\
 \hline
 $c_{B_j}/c_A$ & 1.22535 & 1.24238 & 1.26021 & 1.27887 & 1.29841 & 1.31888 \\
 $\Delta_j$ & 1.30270 & 1.29323 & 1.28410 & 1.27530 & 1.26680 & 1.25859
 \end{tabular}
 \caption{Central charges in units of $c_A$ and dimensions $\Delta_j$ of the relevant UV operators in standard quantisation for the six flows at the fluxes \eqref{eq:splitintegers}.}
 \label{tab:network}
\end{table}

Since $c_{B_j}>c_A$ for all $j$, the $c$-theorem allows six flows to $A$. The variation above compares different flux assignments. Along each wall all seven fluxes are fixed at \eqref{eq:splitintegers}.

For a given $j$, consider the five negative-flux cycles which take the larger root at both $B_j$ and $A$. Requiring $t_k>\sqrt a$ for each of these cycles excludes the other five vacua. These inequalities are preserved towards the IR. Indeed, at $t_k=\sqrt a$, \eqref{eq:riccati} gives $d(t_k/\sqrt a)/d\rho>0$ since $b/(2\sqrt a)>2.38>1+|n_k|$ on a regular wall. This isolates each pair of vacua and allows us to prove the existence of at least one wall from each $B_j$ to $A$ by continuation (Appendix~\ref{app:splitwall}). The proof applies for $0.95\leq -n_j\leq1.05$ with $\sum_{j=1}^6 n_j=-6$ and $n_7=6$, for every $N$ allowed by flux quantisation.

For \eqref{eq:splitintegers} we can no longer set $t_1=\cdots=t_5$ in \eqref{eq:shapeflow}. We solve for all eight scalars, imposing regularity at both ends. Three modes decay towards each $B_j$ and six towards $A$, so we set the amplitudes of the five growing UV modes and the two growing IR modes to zero at the respective cutoffs. As in Section~\ref{sec:wallbvp}, we fix the radial translation by specifying the amplitude of the slowest decaying UV mode.

By Section~\ref{sec:preservation} the KK gap grows as $\sqrt N$ along each of these six walls. For fixed flux ratios in \eqref{eq:splitbox} the bounds of Appendices~\ref{app:trajectorybound} and~\ref{app:continuation} are also independent of the choice of connecting solution.

\begin{figure}[!tbp]
 \centering
 \includegraphics[width=.98\linewidth]{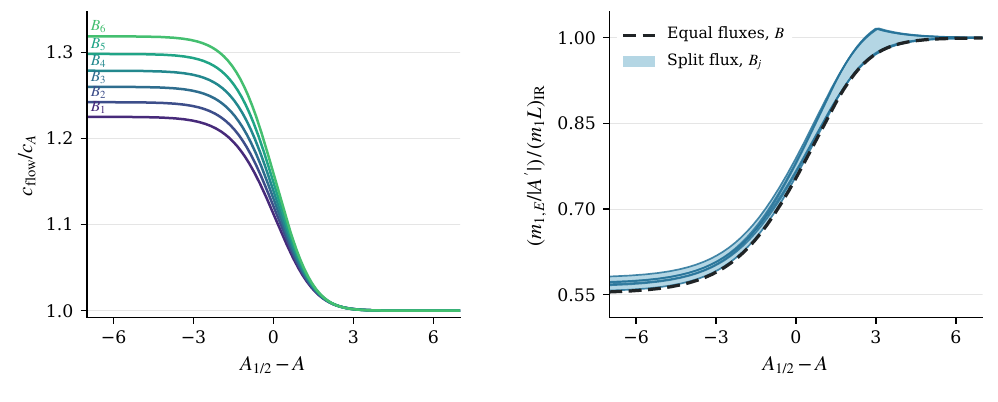}
 \caption{The $c$-function (left) and local KK gap \eqref{eq:uniformgap} (right), each normalised to its own IR value. The dashed curve shows the equal-flux wall $B\to A$. The six blue curves and their envelope show the walls at the fluxes \eqref{eq:splitintegers}. Each wall is centred at $A_{1/2}$, with the IR to the right.}
 \label{fig:network}\label{fig:preserved}
\end{figure}

The right panel of Figure~\ref{fig:network} compares the KK gaps along the six flows with the gap along $B\to A$. In units of the corresponding IR gap, the minima on the numerical grid agree with the UV values to the precision shown, ranging from $0.55512$ to $0.57959$ for the six walls. Along the flows from $B_3$, $B_5$ and $B_6$ the gap first increases to about $1.6\%$ above its IR value. At this point the two longest circles have equal circumference. The lightest KK mode then comes from the other circle and its mass in units of $|A'|$ decreases towards the IR.

The left panel of Figure~\ref{fig:network} shows that the six $c$-functions start at different values and approach the same $c_A$. In fact, all eight scalars approach the same values in the IR. Interestingly, although the relevant UV operators have different dimensions, each of the six numerical solutions has a non-vanishing projection onto the same leading irrelevant mode at $A$, with $\lambda\simeq-1.03752$ and hence $\Delta_+\simeq3.03752$ (Appendix~\ref{app:sixchecks}).

\section{Loss of scale separation along a fixed-flux flow}
\label{sec:loss}

In Section~\ref{sec:preservation} we kept the ratios of the four-form fluxes fixed as we increased $N$. All seven KK towers then remained parametrically heavy along the flow. Let us now allow the flux ratios to vary from one wall to the next, keeping all fluxes fixed along each wall. We will see that one of the seven towers can become light in the IR even when the UV vacuum is scale separated.

To see how this can happen, let us recall that the three-cycles $(127)$, $(347)$ and $(567)$ all contain the seventh direction. It follows that $(R_7/R)^2=t_1t_2t_3$. Each of the other six directions occurs in only one of these three cycles. We thus take the four-form fluxes dual to the first three cycles to grow as $N^{1-p}$, while the remaining four grow as $N$,
\begin{equation}
 (n_1,\ldots,n_7)=(-\epsilon,-\epsilon,-\epsilon,-1,-1,-1,3+3\epsilon),
 \qquad \epsilon=N^{-p},\qquad 0<p<\tfrac12 .
 \label{eq:anisflux}
\end{equation}
Since $\sum_i n_i=0$, the net two-brane charge $Q_2$ vanishes by \eqref{eq:tadR}, as in Section~\ref{sec:flow}. For rational $p=r/s$ we can take $N$ to be an $s$th power. More generally, choosing $N\epsilon=\lfloor N^{1-p}\rfloor$ gives integral fluxes without changing any of the leading powers or coefficients below.

\subsection{The two endpoints}

At $\epsilon=1$ we recover the two vacua of Section~\ref{sec:extrema}. Choosing the first cycle to be the smaller one at $B$, let us follow $B_1$ and $A$ as we decrease $\epsilon$. Solving \eqref{eq:cyclequadratic} for the cycle volumes gives
\begin{equation}
 \frac{t_i^\pm}{b}=\frac{1\pm\sqrt{1+16 n_i a/b^2}}{4|n_i|}\quad(n_i<0),
 \qquad
 \frac{t_7}{b}=\frac{4a/b^2}{1+\sqrt{1+16 n_7a/b^2}} .
 \label{eq:anisperiods}
\end{equation}
At $A$ all six cycles with negative flux take the larger root. At $B_1$ only $t_1$ takes the smaller root. The seventh cycle has a single positive root in both cases. Substituting these expressions into $\sum_i n_it_i=-2b$ gives
\begin{equation}
 \begin{aligned}
 A:&\qquad 3\sqrt{1-16\epsilon a/b^2}+3\sqrt{1-16a/b^2}
       =1+\sqrt{1+48(1+\epsilon)a/b^2},\\
 B_1:&\qquad \sqrt{1-16\epsilon a/b^2}+3\sqrt{1-16a/b^2}
       =1+\sqrt{1+48(1+\epsilon)a/b^2}.
 \end{aligned}
 \label{eq:anisroots}
\end{equation}
The three cycles with $n_i=-\epsilon$ contribute equally to the first square root at $A$. Choosing the smaller root for $t_1$ reverses the sign of one contribution, reducing the coefficient from three to one at $B_1$.

As $\epsilon\to0$ the first square root in the equation for $B_1$ cancels the constant on the right-hand side. Squaring the remaining equation gives $9(1-16a/b^2)=1+48a/b^2$. Thus at $B_1$ we obtain a simple root at $16a/b^2=2/3$ in this limit. At $A$ we find $16a/b^2\to1$, where the two roots for each of $t_4,t_5,t_6$ coincide. Expanding the first equation in \eqref{eq:anisroots} gives $\sqrt{1-16a/b^2}=3\epsilon/4+O(\epsilon^2)$, so the roots remain distinct for small positive $\epsilon$.

For $n_i=-\epsilon$ the numerator of $t_i^+/b$ in \eqref{eq:anisperiods} tends to two, while that of $t_i^-/b$ vanishes linearly in $\epsilon$. Hence $t_i^+/b\sim1/(2\epsilon)$ and $t_i^-/b\sim2a/b^2$. In particular, $t_1/b$ grows as $1/\epsilon$ at $A$ but tends to $1/12$ at $B_1$. Collecting the leading terms, we find
\begin{equation}
 \begin{array}{c|cccc}
       &t_1/b&t_{2,3}/b&t_{4,5,6}/b&t_7/b \\ \hline
 A     &1/(2\epsilon)&1/(2\epsilon)&1/4&1/12 \\
 B_1   &1/12&1/(2\epsilon)&(1+1/\sqrt3)/4&(\sqrt3-1)/12
 \end{array}
 \label{eq:anisperiodtable}
\end{equation}

Let us now compare the central charges to determine the direction of the RG flow. From Section~\ref{sec:charges} we have $c\propto N^4ba^3$ at fixed $M,K$. The volume constraint gives $b^7=1/\prod_i(t_i/b)$. Thus all seven cycles enter the product determining $ba^3$, while only three enter the corresponding product for each KK gap. Using \eqref{eq:fieldsR} and $L_s=4/(mg_s)$, we obtain
\begin{equation}
 ba^3=\frac{(a/b^2)^3}{\prod_i(t_i/b)},\qquad
 \left(\frac{2\pi L_s}{R_k}\right)^2
 =\frac{64\pi^2 N}{MK^2}\,
       \frac{(a/b^2)^2}{\prod_{i:\,k\in I_i}(t_i/b)} .
 \label{eq:directiongap}
\end{equation}
In the product over all seven cycles there are three factors of $1/\epsilon$ at $A$ and only two at $B_1$. Substituting \eqref{eq:anisperiodtable} into the first expression gives
\begin{equation}
 (ba^3)_A\sim\tfrac32\epsilon^3,\qquad
 (ba^3)_{B_1}\sim(4\sqrt3-6)\epsilon^2,\qquad
 \frac{c_{B_1}}{c_A}\sim\left(\frac{8\sqrt3}{3}-4\right)N^p .
 \label{eq:anischarge}
\end{equation}
In fact, each choice of roots in \eqref{eq:anisroots} gives a unique solution and $c_{B_1}>c_A$ for every $0<\epsilon\leq1$ (Appendix~\ref{app:anisordering}). By \eqref{eq:cfunc} a flow between the two vacua must therefore run from $B_1$ in the UV to $A$ in the IR.

The same product gives $b\propto\epsilon^{2/7}$ at $B_1$ and $b\propto\epsilon^{3/7}$ at $A$. Using \eqref{eq:fieldsR} we obtain the scalings in Table~\ref{tab:anispowers}. The shortest UV circles have $R_{1,2}\propto N^{1/4-p/2}$. Thus for $p<1/2$ all seven circumferences grow in string units and $g_s\to0$ at both vacua. In an orthonormal string-frame basis, $H_i/(mg_s)=(a/b^2)/(t_i/b)$ and $F_{4,i}/m=n_it_i/b$ remain bounded, so $H_i$ and $g_sF_{4,i}$ vanish at large $N$.

\begin{table}[tb]
 \centering
 \begin{tabular}{c|cc}
  \hline
  Quantity & $B_1$ (UV) & $A$ (IR)\\ \hline
  $R_{1,2}$   & $1/4-p/2$ & $1/4-p/4$\\
  $R_{3,4,5,6}$ & $1/4$ & $1/4-p/4$\\
  $R_7$       & $1/4+p/2$ & $1/4+3p/4$\\
  $g_s$       & $-3/4+p/2$ & $-3/4+3p/4$\\
  $L_s$       & $3/4-p/2$ & $3/4-3p/4$\\
  $c$         & $4-2p$ & $4-3p$\\
  $2\pi L_s/R_{1,2}$ & $1/2$ & $1/2-p/2$\\
  $2\pi L_s/R_{3,4,5,6}$ & $1/2-p/2$ & $1/2-p/2$\\
  $2\pi L_s/R_7$ & $1/2-p$ & $1/2-3p/2$\\ \hline
 \end{tabular}
 \caption{Scaling with $N$ at the two vacua. The last three rows give the powers of $N$ for the first KK masses on the seven circles in AdS units. For any fixed $0<p<1/2$, the seventh circle is the longest at both endpoints for sufficiently large $N$.}
 \label{tab:anispowers}
\end{table}

Let us now compare the KK scales. For the seventh circle the denominator in \eqref{eq:directiongap} is $t_1t_2t_3/b^3$. From \eqref{eq:anisperiodtable} we have
\begin{equation}
 \frac{t_1t_2t_3}{b^3}\sim
 \begin{cases}
  1/(48\epsilon^2) & \text{at } B_1\,,\\
  1/(8\epsilon^3) & \text{at } A\,.
 \end{cases}
\end{equation}
For any other circle the corresponding product contains at most one factor of $1/\epsilon$. Hence for sufficiently large $N$ the seventh circle is the longest at both vacua.\footnote{At finite flux the longest circle need not be the seventh. Minimising over all seven directions, we find $(m_1L)_{B_1}/(m_1L)_A\simeq1.00932$ at $\epsilon=0.60$ and $0.98960$ at $\epsilon=0.61$. Thus the ordering of the KK gaps can change.} The squared gap along this circle is proportional to $N\epsilon^2$ in the UV and $N\epsilon^3$ in the IR. For $M=K=4$ we obtain
\begin{equation}
 (m_1L)_{B_1}\sim\frac{\pi}{\sqrt{12}}N^{1/2-p},
 \qquad
 (m_1L)_A\sim\frac{\pi}{4\sqrt2}N^{1/2-3p/2}.
 \label{eq:anisgaps}
\end{equation}
The UV gap grows for every $0<p<1/2$. In the IR the extra factor of $\epsilon$ in the squared gap comes entirely from the choice of root for $t_1$. Consequently the IR vacuum is scale separated only for $0<p<1/3$. At $p=1/3$ the UV gap grows as $N^{1/6}$ while the IR gap tends to $\pi/(4\sqrt2)\simeq0.55536$. For $1/3<p<1/2$ the seventh circle grows faster than the AdS radius and the IR gap tends to zero.

The case $p=1/3$ is particularly interesting. In the IR the first six circumferences grow as $N^{1/6}$, whereas both $R_7$ and $L_s$ grow as $N^{1/2}$. At the AdS scale we must therefore retain the KK modes along the seventh circle. Up to the discrete projections, the four large directions locally form $\mathrm{AdS}_3\times S^1$. The dual fixed point is still two-dimensional. The surviving harmonics $\cos(2\pi j y^7)$ give spin-two operators of dimensions
\begin{equation}
 \Delta_j=1+\sqrt{1+j^2(2\pi L_s/R_7)^2},\qquad j=1,2,\ldots .
\end{equation}
At $p=1/3$ we find $\Delta_1\to2.14386\ldots$ in the IR. For $1/3<p<1/2$, $\Delta_j\to2$ for every fixed $j$. Throughout the range $0<p<1/2$ the first KK masses on the other six circles scale as $N^{(1-p)/2}$ in AdS units at the IR vacuum. An effectively four-dimensional regime was also studied in Ref.~\cite{FarakosMorittu}. In Ref.~\cite{FMT}, this regime is reached by varying a D4-brane position modulus, which changes a four-form flux integer as proposed in Ref.~\cite{Shiu:2022distance}.Here all fluxes remain fixed. The seventh KK tower becomes light in the IR because the moduli are stabilised at different values in the two vacua.

\subsection{The interpolating wall}

Let us now construct the supersymmetric domain wall and follow the mass of the first KK mode from the UV to the IR. Since $n_2=n_3$ and $n_4=n_5=n_6$, we can consistently set $t_2=t_3$ and $t_4=t_5=t_6$ by \eqref{eq:ordering}. In this sector $B_1$ and $A$ are the only supersymmetric vacua. Applying the continuation argument of Appendix~\ref{app:continuation} to this pair, we establish the existence of a regular BPS wall for every $0<\epsilon\leq1$ (see Appendix~\ref{app:neutralexist}).

To construct the wall numerically, we start with the solution of Section~\ref{sec:wallbvp} at $\epsilon=1$, relabelling the smaller cycle at $B$ as the first one. We then decrease $\epsilon$ and solve the BPS equations at each step. As in Section~\ref{sec:preservation}, we measure the mass $2\pi/(\tau R_k)$ of the first harmonic on each circle in units of $|A'|$. At either end this gives precisely $2\pi L_s/R_k$.

\begin{figure}[tb]
 \centering
 \includegraphics[width=.98\linewidth]{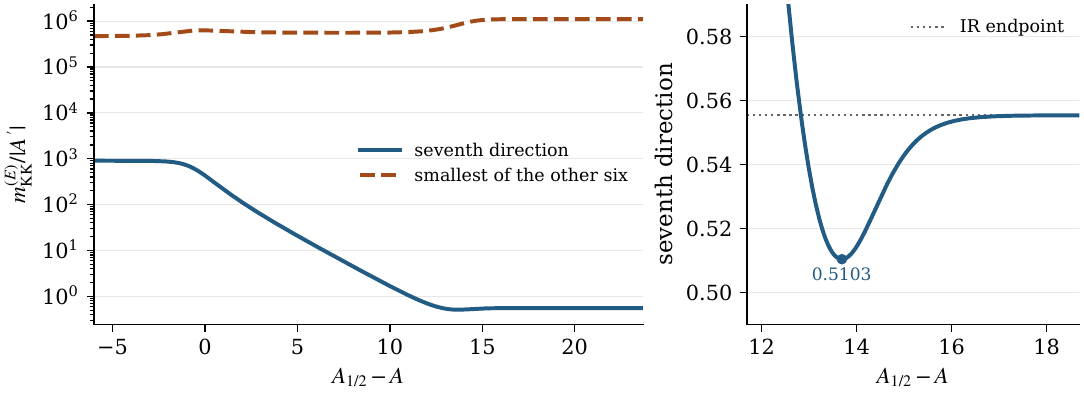}
 \caption{The first KK mass on the seventh circle and the lightest KK mass among the other six circles, in units of $|A'|$, for $p=1/3$, $N=10^{18}$ and $M=K=4$. The IR lies to the right. At $A=A_{1/2}$ the $c$-function is halfway between its endpoint values.}
 \label{fig:loss}
\end{figure}

Figure~\ref{fig:loss} shows the flow for $p=1/3$ and $N=10^{18}$. Interestingly, the first KK mode along the seventh circle becomes lighter than at either vacuum. In units of $|A'|$ its mass decreases from $906.90$ in the UV to a minimum of $0.510345$ and then increases slightly to $0.55536$ in the IR. In the same units the first KK masses on the other six circles stay above $4.69\times10^5$. The smallest circumference is $66.95$ in string units and the largest coupling is $g_s\simeq5.11\times10^{-9}$. We give the boundary conditions and convergence checks in Appendix~\ref{app:anisnum}.

To see why only the seventh tower becomes light, let us write the KK masses in terms of the cycle volumes. As we show in Appendix~\ref{app:trajectorybound}, on any regular BPS wall connecting $B_1$ to $A$ we have
\begin{equation}
 \left(\frac{2\pi}{\tau R_k|A'|}\right)^2
 \sim N\prod_{i:\,k\in I_i}\frac{\sqrt a}{t_i}\,.
\end{equation}
Here and in the following estimates along the wall, $\sim$ denotes the scaling up to factors of order one. These factors can vary along the flow but remain bounded above and away from zero independently of $N$ and of the radial position.

From the BPS equations \eqref{eq:riccati} and \eqref{eq:bflow}, $\sqrt a/t_2$ and $\sqrt a/t_3$ remain of order $\epsilon$ throughout the flow, while the four ratios $\sqrt a/t_i$ with $i=4,\ldots,7$ remain of order one. The ratio $\sqrt a/t_1$ changes from order one in the UV to order $\epsilon$ in the IR, with $\epsilon\lesssim\sqrt a/t_1\lesssim1$ everywhere. Thus the squared gap along the seventh circle scales as $N\epsilon^2\sqrt a/t_1$. For any other circle only one of the three factors in the product can be small. Using $\epsilon=N^{-p}$ we obtain, at every point along the wall,
\begin{equation}
 \frac{2\pi}{\tau R_k |A'|}\gtrsim N^{(1-p)/2}\quad(k=1,\ldots,6),\qquad
 \frac{2\pi}{\tau R_7 |A'|}\gtrsim N^{(1-3p)/2}.
 \label{eq:uniformanis}
\end{equation}
For $k=3,4,5,6$ the gap scales as $N^{(1-p)/2}$ everywhere. The gap along the seventh circle is at most of order $\sqrt N\,\epsilon$, so this circle is the longest everywhere for sufficiently large $N$. Since its IR gap already scales as $N^{(1-3p)/2}$, this is also the scaling of the smallest gap along the entire wall. Its numerical value can be smaller in the interior, as in Figure~\ref{fig:loss}.

Thus all seven towers remain parametrically heavy for $p<1/3$. For $1/3\leq p<1/2$ only the seventh tower becomes light. In either case we have $R_k\gtrsim N^{1/4-p/2}$ for every circle and $g_s\lesssim N^{-3(1-p)/4}$ everywhere along the wall. The loss of scale separation therefore occurs at weak coupling and large internal volume in the smeared approximation.

We can also determine where along the flow the seventh KK tower becomes light. Since the four ratios $\sqrt a/t_i$ with $i=4,\ldots,7$ stay of order one, \eqref{eq:wallproduct} and \eqref{eq:cfunctiongap} give $\sqrt a/t_1\sim c_{\rm flow}/c_{\rm UV}$. Using \eqref{eq:anischarge} we then find
\begin{equation}
 \left(\frac{m_{1,E}}{|A'|}\right)^2
 \sim N^{1-2p}\frac{c_{\rm flow}}{c_{\rm UV}}
 \sim N^{1-2p}\frac{c_{\rm flow}-c_{\rm IR}}{c_{\rm UV}-c_{\rm IR}}+N^{1-3p}.
 \label{eq:neutralgapc}
\end{equation}
The ratio $(c_{\rm flow}-c_{\rm IR})/(c_{\rm UV}-c_{\rm IR})$ decreases from one to zero along the flow. As long as a fixed positive fraction of the total decrease in $c_{\rm flow}$ remains, the gap grows as $N^{1/2-p}$, just as in the UV.

At $p=1/3$ the last term in \eqref{eq:neutralgapc} is one, while the first is $N^{1/3}$ times the remaining fraction. The seventh KK tower therefore becomes light only within the final $O(N^{-1/3})$ fraction of the decrease in $c_{\rm flow}$. For $1/3<p<1/2$ the gap reaches order one when the remaining fraction is of order $N^{2p-1}$ and tends to zero when this fraction is $O(N^{2p-1})$. In both cases the KK tower can become light only for $A_{1/2}-A\gtrsim\log N$ (Appendix~\ref{app:trajectorybound}).

\section{Generation of scale separation towards the IR}
\label{sec:bound}

In Section~\ref{sec:loss} the seventh KK tower became light towards the IR even at vanishing net two-brane charge. Let us now consider the converse. We start with a KK tower at the AdS scale in the UV and look for a supersymmetric flow along which all seven towers become parametrically heavy. This requires a positive net two-brane charge which grows with the four-form flux.

\subsection{A necessary condition on the two-brane charge}

At $Q_2=0$, scale separation can be lost, as in Section~\ref{sec:loss}, but cannot be generated. More generally, let us consider regular BPS walls between supersymmetric vacua at fixed $M,K$. Fluxes and charges remain fixed along each wall. Let $N$ be the largest four-form flux integer in absolute value. If $Q_2$ stays fixed or grows more slowly than $N$, the KK gap satisfies
\begin{equation}
 (m_1L)_{\rm IR}\lesssim (m_1L)_{\rm UV}\,.
 \label{eq:endpointbound}
\end{equation}
The gap can increase by a finite factor, as along $B\to A$ in \eqref{eq:gapcomparison}. However, if a KK tower is at the AdS scale in the UV, at least one tower remains light in the IR.

In Section~\ref{sec:loss} the change from $t_1^-$ to $t_1^+$ suppressed the squared gap along the seventh circle by a factor of $\epsilon$. Reversing this change would remove the suppression. Both roots solve the quadratic vacuum equation, but for $n_i\to0^-$ the BPS equation forbids a flow from $t_i^+$ to $t_i^-$. Indeed, \eqref{eq:anisperiods} gives
\begin{equation}
 \frac{\sqrt a}{t_i^+}\simeq\frac{2|n_i|\sqrt a}{b},\qquad
 \frac{\sqrt a}{t_i^-}\simeq\frac{b}{2\sqrt a}\,.
\end{equation}
Since $b/(2\sqrt a)>1/8$ along the wall (Appendix~\ref{app:endpointcharge}), $\sqrt a/t_i$ tends to zero on the larger root and exceeds $1/16$ on the smaller one. Going from $t_i^+$ to $t_i^-$ requires $\sqrt a/t_i$ to increase through $1/16$. At this value, however, \eqref{eq:riccati} gives
\begin{equation}
 \frac{R^{11}}{fg_s^3\sqrt a}\frac{d}{d\rho}\left(\frac{\sqrt a}{t_i}\right)
 =\frac1{256}-\frac1{16}\frac b{2\sqrt a}+|n_i|
 <|n_i|-\frac1{256}<0
\end{equation}
for sufficiently large $N$. Since $\rho$ increases towards the IR, the ratio can only cross from above. Thus a cycle taking $t_i^+$ in the UV retains it in the IR.

Let us now follow the longest UV circle. At either vacuum, \eqref{eq:directiongap} gives
\begin{equation}
 \left(\frac{2\pi L_s}{R_k}\right)^2
 =\frac{64\pi^2N}{MK^2}\,\frac{\sqrt a}{b}
 \prod_{i:\,k\in I_i}\frac{\sqrt a}{t_i}\,.
\end{equation}
If $b/\sqrt a$ stays finite at both ends, each parametrically small UV factor comes from a larger root with $n_i\to0^-$. It remains of order $|n_i|$ at both ends, so the gap can grow by at most a finite factor. If another circle is longer in the IR, its gap is smaller still.

Appendix~\ref{app:endpointcharge} proves \eqref{eq:endpointbound} also when $b/\sqrt a$ diverges. A parametric increase in the gap requires
\begin{equation}
 \left(\frac{a}{b^2}\right)_{\!\rm UV}\longrightarrow0,\qquad
 Q_2\gtrsim KN\,.
 \label{eq:requiredcharge}
\end{equation}
As $a/b^2\to0$, each larger root contributes $-1/2$ to $\sum_i n_it_i/b$ and all other contributions vanish. Since this sum is $-2$ by \eqref{eq:sumst}, four cycles take the larger root. At the next order $\sum_i n_i$ approaches twice the sum of their four negative flux ratios (see \eqref{eq:boundexpansion}). By \eqref{eq:endpointbound} this sum cannot tend to zero. Hence the tadpole \eqref{eq:tadR} requires $Q_2=-KN\sum_i n_i$ to be positive and of order $KN$.

This charge is necessary, but the reverse crossing remains forbidden. In Section~\ref{sec:candidate} each cycle takes the same root at both vacua. The fifth KK tower becomes heavy because $a/b^2$ grows from order $N^{-1/2}$ in the UV to order one in the IR.

\subsection{A family with growing two-brane charge}
\label{sec:candidate}

For small $a/b^2$ in the UV, the four flux ratios on the larger roots must add up to nearly the same value as the other three. Let us take $M=K=4$ and choose
\begin{equation}
 (n_1,\ldots,n_7)=(-5,-5,-9,-10-\epsilon,-9,-1,-1),\qquad \epsilon=N^{-1/2}.
 \label{eq:reverseflux}
\end{equation}
Here $N$ denotes the smallest four-form flux magnitude, so the largest is $(10+\epsilon)N$. For $N=k^2$ with integer $k\geq5$, $Nn_4=-10k^2-k$ and $\sum_i Nn_i=-40N-\sqrt N$. Thus \eqref{eq:tadR} gives $Q_2=160N+4\sqrt N$, as required by \eqref{eq:requiredcharge}. This charge stays fixed along each wall. We include the corresponding tension in \eqref{eq:modelpotential}.

Since $n_3+n_5+n_6+n_7=-20$ and $n_1+n_2+n_4=-20-\epsilon$, we take the larger root for $t_3,t_5,t_6,t_7$ and the smaller one for $t_1,t_2,t_4$. Substituting \eqref{eq:anisperiods} in $\sum_i n_it_i=-2b$ gives
\begin{equation}
 b+2\sqrt{b^2-80a}+\sqrt{b^2-16(10+\epsilon)a}
       =2\sqrt{b^2-144a}+2\sqrt{b^2-16a}.
 \label{eq:reverseroot}
\end{equation}
Interestingly, the \emph{same} choice of roots gives two supersymmetric vacua. To see how the small mismatch between the flux sums enters, let us divide \eqref{eq:reverseroot} by $b$ and expand at small $a/b^2$. The constant terms cancel, while the linear term is $-8\epsilon a/b^2$. The quadratic term involves the difference of the sums of the squared flux ratios, $2\cdot9^2+2-(2\cdot5^2+10^2)=14$ at $\epsilon=0$. Dividing by $8a/b^2$ gives
\begin{equation}
 0=-\epsilon+\bigl[56+O(\epsilon)\bigr]\frac{a}{b^2}
       +O\!\left(\frac{a^2}{b^4}\right)
 \qquad\Longrightarrow\qquad \frac{16a}{b^2}\sim\frac{2\epsilon}{7}\,.
\end{equation}
Thus one solution approaches $a/b^2=0$ as $N$ grows. The second is already present at $\epsilon=0$, where \eqref{eq:reverseroot} has a simple root at $16a/b^2\simeq0.09643796$. In either case, \eqref{eq:anisperiods} fixes the $t_i/b$ and $\prod_i t_i=1$ determines $b$.

To identify the UV vacuum, let us compare the central charges. For the first solution,
\begin{equation}
 \frac{t_{1,2,4}}{b}\sim\frac{2a}{b^2}\sim\frac{\epsilon}{28},\qquad
 \frac{t_{3,5}}{b}\to\frac1{18},\qquad
 \frac{t_{6,7}}{b}\to\frac12\,.
\end{equation}
The three small factors in $\prod_i(t_i/b)$ cancel the three powers of $a/b^2$ in \eqref{eq:directiongap}, giving $ba^3\to18^2/2=162$. For the second solution $ba^3\to161.03339\ldots$. Since $c\propto N^4ba^3$, the first vacuum has the larger central charge and is the UV fixed point. Both vacua exist with this ordering for every $k\geq5$ (Appendix~\ref{app:reversefold}).

Only the fifth circle belongs to three cycles taking the larger root, namely $3,5,6$. In the UV, $t_3t_5t_6/b^3\to1/648$, so \eqref{eq:directiongap} gives
\begin{equation}
 \left(\frac{2\pi L_s}{R_5}\right)^2_{\rm UV}
 \simeq648\pi^2N\left(\frac{\epsilon}{56}\right)^2.
\end{equation}
This explains our choice $\epsilon=N^{-1/2}$, which keeps the fifth tower at the AdS scale. In the IR, $a/b^2$ and all seven $t_i/b$ approach non-zero constants. The fourth circle, common to cycles $2,6,7$, is now the longest. We obtain
\begin{equation}
 (m_1L)_{\rm UV}\longrightarrow\frac{9\pi}{14\sqrt2},\qquad
 (m_1L)_{\rm IR}\sim0.327942\ldots\,\sqrt N .
 \label{eq:reversegaps}
\end{equation}

We can also see why only the fifth tower is light in the UV. The volume constraint $1=\prod_i t_i\sim b^7\epsilon^3$ gives $b\propto N^{3/14}$ and $a\propto N^{-1/14}$. Each of the cycles $1,2,4$ entering $(R_k/R)^2$ contributes an extra factor of $N^{-1/2}$. Directions $2,4,6$ belong to one such cycle each and $1,3,7$ to two each. Using \eqref{eq:fieldsR} we find
\begin{equation}
 R_{1,3,7}\propto N^{1/8},\qquad R_{2,4,6}\propto N^{3/8},\qquad
 R_5\propto L_s\propto N^{5/8},\qquad g_s\propto N^{-5/8}.
\end{equation}
Thus only $R_5$ grows as fast as $L_s$ in the UV. In the IR all seven circumferences grow as $N^{1/4}$, while $g_s\propto N^{-3/4}$ and $L_s\propto N^{3/4}$. The orthonormal components of $H_3$ and $g_sF_4$ vanish at both ends at large $N$. Smearing the sources leaves the distribution of $Q_2$ undetermined. For a single D2 stack carrying the net charge, $g_sQ_2$ would grow as $N^{3/8}$ in the UV and $N^{1/4}$ in the IR.

Let us now connect the vacua. The three pairs of equal fluxes in \eqref{eq:reverseflux} allow us to set $t_1=t_2$, $t_3=t_5$ and $t_6=t_7$ by \eqref{eq:ordering}. In this sector the vacua merge at $\epsilon_c\simeq0.23027$, above all our quantised values $\epsilon=1/k\leq1/5$. Using the continuation argument of Appendix~\ref{app:continuation}, we prove in Appendix~\ref{app:reversefold} that a regular BPS wall connects them for every $k\geq5$.

\begin{figure}[tb]
 \centering
 \includegraphics[width=.95\linewidth]{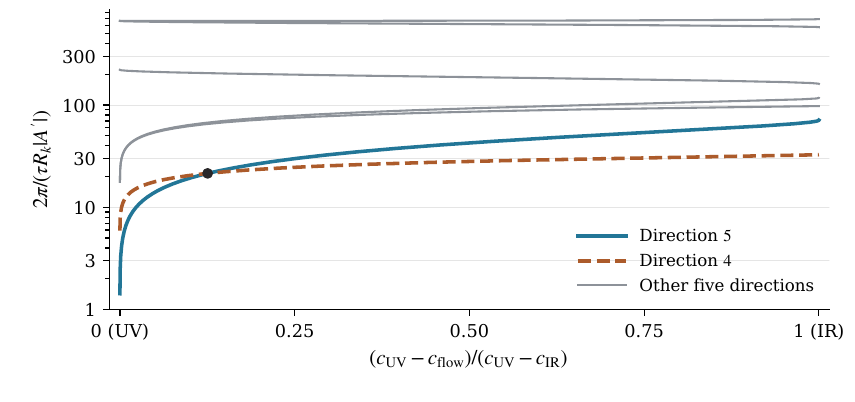}
 \caption{Masses of the first KK modes on the seven circles in units of $|A'|$ for $N=10^4$ and $M=K=4$. The radial cutoffs are given in Appendix~\ref{app:gainnum}. The horizontal axis gives the fraction of the total decrease in $c_{\rm flow}$ from the UV to the IR. At the circled point the first KK modes on the fourth and fifth circles have equal mass.}
 \label{fig:gain}
\end{figure}

Except on the fifth circle, the first KK mass in units of $|A'|$ is at least of order $N^{1/4}$ throughout the flow. To see when the fifth tower becomes heavy, let us again follow the $c$-function as in Section~\ref{sec:loss}. Near the UV, the BPS equations give (Appendix~\ref{app:gaininterior})
\begin{equation}
 1-\frac{c_{\rm flow}}{c_{\rm UV}}
 =7\left(\frac{4a}{b^2}-\frac{\epsilon}{14}\right)^2
 +O\!\left(\left(\epsilon+\frac{4a}{b^2}\right)^3\right).
\end{equation}
Thus, while $a/b^2$ remains of order $\epsilon$, the fractional decrease in $c_{\rm flow}$ is at most of order $\epsilon^2=1/N$. Since $1-c_{\rm IR}/c_{\rm UV}$ approaches a non-zero constant, the same holds for the fraction of the total decrease, which we denote by $\mathcal F\equiv(c_{\rm UV}-c_{\rm flow})/(c_{\rm UV}-c_{\rm IR})$. More generally, Appendix~\ref{app:gaininterior} gives along the wall
\begin{equation}
 \left(\frac{m_{1,E}}{|A'|}\right)^2
 \sim N\left(\frac{a}{b^2}\right)^2
 \sim 1+N\mathcal F.
 \label{eq:reverseinterior}
\end{equation}
The fifth tower is light only during the first $O(1/N)$ fraction of the decrease in $c_{\rm flow}$. Once the fraction in \eqref{eq:reverseinterior} is much larger than $1/N$, the lightest KK mode becomes heavy compared to $|A'|$. After any fixed positive fraction of the decrease, the ratios $m_{{\rm KK},k}/|A'|$ are all of order $\sqrt N$ down to the IR.

The UV region where the tower is light can nevertheless extend over a long radial interval. A gap of order one requires $A-A_{1/2}\gtrsim\sqrt N$. The smallest gap along the wall tends to the UV value $9\pi/(14\sqrt2)$. Along the entire wall we have $g_s\lesssim N^{-5/8}$ and $R_k\gtrsim N^{1/8}$. Since $|A''|/(A')^2$ stays bounded, the same hierarchy holds relative to the radial curvature scale wherever the tower is parametrically heavy.

Figure~\ref{fig:gain} shows the flow for $N=10^4$, with gaps $1.428$ in the UV and $32.744$ in the IR. After about $12.5\%$ of the decrease in $c_{\rm flow}$, the first KK modes on the fifth and fourth circles have equal mass, $m_{1,E}\simeq21.5\,|A'|$. Both towers are already heavy at this point. Further towards the IR the fourth circle sets the gap. Following the fifth tower alone would miss the lightest IR mode. Appendix~\ref{app:gainnum} gives the refined values and cutoff checks.

\section{Discussion}\label{sec:discussion}

We have shown that scale separation can be kept, lost or gained towards the IR along supersymmetric holographic RG flows. In Section~\ref{sec:flow}, the flow $B\to A$ and the six split-flux flows $B_j\to A$ preserve a parametrically large KK gap, scaling as $N^{1/2}$ throughout the flow. In Section~\ref{sec:loss}, we took $n_1=n_2=n_3=-\epsilon$ with $\epsilon\sim N^{-p}$. The seventh KK tower reaches a finite AdS-scale gap in the IR at $p=1/3$ and becomes parametrically light for $1/3 < p < 1/2$. In Section~\ref{sec:bound}, we construct a flow in which a finite UV gap grows to $(m_1 L)_{\mathrm{IR}}\sim N^{1/2}$, and within the class of regular BPS walls considered here, such a parametric increase requires a positive net two-brane charge satisfying $Q_2\gtrsim K N_{\max}$, where $N_{\max}$ is the largest four-form flux integer in absolute value. Throughout each individual wall, all fluxes and source charges remain fixed. Along the walls, we measure the hierarchy using $m_{1,E}/|A'|$, which reduces to $m_1L$ at the AdS endpoints but is neither a conformal dimension nor an eigenvalue of the full fluctuation problem away from fixed points. Our results apply to the three-dimensional $\mathcal{N}=1$ effective theory with smeared sources and untwisted fields. Extending the analysis beyond the smeared-source, untwisted sector remains open as of now. 

\subsection*{Extensions}

A natural question is whether similar phenomena occur in other scale-separated AdS compactifications. In particular, AdS$_4$ compactifications such as DGKT~\cite{DeWolfe:2005uu} provide an interesting starting point for investigating scale separation along AdS$_4$ RG flows, rather than the AdS$_3$ RG flows considered here. A direct analogue would require distinct supersymmetric AdS$_4$ vacua at identical quantised fluxes, connected by regular BPS domain walls.

Our results also suggest the possibility of richer networks of fixed-flux RG flows. Appendix~\ref{app:threechecks} provides a simple example involving both direct and two-step flows among three vacua, although all preserve scale separation. Could more general networks exhibit, for example, sequences of flows in which scale separation is first preserved, then lost, and eventually generated, or distinct paths leading to the same IR fixed points but exhibiting different scale-separation histories? Such networks are an interesting possibility worth investigating. 

\subsection*{CFT perspective}

From the dual CFT perspective, scale separation corresponds to a large gap between operators associated with the light moduli and those associated with the KK tower. Our example in Section~\ref{sec:bound} raises the question of how such a parametrically large operator gap can emerge along an RG flow, particularly since the total relative decrease in the holographic $c$-function is small. This also illustrates that the monotonicity of the $c$-function alone does not determine the evolution of the KK hierarchy.

Conversely, for $1/3 < p < 1/2$, the dimensions of the fixed-momentum spin-two operators associated with the seventh circle tend to $\Delta_j=2$ in the IR for every fixed momentum level $j$. This suggests an effectively four-dimensional bulk regime, although it does not imply an AdS$_4$ isometry. Related work on diagnosing large bulk dimensions from CFT data can be found in Ref.~\cite{Alday:2019qrf}. It would be interesting to investigate whether analogous CFT diagnostics can track the emergence of an extra bulk dimension across an RG flow, using the CFT data of its UV and IR fixed points and the deformation connecting them.

More broadly, identifying microscopic CFTs for scale-separated flux vacua remains an open problem. In DGKT, the integer dimensions of light-modulus operators~\cite{Apers,Apers:2022tfm,Apers:2022vfp}, flux backtracking~\cite{Apers:2025pon} and the possible decoupling of brane degrees of freedom~\cite{Bedroya:2025ltj,Bedroya:2025fie,Apers:2026lgi,Apers:2026ahu} have motivated further investigations. Our results may also provide additional constraints when looking for microscopic CFTs: can the existence and properties of RG flows connecting distinct vacua constrain microscopic CFT constructions beyond matching the data of individual fixed points?

\acknowledgments
We thank Alessandro Tomasiello and Thomas Van Riet for comments on the initial version of the draft. We thank Fien Apers for discussions on scale separation, holography and flux vacua. We acknowledge support from the Czech Science Foundation (GA\v{C}R) through the grant ``One loop in ten and eleven dimensions'' (GA26-22343S). We used OpenAI's ChatGPT and Codex and Anthropic's Claude in preparing the text, checking calculations and searching the literature. The authors take responsibility for the manuscript.

The title of Section~\ref{sec:sixwalls}, \emph{At the End of Many Roads}, is a small tribute to Rabindranath Tagore. In poem~12 of \emph{Gitanjali}, the traveller must knock at many doors before he finds his own. Our six roads begin at distinct UV fixed points and lead to the same IR fixed point, all at a single choice of quantised fluxes.

\appendix

\section{The toroidal \texorpdfstring{$G_2$}{G2} orbifold and its orientifold loci}
\label{app:toroidal}

Let us make explicit the relation between the seven three-cycles of Section~\ref{sec:model}, the O6 loci and the tadpole conditions. We use the unshifted orbifold $X_7=T^7/(\mathbb Z_2)^3$ of Ref.~\cite{Farakos:2020phe}. On the covering torus we take $y^k\sim y^k+1$, $e^k=R_kdy^k$ and $e^{ijk}=e^i\wedge e^j\wedge e^k$. The associative three-form is
\begin{equation}
 \Phi=e^{127}-e^{347}-e^{567}+e^{136}-e^{235}+e^{145}+e^{246}.
 \label{eq:appPhi}
\end{equation}
The generators $g_\alpha,g_\beta,g_\gamma$ reflect the coordinates $(1234)$, $(1256)$ and $(1357)$, respectively. A coordinate three-form is invariant if it contains an even number of indices from each of these sets. This leaves precisely the seven terms in \eqref{eq:appPhi}. On the smooth locus the metric is locally flat and $d\Phi=d\star_7\Phi=0$. For example, $g_\alpha$ fixes sixteen copies of $T^3_{567}$, with local geometry $T^3\times(\mathbb R^4/\mathbb Z_2)$ at a generic point of each fixed torus. We work in the untwisted sector at the orbifold point.

We include the signs in \eqref{eq:appPhi} in the definition of the coordinate forms $\Phi_i$, so that $\Phi_1=dy^{127}$ and $\Phi_2=-dy^{347}$. We orient the cycles $\Sigma_i$ and choose the complementary forms $\Psi_i$ such that $\int_{\Sigma_i}\Phi_j=\int_{T^7}\Phi_i\wedge\Psi_j=\delta_{ij}$. For instance, $\star_7 e^{127}=e^{3456}$ and the volume of the complementary four-torus is $R^7/s_1=R^4/t_1$. More generally, using \eqref{eq:shapesR} we obtain
\begin{equation}
 \Phi=\sum_i R^3t_i\Phi_i,\qquad
 \star_7\Phi=\sum_i\frac{R^4}{t_i}\Psi_i,\qquad \prod_i t_i=1 .
 \label{eq:appdual}
\end{equation}
The involution $\sigma$ reverses all seven coordinates and sends $\Phi$ to $-\Phi$. Its $2^7$ fixed points on the cover give the O2 loci. Composing $\sigma$ with any non-trivial orbifold element leaves three reflections. For example, $\sigma g_\alpha$ reflects $(567)$ and fixes eight four-tori along $(1234)$. These are the O6 loci transverse to $\Sigma_3$. Both types of plane fill the external spacetime. The seven O6 orientations are
\begin{equation}
 \begin{array}{c|ccccccc}
 i&1&2&3&4&5&6&7\\ \hline
 \text{transverse directions}&127&347&567&136&235&145&246\\
 \text{wrapped directions}&3456&1256&1234&2457&1467&2367&1357
 \end{array}
\end{equation}
The pullback of $\star_7\Phi$ gives the volume form on each wrapped four-torus with its calibrated orientation. Integrating the Bianchi identities \eqref{eq:modelbianchi} over the transverse three-cycle $\Sigma_i$ and over $T^7$, respectively, and using \eqref{eq:periods}, we find
\begin{equation}
\begin{aligned}
 0&=MK+\frac{1}{2\pi}\int_{\Sigma_i}j_3=MK-16,\\
 0&=KN\sum_i n_i+\frac{1}{(2\pi)^5}\int_{T^7}j_7=KN\sum_i n_i+Q_2 .
\end{aligned}
\end{equation}
This gives \eqref{eq:tadR} for each of the seven O6 orientations. The net O2/D2 charge $Q_2$ depends only on the sum of the four-form flux integers. It vanishes in Sections~\ref{sec:flow} and~\ref{sec:loss}, equals $160N+4\sqrt N$ for \eqref{eq:reverseflux} and is $7KN$ for the seven equal negative fluxes of Appendix~\ref{app:threechecks}. In each example the charges are fixed along the wall. The integrated equations on the cover do not determine the local distribution of charge, the twisted-sector constraints or the global RR charge lattice on the quotient.

\section{The first massive spin-two fluctuation}
\label{app:spinTwo}

The KK scale used in Section~\ref{sec:charges} is set by the lightest massive spin-two mode which survives the projections of Appendix~\ref{app:toroidal}. At an AdS vacuum in the smeared approximation, the dilaton and warp factor are constant on $X_7$. For a transverse traceless fluctuation $h_{\mu\nu}(x)Y(y)$, the internal wave equation thus reduces to the scalar Laplace equation on the covering torus. In string frame we have
\begin{equation}
 -\sum_{k=1}^7 R_k^{-2}\partial_{y^k}^2 Y=(m^{(s)})^2Y,
 \qquad (m^{(s)})^2=4\pi^2\sum_{k=1}^7 \frac{\ell_k^2}{R_k^2},
 \qquad \ell_k\in\mathbb Z .
 \label{eq:spinTwoLaplacian}
\end{equation}
The constant harmonic gives the massless graviton. The smallest non-zero eigenvalue on the cover comes from one unit of momentum along a longest circle. Since all generators act by reflections without shifts, $\cos(2\pi y^k)$ is invariant for every $k$, whereas $\sin(2\pi y^k)$ is odd under $\sigma$. The projections therefore leave one real harmonic for each longest circle and the KK gap in AdS units is $m_1L=2\pi L_s/R_{\max}$.

To identify the longest circle, recall that the three cycles containing direction $k$ cover every other direction once, as can be seen from \eqref{eq:appPhi}. Their volumes therefore multiply to $R_k^2R^7$. Using \eqref{eq:shapesR}, \eqref{eq:fieldsR} and $L_s=4/(mg_s)$ gives
\begin{equation}
 (R_k/R)^2=\prod_{i:\,k\in I_i}t_i,\qquad
 \left(\frac{2\pi L_s}{R_k}\right)^2
 =\frac{64\pi^2f a^2}{h^2mb}\left(\prod_{i:\,k\in I_i}t_i\right)^{-1} .
 \label{eq:10dKK}
\end{equation}
For example, direction~7 belongs to cycles $1,2,3$, while direction~1 belongs to cycles $1,4,6$. Thus $(R_7/R)^2=t_1t_2t_3$ and $(R_1/R)^2=t_1t_4t_6$. At $A$ and the representative $B$ in \eqref{eq:rootB} we find
\begin{equation}
 \begin{array}{c|cccc}
 k&1,5&2,6&3,7&4\\ \hline
 (R_k/R)^2_A&r^3&r^{-4}&r^3&r^{-4}\\
 (R_k/R)^2_B&t_1^2t_6&t_1^2t_7&t_1^3&t_1t_6t_7
 \end{array}
 \label{eq:spinTwoLengths}
\end{equation}
At $A$ the longest circles are $1,3,5,7$. At $B$ the smaller volume of the sixth cycle lifts the degeneracy, leaving only $3,7$ at the first massive level. Hence
\begin{equation}
 \frac{(m_1L)_B}{(m_1L)_A}
 =\frac{a_B}{a_A}\sqrt{\frac{b_A}{b_B}}
  \left(\frac{r}{(t_1)_B}\right)^{3/2}
 \simeq0.55272847 .
 \label{eq:10dKKratio}
\end{equation}
This reproduces \eqref{eq:gapcomparison}. Using the flux units \eqref{eq:periods} in \eqref{eq:10dKK}, we recover \eqref{eq:directiongap} for the first KK mass on each circle in AdS units, as used in Sections~\ref{sec:loss} and~\ref{sec:bound}. The projection is unchanged along the wall. At fixed $\rho$ we therefore compare $2\pi/(\tau R_{\max})$ with $|A'|$ as in Section~\ref{sec:preservation}. Localising the sources changes the internal wave operator through the backreaction of the bulk fields~\cite{Emelin}.

\section{Asymptotic behaviour and numerical checks}
\label{app:numerics}\label{app:construction}

For the fixed flux ratios of Section~\ref{sec:flow} we solve \eqref{eq:cfunc} by adaptive collocation on an interval of width $\Delta A=A_{\rm UV}-A_{\rm IR}$. At the cutoffs we impose the projections of Section~\ref{sec:wallbvp} using \eqref{eq:wallH}. The integration coordinate is $-2A$ up to a constant. The solver residuals in Table~\ref{tab:bvp} refer to this coordinate, so derivatives with respect to $A$ require a factor of $-2$.

For $B\to A$ and the six flows $B_j\to A$ we fix the translation by specifying the amplitude $\epsilon_{\rm UV}$ of the slowest decaying UV mode. We align different cutoffs at $A_{1/2}$, where $c_{\rm flow}=(c_{\rm UV}+c_{\rm IR})/2$. In the independent integrations we also use $A_{\rm mid}$, where the distances to the two vacua in the scalar metric \eqref{eq:kin} agree. In general these two points differ.

\subsection{The original wall}
\label{app:originalwall}

For the wall of Figure~\ref{fig:wall} we evaluate $G_{IJ}e^I\delta q^J$ as in Section~\ref{sec:wallbvp}, choosing the slowest decaying mode at each end. Since the projection is proportional to $e^{-\lambda A}$ asymptotically, the slope of the logarithm of its absolute value against $A_{1/2}-A$ gives $\lambda$. We find
\begin{equation}
\begin{array}{c|c|c|c}
 & A_{1/2}-A & \text{Fitted slope} & \text{Eigenvalue }\lambda \\
 \hline
 \mathrm{UV}\ (B) & [-20,-12.5] & 0.72016 & 0.72016 \\
 \mathrm{IR}\ (A) & [7.5,13] & -1.09378 & -1.09384
\end{array}
\end{equation}
The slopes agree with the dimensions in Section~\ref{sec:wallbvp} via $\Delta_+=1+|1-\lambda|$ (Appendix~\ref{app:scalarboundary}). As we increase $\Delta A$ and decrease $\epsilon_{\rm UV}$, the largest relative residual on the adaptive grid stays below $10^{-9}$ and the IR endpoint distance falls from $2.89\times10^{-5}$ to $1.09\times10^{-8}$.

\begin{table}[!htbp]
 \centering
 \small
 \begin{tabular}{rrrrr}
  \hline
  $\Delta A$ & $\epsilon_{\rm UV}$ & Radial grid points & Max. relative residual & $\|q(A_{\rm IR})-q_A\|$\\
  \hline
  23.5 & $10^{-4}$ & 914  & $9.97\times10^{-10}$ & $2.89\times10^{-5}$\\
  32.5 & $10^{-6}$ & 1052 & $9.92\times10^{-10}$ & $1.67\times10^{-6}$\\
  43.5 & $10^{-8}$ & 1070 & $9.98\times10^{-10}$ & $1.09\times10^{-8}$\\
  \hline
 \end{tabular}
 \caption{Convergence of the BPS solution as we extend the radial interval and decrease $\epsilon_{\rm UV}$. We compute the relative root-mean-square residual on each grid interval and report the largest value. The last column gives the distance in field space from the IR vacuum at the cutoff $A_{\rm IR}$.}
 \label{tab:bvp}
\end{table}

On a common grid of 281 equally spaced points with $|A-A_{1/2}|\leq7$, the two shorter solutions differ from the longest by less than $3.3\times10^{-12}$ in $c_{\rm flow}/c_A$ and $3.9\times10^{-11}$ in $\log(t_1/t_6)$. For $\Delta A=43.5$ the embedded four-field BPS vector field agrees with the eight-field right-hand side of \eqref{eq:cfunc} to within $5.59\times10^{-15}$ in field-space norm. Differentiating the interpolant with respect to $A$ instead gives a maximum residual of $2.56\times10^{-9}$ on the same grid.

The only perturbation we find that is regular at both ends is the translation mode $\delta q^I\propto dq^I/dA$.\footnote{We integrate the linearised BPS equations along the wall from both ends to $A_{1/2}$. The three regular UV modes and the two regular IR modes span subspaces whose principal angles are $0$ and $89.73^\circ$ for all three choices of cutoffs. Their only common direction is $dq^I/dA$, which generates translations. The four relative-volume modes of the first five cycles decouple along this wall. They grow towards the UV ($\lambda_B\simeq-1.46959$), so UV regularity sets them to zero.} This suggests that the wall is locally isolated up to translations, although other solutions may exist elsewhere in field space.

As an independent check we solve the four-field equations in orthonormal logarithmic coordinates at $M=K=4$, $N=1000$, fixing the translation by matching the two halves at $A_{\rm mid}$. We map each half to a unit interval. For half-widths $21.5385$ and $29.2308$ in $A$ and tolerances $4\times10^{-7}$ and $2\times10^{-8}$, the solver uses $382$ and $1051$ points, respectively. The maximum relative RMS residuals are $3.84\times10^{-7}$ and $2.00\times10^{-8}$, and the distances to the IR vacuum are $1.38\times10^{-10}$ and $3.06\times10^{-14}$. At $601$ equally spaced points in $|A-A_{\rm mid}|\leq17.23$ the maximum distance between the profiles is $2.22\times10^{-9}$. On the finer solution the norm of the residual obtained by differentiating the interpolant in the eight-field equations is below $6.4\times10^{-9}$ at $2201$ sample points. The smallest KK gap on this grid is $10.0017$ at this $N$.

We also transport the three regular UV and six regular IR perturbations of the eight-field system to $A_{\rm mid}$. Combining orthonormal bases for the two spaces gives an $8\times9$ matrix. Halving the maximum step in $A$ from $0.18$ to $0.09$ changes its smallest singular value from $0.99747$ to $0.99760$. This supports the same conclusion about local isolation in the full system.

\subsection{The six split-flux walls}
\label{app:sixchecks}

For \eqref{eq:splitintegers} we compare the eight-field solutions at $(\Delta A,\epsilon_{\rm UV})=(23.5,10^{-4})$ and $(43.5,10^{-8})$. The longer solution has a maximum relative collocation residual below $10^{-9}$ for each wall. At 201 common points in $|A-A_{1/2}|\leq5$ the two values of $c_{\rm flow}/c_A$ differ by less than $6\times10^{-11}$.

At $\Delta A=43.5$ we project the scalar displacement from the IR vacuum onto the eigenvector with $\lambda\simeq-1.03751841$. Fitting the logarithm of the absolute value of this projection at 31 equally spaced points in $12\leq A_{1/2}-A\leq16$, we obtain slopes within $2\times10^{-6}$ of $\lambda$ for all six walls. Extending the interval to $\Delta A=50$ at fixed $\epsilon_{\rm UV}=10^{-8}$ and tightening the solver tolerance to $10^{-10}$ changes each slope by less than $10^{-7}$.

We also evaluate the second-order scalar equations using finite differences for the derivatives of the numerical profiles and the potential obtained by dimensional reduction. The largest absolute residual after division by $W^2$ is below $2.2\times10^{-8}$. An independent integration in terms of the ten-dimensional dilaton and the seven circle radii reproduces the $c$-function at $A_{\rm mid}$ to within $7\times10^{-9}$.

Repeating the transversality test for each of the six walls, now matching the perturbations at $A_{1/2}$, gives smallest singular values between $0.99730$ and $0.99796$. To numerical accuracy the regular subspaces span the eight-dimensional tangent space and intersect only along the translation mode.

\subsection{Three walls with an intermediate fixed point}
\label{app:threechecks}

The flows of Section~\ref{sec:sixwalls} have a common IR fixed point. A different possibility arises for $n_i=-1$ on all seven cycles. We find both a direct flow and two successive flows through an intermediate fixed point. Here $Q_2=7KN$ by \eqref{eq:tadR}. The charge grows with $N$ but is fixed along each wall. As in Section~\ref{sec:candidate}, we restrict ourselves to the eight closed-string scalars of the three-dimensional truncation.

\begin{figure}[!htb]
 \centering
 \includegraphics[width=\linewidth]{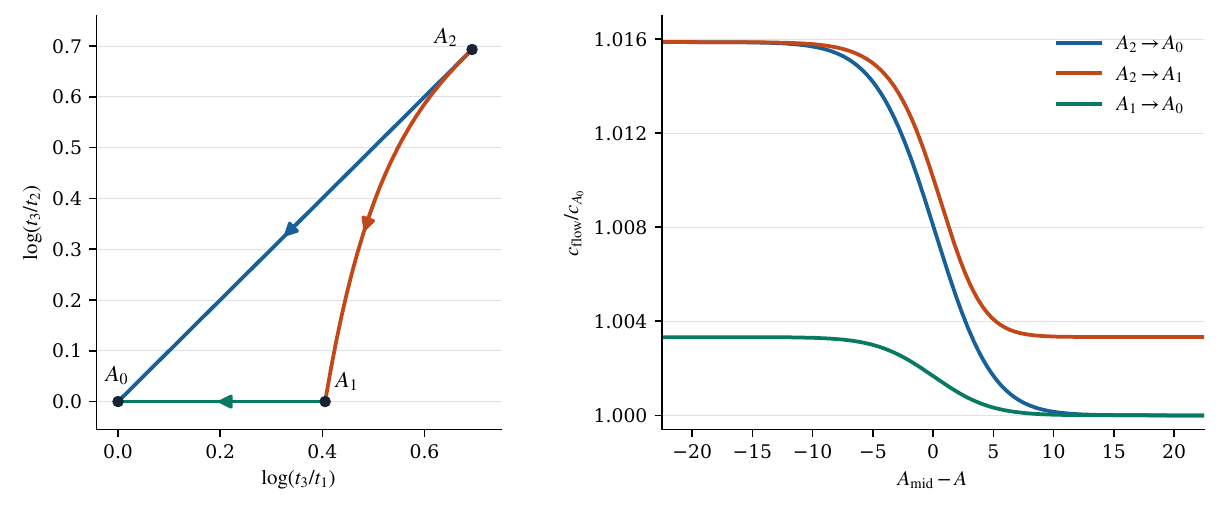}
 \caption{The three flows in \eqref{eq:trianglewalls} for $n_i=-1$. The left panel shows the trajectories projected onto two ratios of cycle volumes, with arrows pointing towards the IR. The right panel shows the three $c$-functions in units of $c_{A_0}$. On each wall, $A_{\rm mid}$ denotes the point equidistant from the two vacua in the scalar metric.}
 \label{fig:triangle}
\end{figure}

Let $A_k$ denote a vacuum in which $k$ of the seven $t_i$ take the smaller root $t_-$ and the remaining $7-k$ take $t_+$. From \eqref{eq:sumst} and \eqref{eq:sumproduct} we obtain
\begin{equation}
 k t_-+(7-k)t_+=2b=4(t_++t_-)\,,\qquad (3-k)t_+=(4-k)t_-\,.
\end{equation}
Since $0<t_-<t_+$, only $k=0,1,2$ are allowed. Using $t_-^k t_+^{7-k}=1$ and \eqref{eq:wstar}, we find
\begin{equation}
 \frac{c_{A_2}}{c_{A_0}}=\frac{64}{63}
 >\frac{c_{A_1}}{c_{A_0}}=\frac{5120}{5103}>1 .
 \label{eq:trianglecharges}
\end{equation}
The $c$-theorem thus allows three distinct flows. Solving the BPS equations numerically, we find all three,
\begin{equation}
 A_2\longrightarrow A_0,\qquad
 A_2\longrightarrow A_1,\qquad A_1\longrightarrow A_0 .
 \label{eq:trianglewalls}
\end{equation}
To see how the trajectories differ, choose cycles $1$ and $2$ to be small at $A_2$ and only cycle $1$ to be small at $A_1$. For the direct flow $A_2\to A_0$ we show the symmetric representative with $t_1=t_2$ along the entire wall. Along $A_2\to A_1$, they separate as $t_2$ approaches the common value of $t_3,\ldots,t_7$. The flow $A_1\to A_0$ then preserves $t_2=\cdots=t_7$. As Figure~\ref{fig:triangle} illustrates, the route via $A_1$ consists of two distinct walls, since each approaches $A_1$ only asymptotically.

All three walls preserve scale separation by Section~\ref{sec:preservation}. For the two leaving $A_2$ we centre the interval at $A_{\rm mid}$. The maximum relative RMS collocation residual is below $10^{-11}$ for both and below $1.1\times10^{-10}$ for $A_1\to A_0$. An independent integration in the seven logarithmic radii and the shifted dilaton agrees in $c_{\rm flow}/c_{\rm IR}$ at $A_{\rm mid}$ to within $3\times10^{-10}$ for each wall. Here $c_{\rm IR}$ refers to each wall's own endpoint, while Figure~\ref{fig:triangle} uses $c_{A_0}$ throughout.

\subsection{The wall with unequal flux powers}
\label{app:anisnum}

For \eqref{eq:anisflux} we impose $t_2=t_3$ and $t_4=t_5=t_6$ and solve for $\log a,\log b$ and three independent shape coordinates in an orthonormal basis of the constrained $\log t_i$. Starting at $\epsilon=1$ we continue through twenty values down to $10^{-6}$. We project out the growing modes at each cutoff and match the two halves at $A_{\rm mid}$, with half-width $22+2|\log\epsilon|$ in $A$. Figure~\ref{fig:loss} uses $A_{1/2}$ as the origin.

For $\epsilon=10^{-2},10^{-4},10^{-6}$ we also solve \eqref{eq:anisroots} independently at 60-digit precision. The two roots for $t_4,t_5,t_6$ nearly coincide at $A$. To avoid cancellations there we solve for $\sqrt{b^2/(4a)-4}$. At both vacua the residuals of the seven quadratics divided by $a$ and of $\prod_i t_i=1$ are below $10^{-45}$. For each circle, the KK masses in AdS units computed from $2\pi L_s/R_k$ and \eqref{eq:directiongap} agree to a relative accuracy better than $10^{-50}$. Varying $p$ at fixed $\epsilon$ in Table~\ref{tab:losschecks} changes $N=\epsilon^{-1/p}$ but leaves the dimensionless profile unchanged.

\begin{table}[htb]
 \centering
 \begin{tabular}{cc|ccc}
 \hline
 $p$ & $N$ & $(m_1L)_{B_1}$ & $(m_1L)_A$ &
 $\displaystyle\min_{A,k}\frac{2\pi}{\tau R_k|A'|}$ \\ \hline
 $1/4$ & $10^{16}$ & $9.069\times10^3$ & $55.54$ & $51.24$ \\
       & $10^{24}$ & $9.069\times10^5$ & $555.4$ & $510.3$ \\
 $1/3$ & $10^{12}$ & $90.69$ & $0.5554$ & $0.5124$ \\
       & $10^{18}$ & $906.9$ & $0.5554$ & $0.5103$ \\
 $2/5$ & $10^{10}$ & $9.069$ & $0.05554$ & $0.05124$ \\
       & $10^{15}$ & $28.68$ & $0.01756$ & $0.01614$ \\ \hline
 \end{tabular}
 \caption{The KK gap $m_1L$ at the two vacua and the minimum of $m_{1,E}/|A'|$ on the numerical grid along the wall for $M=K=4$.}
 \label{tab:losschecks}
\end{table}

At $\epsilon=10^{-6}$ we increase each half-width from $49.6310$ to $54.6310$ and tighten the tolerance from $2\times10^{-8}$ to $2\times10^{-10}$. The maximum relative RMS residual falls from $1.99\times10^{-8}$ to $2.00\times10^{-10}$. On 8001 common points aligned at $A_{1/2}$ the differences are below $2.1\times10^{-10}$ in each $\log a,\log b,\log t_i$ and the relative difference in each $m_{{\rm KK},k}/|A'|$ is below $2.8\times10^{-10}$.

We differentiate the refined interpolant with respect to $-A$ and check the equations for $\log(\sqrt a/t_i)$ and $\log(b/(2\sqrt a))$ obtained from \eqref{eq:riccati} and \eqref{eq:bflow} using $d(-A)/d\rho=W/2$. The maximum absolute residual is $1.1\times10^{-10}$ on the common grid and below $8.5\times10^{-11}$ at one third and two thirds of each grid interval. In Figure~\ref{fig:loss} the ratio $m_{{\rm KK},7}/|A'|$ reaches its minimum at $A_{1/2}-A\simeq13.6895$. For both cutoffs this minimum lies below the IR value.

At $\epsilon=10^{-10}$, corresponding to $N=10^{30}$ for $p=1/3$, the UV and IR gaps are $9.0690\times10^4$ and $0.55536$. The smallest KK gap on the grid is $0.51014$, while on the other six circles $m_{{\rm KK},k}/|A'|$ exceeds $4.69\times10^9$. Increasing each half-width by three units of $A$ and tightening the tolerance to $2.5\times10^{-9}$ changes the five scalar coordinates by less than $4.0\times10^{-10}$ on the common interval.

We also compute $2\nabla\log W$ directly in $\log R,\log\tau,\log t_i$ using \eqref{eq:kin} and projecting onto $\sum_i d\log t_i=0$. At two interior points per interval the largest absolute difference from the interpolated derivative in $-A$ is below $8.7\times10^{-11}$ for $\epsilon=10^{-6}$ and $8.2\times10^{-10}$ for $\epsilon=10^{-10}$.

\subsection{The wall which generates scale separation}
\label{app:gainnum}

For \eqref{eq:reverseflux} the equalities among the cycle volumes in Section~\ref{sec:candidate} leave five independent fields. We integrate the equations for $\log(b/(2\sqrt a))$ and $\log(\sqrt a/t_i)$ with $i=1,3,4,6$. At each end we cut off the same fraction of the interval in $\log(b/(2\sqrt a))$ between the vacua and project the displacement onto the decaying modes. Allowing the radial scale to vary gives profiles at $\epsilon=0.2,0.1,0.05,0.02,0.01$.

Figure~\ref{fig:gain} uses $N=10^4$ with a fractional cutoff of $2\times10^{-3}$. The maximum RMS residual on 648 grid points is $1.87\times10^{-4}$. The Euclidean endpoint distances in the five logarithmic fields are $7.93\times10^{-3}$ (UV) and $2.00\times10^{-2}$ (IR). We normalise the horizontal axis with the exact endpoint central charges. Evaluating \eqref{eq:wallproduct} for all seven circles at 2001 equally spaced points in the integration variable, we find a minimum KK gap of $1.438$ on this interval, compared with $1.428$ at the UV vacuum.

To resolve the crossing of the two lightest KK modes, we use $\log(b/(2\sqrt a))$ as the coordinate and measure each $\log(\sqrt a/t_i)$ relative to the logarithm of the corresponding root in \eqref{eq:boundroots}. With a fractional cutoff of $10^{-7}$ the UV and IR distances are $4.0\times10^{-7}$ and $1.1\times10^{-6}$. Comparing with the solution at cutoff $10^{-6}$, we find that all seven ratios $m_{{\rm KK},k}/|A'|$ agree to within a relative error of $4.2\times10^{-11}$ at $10\,001$ common values of $16a/b^2$. At two interior points per interval the derivative of the interpolant in $-A$ agrees with $2\nabla\log W$ in the original metric to within $1.1\times10^{-10}$ in each component. The two KK modes have equal mass $21.4687\,|A'|$ after $12.5445\%$ of the decrease in $c_{\rm flow}$.

At $N=10^6$ the maximum residual between grid points is below $5.6\times10^{-11}$. When $a/b^2$ has doubled from its UV value, the KK gaps for $N=10^4,10^6$ are $2.8754,2.8580$, respectively. The corresponding values of $\mathcal F$, defined in Section~\ref{sec:candidate}, are $6.60\times10^{-4},6.04\times10^{-6}$, consistent with \eqref{eq:reverseinterior}.

\section{Bounds on KK scales along BPS walls}
\label{app:bound}

As in Sections~\ref{sec:loss} and~\ref{sec:bound}, we follow the ratios $\sqrt a/t_i$ and $b/(2\sqrt a)$ along the wall. Inverting $t_i/\sqrt a$ in \eqref{eq:riccati} and using \eqref{eq:bflow}, we obtain
\begin{equation}
 \begin{aligned}
 \frac{R^{11}}{fg_s^3\sqrt a}\left(\frac{\sqrt a}{t_i}\right)'&=\frac{a}{t_i^2}-\frac{b}{2t_i}-n_i\,,\\
 \frac{R^{11}}{fg_s^3\sqrt a}\left(\log\frac{b}{\sqrt a}\right)'&=\frac{3b}{2\sqrt a}-\sum_i\frac{\sqrt a}{t_i}\,.
 \end{aligned}
 \label{eq:orientedcycleflow}
\end{equation}
Primes denote derivatives with respect to $\rho$, which increases towards the IR. Since the prefactor on the left is positive, the signs of the two derivatives follow directly from the right-hand sides. At a supersymmetric vacuum we recover \eqref{eq:cyclequadratic} and \eqref{eq:sumst}, which together with the volume constraint give
\begin{equation}
 n_i t_i^2+\frac b2 t_i-a=0,\qquad a\sum_i\frac{1}{t_i}=\frac{3b}{2},\qquad \prod_i t_i=1\,.
 \label{eq:auxstation}
\end{equation}

\subsection{The hierarchy along the anisotropic wall}
\label{app:trajectorybound}

We first show that on a regular wall connecting two supersymmetric vacua, $b/(2\sqrt a)$ cannot exceed its larger endpoint value,
\begin{equation}
 \frac{b}{2\sqrt a}\leq\max\left\{\left(\frac{b}{2\sqrt a}\right)_{\rm UV},\left(\frac{b}{2\sqrt a}\right)_{\rm IR}\right\}.
 \label{eq:wallmaximum}
\end{equation}
Suppose instead that $b/(2\sqrt a)$ attains a larger maximum $T$ in the interior. For $n_i<0$, both endpoint values of $\sqrt a/t_i$ lie between $(T\pm\sqrt{T^2+4n_i})/2$, since increasing $T$ lowers the smaller root and raises the larger one. At either root the right-hand side of the first equation in \eqref{eq:orientedcycleflow} is $(T-b/(2\sqrt a))\sqrt a/t_i\geq0$. Thus $\sqrt a/t_i$ cannot cross below the smaller root. Above the larger root it would keep increasing and could never reach its IR value. For $n_i\geq0$ positivity supplies the lower bound and the same upper bound applies.

At the maximum, $(\sqrt a/t_i)'\leq0$ for every $i$. Differentiating the second equation in \eqref{eq:orientedcycleflow} there gives
\begin{equation}
 \frac{R^{11}}{fg_s^3\sqrt a}\left(\log\frac b{\sqrt a}\right)''=-\sum_i\left(\frac{\sqrt a}{t_i}\right)'\geq0\,.
\end{equation}
All seven derivatives must therefore vanish. By uniqueness the solution would be constant, proving \eqref{eq:wallmaximum}.

For \eqref{eq:anisflux}, $b/(2\sqrt a)$ tends to $\sqrt6$ in the UV and to $2$ in the IR as $\epsilon\to0$. At $\sqrt a/t_7=\sqrt{n_7}$ the derivative of $\sqrt a/t_7$ is negative, while both endpoints lie above this value. Hence $\sqrt a/t_7\geq\sqrt{n_7}$ throughout the wall. Applying the same argument to the second equation in \eqref{eq:orientedcycleflow}, we find
\begin{equation}
 \frac{\sqrt{n_7}}{3}\leq\frac b{2\sqrt a}<3
\end{equation}
for sufficiently small $\epsilon$. The roots at $T=3$ keep $\sqrt a/t_i$ finite and bounded away from zero for $i=4,\ldots,7$ and give $\epsilon/3\leq\sqrt a/t_i\leq3$ for $i=1,2,3$. In the UV, $\sqrt a/t_2$ and $\sqrt a/t_3$ take the smaller root. At $\sqrt a/t_i=4\epsilon$ the first right-hand side of \eqref{eq:orientedcycleflow} is $\epsilon(1-2b/\sqrt a+16\epsilon)<0$. Both ratios therefore stay between $\epsilon/3$ and $4\epsilon$.

To compare the KK masses with $|A'|=W/2$, we use \eqref{eq:Wab}. The bounds above give an upper bound on
\begin{equation}
 \frac{R^{11}W}{fg_s^3\sqrt a}=\frac b{\sqrt a}+\sum_i\left(\frac{\sqrt a}{t_i}+\frac{n_i t_i}{\sqrt a}\right).
\end{equation}
For the lower bound, differentiating and using \eqref{eq:orientedcycleflow} gives
\begin{equation}
 \left(\frac{R^{11}W}{fg_s^3\sqrt a}\right)'=
 \frac{R^{11}}{fg_s^3\sqrt a}\sum_i\left[\left(\log\frac{\sqrt a}{t_i}\right)'\right]^2
 +\frac{b}{2\sqrt a}\left(\frac{mg_s^3}{2R^7}-W\right).
 \label{eq:warpbarrier}
\end{equation}
At either vacuum $R^{11}W/(fg_s^3\sqrt a)=b/(2\sqrt a)$. Whenever the former falls below the latter, the right-hand side of \eqref{eq:warpbarrier} is positive. Thus both obey the same positive lower bound. Replacing $R_{\max}$ by $R_k$ in \eqref{eq:uniformgap}, we obtain at any point along the flow
\begin{equation}
 \left(\frac{2\pi}{\tau R_k|A'|}\right)^2
 =\frac{64\pi^2 N}{MK^2}\,\frac{\sqrt a}{b}
 \left(\frac{mg_s^3}{2R^7W}\right)^2\prod_{i:\,k\in I_i}\frac{\sqrt a}{t_i}\,.
 \label{eq:wallproduct}
\end{equation}
For $k\leq6$ the product contains two factors of order one and one from the first three cycles. For $k=3,4,5,6$ the latter is $\sqrt a/t_2$ or $\sqrt a/t_3$, so the product is of order $\epsilon$. For $k=1,2$ it is at least of this order. The product for the seventh circle, $a^{3/2}/(t_1t_2t_3)$, is at most of order $\epsilon^2$. Its lower bound is of order $\epsilon^3$ and is attained parametrically in the IR. Thus the seventh tower is the lightest and we recover \eqref{eq:uniformanis}.

Finally, using $\prod_i t_i=1$, we have
\begin{equation}
 g_s^4\propto N^{-3}\frac{b}{a^4}\,,\qquad
 R_k^4\propto N\frac{b}{\sqrt a}\prod_{i:\,k\notin I_i}\frac{\sqrt a}{t_i}
 \prod_{i:\,k\in I_i}\frac{t_i}{\sqrt a}\,.
\end{equation}
At most two of the first three cycles occur in the first product for a transverse direction and none for direction~7. This gives the uniform bounds on $g_s$ and $R_k$ quoted in the text. The bounds on $\sqrt a/t_i$ and $n_it_i/\sqrt a$ also bound the orthonormal components of $H_3$ and $g_sF_4$ by a constant times $mg_s$. In string-frame proper radial distance, $d/dr_s=\tau\,d/d\rho$ and $\tau fg_s^3\sqrt a/R^{11}=mg_s\sqrt a/b$. By \eqref{eq:orientedcycleflow} the first derivatives of $\log R_k$, $\log g_s$ and $A$ with respect to $r_s$ are $O(mg_s)$. Differentiating once more gives $O((mg_s)^2)$ for the second derivatives and hence for the orthonormal components of the string-frame Riemann tensor in the smeared solution. This estimate does not include localised source cores.

The relation to the holographic $c$-function follows from \eqref{eq:Wab}, \eqref{eq:cfunc} and \eqref{eq:wallproduct}. On any BPS wall we have
\begin{equation}
 \left(\frac{2\pi}{\tau R_k|A'|}\right)^2
 =\frac{64\pi^2 N}{MK^2}\,\frac{G_3m^2h^3\,c_{\rm flow}}{6f^4}\,
 \frac{a}{b^2}\,\frac{mg_s^3}{2R^7W}\prod_{i:\,k\notin I_i}\frac{t_i}{\sqrt a}\,.
 \label{eq:cfunctiongap}
\end{equation}
For $k=7$ the product reduces to $t_4t_5t_6t_7/a^2$ and stays of order one, as do $a/b^2$ and $mg_s^3/(2R^7W)$. Since $c_{\rm IR}/c_{\rm UV}$ scales as $N^{-p}$ by \eqref{eq:anischarge}, we obtain \eqref{eq:neutralgapc}. The same bounds in \eqref{eq:orientedcycleflow} keep the logarithmic scalar derivatives with respect to $A$ finite and hence bound $|A''|/(A')^2$.

By \eqref{eq:wallproduct} and \eqref{eq:cfunctiongap}, $\sqrt a/t_1$ scales as $c_{\rm flow}/c_{\rm UV}$ up to factors of order one. It is therefore of order one at $A_{1/2}$, whereas a bounded KK gap requires $\sqrt a/t_1\lesssim N^{-(1-2p)}$. Since $|d\log(\sqrt a/t_1)/dA|$ stays bounded, $A_{1/2}-A\gtrsim\log N$ for $1/3\leq p<1/2$.

\subsection{The endpoint bound for subleading total charge}
\label{app:endpointcharge}

As in Section~\ref{sec:bound}, we fix $M,K$ and take $N$ to be the largest absolute four-form flux integer. Thus $\max_i|n_i|=1$ and, for subleading two-brane charge, $\sum_i n_i=-Q_2/(KN)\to0$. If \eqref{eq:endpointbound} fails, we can choose a subsequence along which the ratio of IR to UV gaps diverges. Passing to a further subsequence, we may fix the root choices at each end, take each $n_i$ to have a limit and take each endpoint value of $b/\sqrt a$ to be bounded or to diverge. The two roots of \eqref{eq:auxstation} for $\sqrt a/t_i$ are
\begin{equation}
 \left(\frac{\sqrt a}{t_i}\right)_{\!\pm}=\frac{b}{4\sqrt a}\left(1\pm\sqrt{1+\frac{16a}{b^2}n_i}\right).
 \label{eq:boundroots}
\end{equation}
We refer to the $+$ and $-$ signs in \eqref{eq:boundroots} as the upper and lower roots, respectively. The lower root is positive only for $n_i<0$ and corresponds to the larger cycle volume $t_i^+$.

\subsubsection*{A one-way restriction on the roots}
Since $\max_i|n_i|=1$ and $\sum_i n_i\to0$, some $n_j\geq1/7$ for sufficiently large $N$. At either vacuum $\sqrt a/t_j>\sqrt{n_j}$. At equality its derivative is negative by \eqref{eq:orientedcycleflow}, so a solution crossing this value could never reach the IR vacuum. Hence $\sqrt a/t_j\geq1/\sqrt7$ throughout the wall. Similarly, $3b/(2\sqrt a)=\sum_i\sqrt a/t_i>1/\sqrt7$ at both ends and $(b/\sqrt a)'<0$ at $3b/(2\sqrt a)=1/\sqrt7$. Thus $b/(2\sqrt a)\geq1/(3\sqrt7)$ everywhere.

Now take $n_i\to0^-$. Since $b/(2\sqrt a)>1/8$, at $\sqrt a/t_i=1/16$ the first right-hand side of \eqref{eq:orientedcycleflow} is less than $-1/256+|n_i|<0$ for sufficiently large $N$. At both ends the lower root in \eqref{eq:boundroots} tends to zero, whereas the upper root is at least $b/(4\sqrt a)>1/16$. Thus a cycle taking the larger volume $t_i^+$ in the UV must also take it in the IR.

\subsubsection*{A divergent endpoint}
At a vacuum, dividing the quadratics in \eqref{eq:auxstation} by $t_i^2$ and summing gives
\begin{equation}
 \sum_i\frac{2a}{bt_i}=3\,,\qquad \sum_i\left(\frac{2a}{bt_i}\right)^2=3+\frac{4a}{b^2}\sum_i n_i\,.
 \label{eq:boundmoments}
\end{equation}
If $b/\sqrt a\to\infty$, each $2a/(bt_i)$ tends to $1$ or $0$. Exactly three cycles take the upper root and four take the lower one. For the upper root, \eqref{eq:boundroots} gives $2a/(bt_i)=1+4n_i a/b^2-16n_i^2a^2/b^4+O(a^3/b^6)$ uniformly for $|n_i|\leq1$. The two values of $2a/(bt_i)$ add up to one. Substituting in the first sum in \eqref{eq:boundmoments}, we find
\begin{equation}
 \frac{b^2}{4a}\left(\sum_i n_i+2\sum_{\rm lower}|n_i|\right)
 =\sum_{\rm upper}n_i^2-\sum_{\rm lower}n_i^2+O(a/b^2)\,.
 \label{eq:boundexpansion}
\end{equation}
The bracket tends to zero. Since $\sum_i n_i\to0$, all four coefficients on the lower roots tend to zero. At least one coefficient on an upper root then has modulus one, so the right-hand side is bounded away from zero. In particular, if $b/\sqrt a$ diverges at both ends with the same four lower roots, its IR to UV ratio tends to one.

\subsubsection*{Comparison of endpoints}
By \eqref{eq:directiongap} the squared mass of the first KK mode on the $k$th circle in AdS units is proportional to $N(\sqrt a/b)\prod_{i:\,k\in I_i}(\sqrt a/t_i)$. We compare this mass at the two vacua for the longest UV circle, passing to a subsequence on which $k$ is fixed.

\begin{enumerate}
\item At both ends $b/\sqrt a$ is bounded. For $n_i\to0^-$ a cycle taking the lower UV root retains it in the IR and $\sqrt a/t_i$ is of order $|n_i|$ at both ends by \eqref{eq:boundroots}. Every other UV root is bounded away from zero and every IR root is bounded above. The IR to UV ratio of each factor is therefore bounded, giving \eqref{eq:endpointbound}.

\item Only the UV value of $b/\sqrt a$ diverges. The four cycles taking the lower root in the UV retain it in the IR, where all four roots tend to zero. At the bounded IR endpoint the three remaining values of $2a/(bt_i)$ would have sum and sum of squares tending to $3$ by \eqref{eq:boundmoments}. Their squared deviations from $1$ then sum to zero in the limit. Thus all seven $n_i=a/t_i^2-b/(2t_i)$ would tend to zero, contradicting the normalisation.

\item Both values diverge. The same four cycles take the lower root at both ends. By \eqref{eq:boundexpansion} the IR to UV ratio of $b/\sqrt a$ tends to one. The upper roots are asymptotic to $b/(2\sqrt a)$ and the lower ones to $2|n_i|\sqrt a/b$, even when $|n_i|$ tends to zero arbitrarily fast. For each circle the ratio of the IR to the UV KK mass in AdS units therefore tends to one.

\item Only the IR value of $b/\sqrt a$ diverges. If a cycle containing the longest UV circle takes the lower root with $n_i\to0^-$, the IR to UV ratio of its factor is $O((\sqrt a/b)_{\rm IR})$. Each of the other two ratios is at most $O((b/\sqrt a)_{\rm IR})$. The extra factor $\sqrt a/b$ in the squared gap then bounds the ratio. Otherwise the smallest UV gap is of order $\sqrt N$. Choose an IR circle contained in a cycle with a lower root. One factor is $O(\sqrt a/b)$ and the other two are at most $O(b/\sqrt a)$, so the IR gap is at most $O(\sqrt N)$.
\end{enumerate}
These cases exhaust the subsequences and contradict a divergent ratio, proving \eqref{eq:endpointbound}.

\subsubsection*{Sign of the charge required for enhancement}
We now drop the assumption $\sum_i n_i\to0$ and keep $\max_i|n_i|=1$. The crossing argument at $\sqrt a/t_i=1/16$ still requires a uniform positive lower bound on $b/(2\sqrt a)$. If some $n_i\geq1/7$, the argument above gives $b/(2\sqrt a)\geq1/(3\sqrt7)$. Otherwise the normalisation requires a coefficient $-1$ and $\sum_i n_i\leq-1/7$. At an interior minimum of $b/\sqrt a$, we have $\sum_i\sqrt a/t_i=3b/(2\sqrt a)$ and
\begin{equation}
 0\leq\left(\frac{R^{11}}{fg_s^3\sqrt a}\right)^2\left(\log\frac b{\sqrt a}\right)''
 =\frac{3b^2}{4a}+\sum_i n_i-\sum_i\frac{a}{t_i^2}
 \leq\frac{3b^2}{7a}+\sum_i n_i\,.
\end{equation}
The same inequalities hold at either critical point. Thus $b/(2\sqrt a)\geq1/\sqrt{12}$ in this case and the restriction on the roots for $n_i\to0^-$ holds for either sign of the total charge.

Suppose that the ratio of IR to UV gaps diverges. If $b/\sqrt a$ were bounded in the UV on a subsequence, cases~1 and~4 would bound the ratio, since they use only the restriction just derived. Thus $b/\sqrt a\to\infty$ in the UV. By \eqref{eq:boundexpansion}, $\sum_i n_i+2\sum_{\rm lower}|n_i|\to0$ there. Hence $\sum_i n_i$ cannot approach a positive value, while a subsequence tending to zero is excluded by \eqref{eq:endpointbound}. The flux sum must therefore be negative and bounded away from zero for sufficiently large $N$. Using $Q_2=-KN\sum_i n_i$ gives \eqref{eq:requiredcharge}.

\subsubsection*{Bounds on the KK gap along the flow}
Suppose both endpoint values of $b/\sqrt a$ are uniformly bounded with $\max_i|n_i|=1$. By \eqref{eq:wallmaximum} and the preceding lower bound, $1/8<b/(2\sqrt a)<T$ throughout the wall for some fixed upper bound $T$. For $n_i<0$ the smaller root at $T$ gives $\sqrt a/t_i\geq|n_i|/T$. If $n_i\to0^-$ and the cycle takes the lower root in the UV, then at $\sqrt a/t_i=16|n_i|$ the derivative of $\sqrt a/t_i$ is negative for sufficiently large $N$. Thus $\sqrt a/t_i\leq16|n_i|$ throughout the wall.

If instead the cycle takes the upper root in the IR and $|n_i|\to0$, the derivative at $\sqrt a/t_i=1/16$ is negative, so a trajectory ending above this value must stay above it. The same argument covers all $n_i\geq0$, since the positive IR root is at least $b/(2\sqrt a)$. For negative $n_i$ bounded away from zero the two roots at $T$ suffice. These bounds on $\sqrt a/t_i$ and $n_it_i/\sqrt a$ bound $R^{11}W/(fg_s^3\sqrt a)$ from above, while \eqref{eq:warpbarrier} bounds it away from zero.

Consequently, on each subsequence considered above, $\sqrt a/t_i$ is bounded below by a positive multiple of its IR value and above by a positive multiple of its UV value. Applying \eqref{eq:wallproduct} to each direction and taking the minimum gives
\begin{equation}
  (m_1L)_{\rm IR}\ \lesssim\ \frac{m_{1,E}(\rho)}{|A'(\rho)|}\ \lesssim\ (m_1L)_{\rm UV}
\end{equation}
uniformly in $\rho$ and $N$. In this bounded case, separation at the IR endpoint ensures separation throughout the wall. If the KK gap is bounded in the UV, it remains bounded along the entire flow. For $\sum_i n_i\to0$, the endpoint bound \eqref{eq:endpointbound} still applies when $b/\sqrt a$ diverges at either end.

\subsection{The hierarchy along the flow with growing two-brane charge}
\label{app:gaininterior}

For \eqref{eq:reverseflux} we again take $N$ to be the smallest absolute four-form flux integer. As in Section~\ref{sec:candidate} we sum over all seven cycles, including the multiplicities from $t_2=t_1$, $t_5=t_3$ and $t_7=t_6$.

These equalities hold on every regular wall between the chosen vacua. For $n_i=n_j$, \eqref{eq:orientedcycleflow} gives
\begin{equation}
 \frac{R^{11}}{fg_s^3\sqrt a}\left(\frac{\sqrt a}{t_i}-\frac{\sqrt a}{t_j}\right)'
 =\left(\frac{\sqrt a}{t_i}+\frac{\sqrt a}{t_j}-\frac b{2\sqrt a}\right)
 \left(\frac{\sqrt a}{t_i}-\frac{\sqrt a}{t_j}\right).
\end{equation}
Cycles 1 and 2 take the upper root of \eqref{eq:boundroots} in the IR, where the coefficient of the difference is positive. The difference can decay there only if it vanishes identically. Cycles 3 and 5, and 6 and 7, take the lower roots in the UV, where the coefficient is negative. The same argument applies towards the UV. The ordering $t_1<t_4<t_3<t_6$ at both ends is preserved since at equality the derivative of each adjacent difference has a fixed, nonzero sign.

To control the evolution between the two vacua we use the monotone function of Appendix~\ref{app:continuation}. At a vacuum \eqref{eq:periodlyapunov} gives $V_*=\sum_i n_i\log(t_i/\sqrt a)+\tfrac12\sum_i n_i$. In the UV the three upper roots of \eqref{eq:boundroots} are asymptotic to $b/(2\sqrt a)$ and the four lower ones to $2|n_i|\sqrt a/b$. The coefficient of $\log(b/(2\sqrt a))$ in $V_{\rm UV}$ is $\epsilon$, with $(b/(2\sqrt a))_{\rm UV}\sim\sqrt{14/\epsilon}$. The IR point stays finite. Thus $V_{\rm IR}-V_{\rm UV}$ is bounded independently of $N$. Integrating \eqref{eq:perioddissipation} gives
\begin{equation}
 \int_{-\infty}^{+\infty}\!d\rho\,\frac{R^{11}}{fg_s^3\sqrt a}
 \left\{\frac b{2\sqrt a}\left[\left(\log\frac b{\sqrt a}\right)'\right]^2
 +\sum_i\frac{\sqrt a}{t_i}\left[\left(\log\frac{\sqrt a}{t_i}\right)'\right]^2\right\}
 =V_{\rm IR}-V_{\rm UV}=O(1).
 \label{eq:reverseenergy}
\end{equation}
By Cauchy--Schwarz, the square of the variation of $\sqrt{b/(2\sqrt a)}$ or $\sqrt{\sqrt a/t_i}$ on any interval is bounded by a constant times $\int (fg_s^3\sqrt a/R^{11})\,d\rho$ over that interval. In particular, on intervals for which this integral is one, the variations are bounded independently of $N$.

Let us first consider points $\rho_0$ along the flow at which $b/\sqrt a\to\infty$ as $N\to\infty$. We take two consecutive intervals of the above size on either side of $\rho_0$. Across all four intervals the fractional change in $b/\sqrt a$ tends uniformly to zero. On the inner two intervals $\sqrt a/t_i$ is at most of order $b/\sqrt a$. Indeed, if it exceeded four times the central value of $b/(2\sqrt a)$, the first right-hand side of \eqref{eq:orientedcycleflow} would be at least $a/(2t_i^2)$. Integrating towards the IR would then give a divergence before the end of the outer interval. By \eqref{eq:reverseenergy} each $2a/(bt_i)$ therefore has a constant uniform limit on the inner intervals after passing to a subsequence. Integrating the first equation of \eqref{eq:orientedcycleflow} divided by the central value of $b^2/(4a)$ and the second divided by that of $b/(2\sqrt a)$, we obtain
\begin{equation}
 \frac{2a}{bt_i}\left(\frac{2a}{bt_i}-1\right)\to0,\qquad \sum_i\frac{2a}{bt_i}\to3\,.
\end{equation}
Thus $2a/(bt_i)\to1$ on precisely three cycles, which by the ordering and multiplicities must be $1,2,4$. On the remaining four cycles we have
\begin{equation}
 \frac{R^{11}}{fg_s^3\sqrt a}\left(\frac{\sqrt a}{t_i}\right)'
 +\left(\frac b{2\sqrt a}-\frac{\sqrt a}{t_i}\right)\frac{\sqrt a}{t_i}=|n_i|\,.
\end{equation}
The coefficient in parentheses is uniformly asymptotic to the central value of $b/(2\sqrt a)$. Integrating towards $\rho_0$ from the UV side suppresses the initial value exponentially and gives $b/(2t_i)\to|n_i|$. All subsequences give the same limits. Consequently, whenever $b/\sqrt a\to\infty$,
\begin{equation}
 \frac{2R^7W}{mg_s^3}=2+\sum_i\left(\frac{2a}{bt_i}+\frac{2n_it_i}{b}\right)\to 2+3-4=1\,.
\end{equation}

If instead $b/\sqrt a$ stays bounded at $\rho_0$, \eqref{eq:reverseenergy} ensures that it remains bounded on the adjacent intervals. Towards the IR the same argument bounds $\sqrt a/t_i$ above. Towards the UV positivity bounds it below, since the first right-hand side of \eqref{eq:orientedcycleflow} is at least $|n_i|/2$ for sufficiently small $\sqrt a/t_i$. The minimum estimate in Appendix~\ref{app:endpointcharge} and \eqref{eq:warpbarrier} supply the lower bounds on $b/\sqrt a$ and $R^{11}W/(fg_s^3\sqrt a)$. Combining the two regimes, we find that the following quantities remain bounded above and away from zero throughout the wall,
\begin{equation}
 \frac{2a}{bt_i}\quad(i=1,2,4),\qquad
 \frac b{2t_i}\quad(i=3,5,6,7),\qquad \frac{2R^7W}{mg_s^3}\,.
\end{equation}
Each triple in \eqref{eq:wallproduct} contains zero, one or two of the cycles $1,2,4$. For the corresponding circles $k=5$, $k=2,4,6$ and $k=1,3,7$, the ratios $m_{{\rm KK},k}/|A'|$ are therefore of order $\sqrt N\,4a/b^2$, $\sqrt N\,2\sqrt a/b$ and $\sqrt N$. Since $b/(2\sqrt a)\leq(b/(2\sqrt a))_{\rm UV}\sim\sqrt{14}\,N^{1/4}$, the six KK towers with $k\neq5$ remain parametrically heavy throughout the flow. The KK gap is of order $\sqrt N\,4a/b^2$ even when another circle becomes the longest. In particular, whenever $b/\sqrt a\to\infty$, the lightest KK mode comes from the fifth circle and
\begin{equation}
 \frac{m_{1,E}}{|A'|}=
 \left(\frac{9\pi}{\sqrt2}+o(1)\right)\sqrt N\,\frac{4a}{b^2}\,.
\end{equation}
The coefficient follows from $a^{3/2}/(t_3t_5t_6)\sim81(2\sqrt a/b)^3$ and $M=K=4$. A bounded gap requires $b/\sqrt a\to\infty$. By \eqref{eq:wallmaximum} the gap cannot fall below $9\pi/(14\sqrt2)$ by a finite amount as $N\to\infty$. The UV gap itself tends to this value, so the smallest gap along the wall has the same limit. This argument does not require monotonicity of the individual KK eigenvalues.

To relate the gap to the decrease in the central charge, we use \eqref{eq:Wab} and \eqref{eq:cfunc} along the wall,
\begin{equation}
 \frac{G_3m^2h^3}{6f^4}\,c_{\rm flow}=ba^3\,\frac{mg_s^3}{2R^7W}\,.
\end{equation}
Whenever $b/\sqrt a\to\infty$, the product of the seven ratios $\sqrt a/t_i$ gives $a^{7/2}\sim81(2\sqrt a/b)$ and hence $ba^3\to162$. Since $2R^7W/(mg_s^3)\to1$, the left-hand side tends to its UV value $162$, whereas its IR limit is $161.03339\ldots$. Hence once any fixed positive fraction $\mathcal F$ of the total decrease in $c_{\rm flow}$ has taken place, $b/\sqrt a$ stays bounded and all seven ratios $m_{{\rm KK},k}/|A'|$ are of order $\sqrt N$ down to the IR.

\subsubsection*{The size of the UV region}
To determine what fraction of the decrease in $c_{\rm flow}$ occurs while the fifth tower is light, we need the first correction to $c_{\rm flow}/c_{\rm UV}$ at large $b/\sqrt a$. On the intervals considered above the estimates hold uniformly by \eqref{eq:reverseenergy}, and $\int (mg_s^3/(2R^7))\,d\rho$ is of order $b/\sqrt a$. For $i=1,2,4$, \eqref{eq:orientedcycleflow} gives
\begin{equation}
 \frac{2R^7}{mg_s^3}\left(\frac{2a}{bt_i}\right)'=
 \frac{2a}{bt_i}\left[\frac{2a}{bt_i}-1+\sum_j\frac{2a}{bt_j}-3\right]+\frac{4a}{b^2}|n_i|\,.
\end{equation}
The four contributions to the sum from $j=3,5,6,7$ are $O(a/b^2)$. The matrix multiplying the three differences $2a/(bt_i)-1$ tends to the identity plus the matrix with all entries equal to one. Its symmetric part is therefore uniformly positive. Integrating backwards towards the UV suppresses the initial differences exponentially and gives $2a/(bt_i)=1+O(a/b^2)$. On the other four cycles we have
\begin{equation}
 \frac{2R^7}{mg_s^3}\left(\frac b{2t_i}\right)'=
 |n_i|-\frac b{2t_i}+\frac b{2t_i}\left[\frac{2a}{bt_i}+3-\sum_j\frac{2a}{bt_j}\right].
\end{equation}
The bracket is now $O(a/b^2)$. Integrating towards the IR gives $b/(2t_i)=|n_i|+O(a/b^2)$.

Writing the bounded corrections as $\delta_i$, we have
\begin{equation}
 \frac{2a}{bt_i}=1+\frac{4a}{b^2}\delta_i\quad(i=1,2,4),\qquad
 \frac b{2t_i}=|n_i|\left(1+\frac{4a}{b^2}\delta_i\right)\quad(i=3,5,6,7).
\end{equation}
For $i=1,2,4$ the first equation gives
\begin{equation}
 \frac{2R^7}{mg_s^3}\delta_i'=\delta_i+\sum_{j=1,2,4}\delta_j+|n_i|+20+O(a/b^2),
\end{equation}
where $20=|n_3|+|n_5|+|n_6|+|n_7|$. The same backward estimate gives $\delta_i=-|n_i|+\epsilon/4+O(a/b^2)$ and hence
\begin{equation}
 \frac{2R^7}{mg_s^3}\left(\log\frac b{\sqrt a}\right)'=\frac{\epsilon a}{b^2}+O(a^2/b^4)\,.
\end{equation}
On the remaining four cycles $(2R^7/(mg_s^3))\delta_i'=-\delta_i+|n_i|+\epsilon/4+O(a/b^2)$, giving $\delta_i=|n_i|+\epsilon/4+O(a/b^2)$.

In $ba^3/162$ and $2R^7W/(mg_s^3)$ the coefficients of $4a/b^2$ are $\sum_i\delta_i$ and $\sum_i\delta_i-\epsilon$, respectively. Keeping the full $\delta_i$ in these terms, the coefficients of $(4a/b^2)^2$ tend to $-157$ and $-150$, as follows from the limiting values $(-5,-5,9,-10,9,1,1)$ of the seven $\delta_i$. Taking the ratio, we obtain
\begin{equation}
 \frac{G_3m^2h^3}{6f^4}\,\frac{c_{\rm flow}}{162}
 =1+\frac{4\epsilon a}{b^2}-7\left(\frac{4a}{b^2}\right)^2
 +O\!\left(\frac{\epsilon a^2}{b^4}+\frac{a^3}{b^6}\right).
\end{equation}
At the UV vacuum $(4a/b^2)_{\rm UV}=\epsilon/14+O(\epsilon^2)$, so the right-hand side is $1+\epsilon^2/28+O(\epsilon^3)$. We thus find
\begin{equation}
 1-\frac{c_{\rm flow}}{c_{\rm UV}}
 =7\left(\frac{4a}{b^2}-\frac{\epsilon}{14}\right)^2
 +O\!\left(\left(\epsilon+\frac{4a}{b^2}\right)^3\right).
\end{equation}

For $\epsilon\ll4a/b^2\ll1$ the fractional decrease is asymptotic to $7(4a/b^2)^2$. For $4a/b^2=O(\epsilon)$ it is $O(\epsilon^2)$, with $4a/b^2\geq(4a/b^2)_{\rm UV}$ by \eqref{eq:wallmaximum}. When $4a/b^2$ first reaches a sufficiently small fixed positive value from the UV, the decrease is bounded away from zero. Since $c_{\rm flow}$ decreases monotonically, this remains true all the way to the IR.

Since $1-c_{\rm IR}/c_{\rm UV}$ has a finite positive limit, $\epsilon^2+\mathcal F$ is therefore of order $(4a/b^2)^2$ throughout the wall. Using $\epsilon=N^{-1/2}$ gives \eqref{eq:reverseinterior}. In particular, when $N\mathcal F$ stays bounded, $4a/b^2=O(\epsilon)$. Taking the square root with the sign fixed by \eqref{eq:wallmaximum}, we obtain
\begin{equation}
 \frac{m_{1,E}}{|A'|}=\frac{9\pi}{14\sqrt2}
   +\frac{9\pi}{\sqrt{14}}\sqrt{N\left(1-\frac{c_{\rm flow}}{c_{\rm UV}}\right)}+o(1).
\end{equation}
No monotonicity of individual KK masses was assumed.

Let us now express the bound in terms of the warp factor $A$. At the midpoint $A_{1/2}$ of the change in $c_{\rm flow}$ we have $(b/\sqrt a)_{1/2}=O(1)$. Applying Cauchy--Schwarz to \eqref{eq:reverseenergy} between $A_{1/2}$ and $A$ and using $|A'|=W/2$, we find
\begin{equation}
\begin{gathered}
 \left|\frac b{2\sqrt a}-\left(\frac b{2\sqrt a}\right)_{\!1/2}\right|^2
 \lesssim\left|\int_{A_{1/2}}^A\frac{mg_s^3}{R^7W}\,dA\right|
 \lesssim |A-A_{1/2}|\,,\\
 \frac{m_{1,E}}{|A'|}\gtrsim\frac{\sqrt N}{1+|A-A_{1/2}|}\,.
\end{gathered}
\end{equation}
Thus the KK gap grows without bound whenever $|A-A_{1/2}|/\sqrt N\to0$ and is of order $\sqrt N$ for fixed $A-A_{1/2}$. The tower can remain light towards the UV only for $A-A_{1/2}\gtrsim\sqrt N$.

Finally $ba^3$ stays of order one. Using \eqref{eq:fieldsR} and \eqref{eq:10dKK} and grouping the circles as in the gap estimate above, we find up to factors of order one
\begin{equation}
 \begin{aligned}
 g_s&\sim N^{-3/4}\left(\frac b{2\sqrt a}\right)^{1/2},&
 R_5&\sim N^{1/4}\left(\frac b{2\sqrt a}\right)^{3/2},\\
 R_{2,4,6}&\sim N^{1/4}\left(\frac b{2\sqrt a}\right)^{1/2},&
 R_{1,3,7}&\sim N^{1/4}\left(\frac b{2\sqrt a}\right)^{-1/2}.
 \end{aligned}
\end{equation}
Since $b/\sqrt a\lesssim N^{1/4}$, we have $g_s\lesssim N^{-5/8}$ and $R_k\gtrsim N^{1/8}$ throughout the wall.

The ratios $2a/(bt_i)$ and $2n_it_i/b$ stay bounded. By \eqref{eq:orientedcycleflow} the logarithmic scalar derivatives with respect to $\rho$ are therefore $O(mg_s^3/R^7)$. Since $2R^7W/(mg_s^3)$ is bounded away from zero, the corresponding derivatives in $A$ are bounded. By \eqref{eq:bps} this also bounds $|A''|/(A')^2$. In string-frame proper radial distance $d/dr_s=\tau\,d/d\rho$, the first and second derivatives are $O(mg_s)$ and $O((mg_s)^2)$, respectively. The orthonormal bulk curvature is consequently $O((mg_s)^2)$ in the smeared solution.

\section{Vacuum counting and existence of the BPS walls}
\label{app:count}

\subsection{Counting vacua for small splittings of the six equal fluxes}

We first show why the splitting in Section~\ref{sec:sixwalls} gives precisely one $A$ and six $B_j$. We keep $n_7=6$ and allow the six negative coefficients to vary in the range
\begin{equation}
  0.95\leq -n_j\leq1.05,\qquad \sum_{j=1}^6 n_j=-6 .
  \label{eq:splitbox}
\end{equation}
Since $\sum_i n_i=0$, the four-form flux does not contribute to the D2 tadpole. For rational $n_i$ we choose $N$ to be a common multiple of their denominators so that $Nn_i\in\mathbb Z$ for all $i$.

For fixed fluxes in \eqref{eq:splitbox} the two roots for $j=1,\ldots,6$ and the positive root for the seventh cycle are
\begin{equation}
 t_j^\pm=\frac{b\pm\sqrt{b^2-16|n_j|a}}{4|n_j|}
 \quad(j\leq6),\qquad
 t_7=\frac{\sqrt{b^2+16n_7a}-b}{4n_7}.
 \label{eq:splitroots}
\end{equation}
Substituting these expressions into $\sum_i n_it_i=-2b$, we obtain
\begin{equation}
 \sum_{j=1}^6(\pm)_j\sqrt{1-\frac{16|n_j|a}{b^2}}-\sqrt{1+\frac{16n_7a}{b^2}}=1 ,
 \qquad 0<\frac{16a}{b^2}\leq\frac{1}{\max_{j\leq6}|n_j|}.
 \label{eq:splitcondition}
\end{equation}
Reality of the six square roots gives the upper bound. For each solution $\prod_i t_i=1$ fixes $b=[\prod_i(t_i/b)]^{-1/7}$ and hence $a$. As in Section~\ref{sec:sixwalls}, all plus signs give $A$ and a single minus sign on cycle $j$ gives $B_j$.

The choice of all plus signs maximises the left-hand side at fixed $16a/b^2$. Moreover $\sum_j|n_j|=6$, so splitting the fluxes preserves the average of the six arguments of the square roots but can only lower the average of their square roots.\footnote{This is Jensen's inequality for the square root. The square of the average of the six square roots cannot exceed the average of their squares, since their variance is non-negative. The latter average is $1-16a/b^2$, with equality in the bound only for equal fluxes.} Supersymmetry therefore requires
\begin{equation}
 \label{eq:jensenbound}
 1\leq\sum_j\sqrt{1-\frac{16|n_j|a}{b^2}}-\sqrt{1+\frac{96a}{b^2}}
 \leq 6\sqrt{1-\frac{16a}{b^2}}-\sqrt{1+\frac{96a}{b^2}}\,.
\end{equation}
The right-hand side decreases monotonically with $16a/b^2$ and equals unity precisely at the symmetric vacuum $A$ of Section~\ref{sec:extrema}. Thus the equal-flux solution sets an upper bound on $16a/b^2$ for \emph{every} supersymmetric vacuum in \eqref{eq:splitbox},
\begin{equation}
 0<\frac{16a}{b^2}\leq\frac{16a_A}{b_A^2}=\frac{40-4\sqrt{2}}{49}\simeq0.70088\,.
\end{equation}
Only the symmetric vacuum at equal flux saturates the bound. For counting the solutions it suffices to use the weaker bound $16a/b^2<3/4$, which ensures that the two roots in \eqref{eq:splitroots} remain distinct throughout \eqref{eq:splitbox}.

For $A$, the left-hand side of \eqref{eq:splitcondition} decreases from $5$ to below unity on $0\leq16a/b^2\leq3/4$ and hence crosses unity exactly once. For $B_j$ it starts at $3$ and again ends below unity. Only the term involving $n_j$ can increase. Its derivative with respect to $16a/b^2$ is bounded above by $1.05/(2\sqrt{1-1.05\times3/4})$, while each of the other five terms contributes at most $-0.95/2$. Even omitting the negative contribution of the seventh cycle, the derivative of the full expression is bounded above by
\begin{equation}
 -\frac{5\times0.95}{2}+\frac{1.05}{2\sqrt{1-1.05\times 3/4}}<0\,.
\end{equation}
There is therefore precisely one solution for each $B_j$.

It remains to exclude two or more smaller roots. With two minus signs the left-hand side of \eqref{eq:splitcondition} tends to unity as $16a/b^2\to0$. For $a>0$ we need an upper bound on the four positive terms and a lower bound on the three square roots with negative signs. Using $1-16|n_j|a/b^2\leq\sqrt{1-16|n_j|a/b^2}\leq1-8|n_j|a/b^2$ and $\sqrt{1+96a/b^2}\geq1+24a/b^2$ on the interval above, we obtain the upper bound
\begin{equation}
 4\left(1-0.95\,\frac{8a}{b^2}\right)
 -2\left(1-1.05\,\frac{16a}{b^2}\right)
 -\left(1+\frac{24a}{b^2}\right)
 =1-1.30\,\frac{16a}{b^2}<1\,.
\end{equation}
Each additional minus sign lowers the sum further. Thus only $A$ and the six $B_j$ remain. Since each of the seven sign assignments gives a simple root of \eqref{eq:splitcondition}, their moduli vary smoothly with the flux ratios.

For completeness, the variation of the central charge at fixed $m,h,f$ follows directly from $\partial_I W=0$ and \eqref{eq:wstar},
\begin{equation}
 d\log c=-d\log W_*=-\frac{2}{b}\sum_i t_i\,dn_i\,.
 \label{eq:splitc}
\end{equation}
For $dn_k=-dn_j$ with the other fluxes fixed, this gives the variation in Section~\ref{sec:sixwalls}. Rationalising \eqref{eq:splitroots} gives $t_j^-<4a/b<t_k^+$ at $B_j$. Hence $n_j<n_k$ implies $c_{B_j}<c_{B_k}$ throughout \eqref{eq:splitbox}. Equality for $n_j=n_k$ follows from permutation symmetry of the scalar equations, which need not be a symmetry of the compactification.

\subsection{A further supersymmetric vacuum at unequal fluxes}

The flux choice $n=(-2,-1,-1,-1,-1,-1,7)$ considered in Ref.~\cite{Farakos:2020phe} lies outside \eqref{eq:splitbox}. The initial search left open whether these fluxes admit a supersymmetric AdS$_3$ vacuum. Although $n_2=\cdots=n_6$, the five volumes can take different roots. Choosing $t_j=t_j^+$ for $j=1,\ldots,5$ and $t_6=t_6^-$ gives
\begin{equation}
 \sqrt{1-\frac{32a}{b^2}}+3\sqrt{1-\frac{16a}{b^2}}-\sqrt{1+\frac{112a}{b^2}}=1,
 \qquad 0<\frac{16a}{b^2}\leq\frac12 .
 \label{eq:ftvrunequal}
\end{equation}
As $16a/b^2$ increases from $0$ to $1/2$, the left-hand side decreases strictly from $3$ to $0$. There is thus a unique solution for this choice of roots. Using $\prod_i t_i=1$, we obtain
\begin{equation}
\begin{aligned}
 \frac{16a}{b^2}&\simeq0.369358942,\qquad a\simeq0.580291720,\qquad b\simeq5.013706067,\\
 t_1&\simeq0.94706252,\quad t_2=\cdots=t_5\simeq2.24880901,\\
 t_6&\simeq0.25804402,\quad t_7\simeq0.15999900 .
\end{aligned}
\end{equation}
The reduced scalar equations admit only this solution up to permutations of $t_2,\ldots,t_6$.\footnote{If all five take the larger root, the left-hand side is at least $2\sqrt{1-16a/b^2}-\sqrt{1-32a/b^2}>1$, since $\sqrt{1+112a/b^2}\leq3\sqrt{1-16a/b^2}$ and the square root is strictly concave. If at least two take the smaller root, it is at most $\sqrt{1-32a/b^2}+\sqrt{1-16a/b^2}-\sqrt{1+112a/b^2}<1$. For one smaller root and $t_1=t_1^-$, it is below one since $\sqrt{1-32a/b^2}+\sqrt{1+112a/b^2}\geq2$ by concavity.} The five choices of $j$ for which $t_j=t_j^-$ give the same central charge and the same mass spectrum for the eight scalars, but fall into two geometric classes. Indeed, the fluxes distinguish $I_1$ and $I_7$, and $I_5$ is the only other triple containing their common direction $2$ in \eqref{eq:appPhi}. Signed coordinate permutations preserving $\Phi$ and the fluxes relate the choices $j=2,3,4,6$. Using Appendix~\ref{app:spinTwo}, we find one longest circle with $R_{\max}/R\simeq3.37232$ in these cases, whereas for $j=5$ two circles share the largest length, $R_{\max}/R\simeq2.18848$.

Substituting the unrounded values into \eqref{eq:sumst} and \eqref{eq:cyclequadratic} verifies $\partial_I W=0$ for all eight fields. The solution also satisfies the ten-dimensional supersymmetry conditions in eqs.~(3.18)--(3.20) of Ref.~\cite{VanHemelryck}, with $\mu=-mg_s/4$ and $f_A^i+f_B^i=-fn_i$ in the conventions of that reference. Since $\sum_i n_i=0$ and all seven $t_i$ are independent of $N$, we have $m_{\rm KK}^{(s)}L_s\propto N^{1/2}$ at fixed source charge. In Ref.~\cite{FMT} the seventh three-form flux vanishes and the four-form fluxes are $(-f,-f,-f,-f,-f,5f,-q)$.

\subsection{A continuation criterion for the BPS equations}
\label{app:continuation}

We now give a common existence argument for the walls of Sections~\ref{sec:flow}, \ref{sec:loss} and~\ref{sec:candidate}. We vary the flux ratios as parameters in the BPS equations to establish a connection at the physical fluxes, which are constant along the wall.

To control both ends of a complete trajectory we use the gradient form of \eqref{eq:orientedcycleflow}. Consider
\begin{equation}
 V=\frac{3b^2}{8a}-\frac b2\sum_i\frac1{t_i}
 +\sum_i\left[\frac{a}{2t_i^2}+n_i\log\frac{t_i}{\sqrt a}\right].
 \label{eq:periodlyapunov}
\end{equation}
Differentiating $V$ along the wall and using \eqref{eq:orientedcycleflow}, we obtain
\begin{equation}
 V'=\frac{R^{11}}{fg_s^3\sqrt a}
 \left\{\frac b{2\sqrt a}\left[\left(\log\frac b{\sqrt a}\right)'\right]^2
 +\sum_i\frac{\sqrt a}{t_i}\left[\left(\log\frac{\sqrt a}{t_i}\right)'\right]^2\right\}.
 \label{eq:perioddissipation}
\end{equation}
We retain all seven terms even when some cycle volumes coincide. Thus $V$ increases strictly along any nonconstant trajectory. Each complete orbit in a compact positive region with finitely many stationary points tends to a stationary point as $\rho\to\pm\infty$, since each limit set is connected and $V'$ vanishes on it.

Suppose that, over a compact parameter interval, the stationary values of $b/(2\sqrt a)$ in the chosen region are uniformly bounded. In our applications the nonzero $|n_i|$ are also bounded above and away from zero on this interval. Choose $T$ larger than all these stationary values and sufficiently large that the roots $(T\pm\sqrt{T^2+4n_i})/2$ are real. For any complete orbit with these critical limits, \eqref{eq:wallmaximum} gives $b/(2\sqrt a)<T$. For $n_i<0$ the two roots at $T$ bound $\sqrt a/t_i$ throughout the orbit, by the same crossing argument as in Appendix~\ref{app:trajectorybound}. For $n_i>0$ the upper root gives the upper bound, and $\sqrt a/t_i\geq\sqrt{n_i}$ since the derivative is negative at equality and the endpoint values lie above it. At every minimum of $b/\sqrt a$ or at a limiting vacuum, $3b/(2\sqrt a)=\sum_i\sqrt a/t_i$. These estimates bound $b/\sqrt a$ and each $\sqrt a/t_i$ above and away from zero. We may consequently choose a single compact box slightly larger than these bounds. If the application imposes additional inequalities, we check that a complete orbit confined to the box cannot touch their equality faces. Every complete orbit in the resulting \emph{isolating neighbourhood} therefore lies in its interior.

Suppose that at one end of the deformation there is no vacuum in this neighbourhood. By \eqref{eq:perioddissipation} it then contains no complete orbit. If at the physical fluxes there are precisely two hyperbolic vacua in the same neighbourhood, continuation implies that there must also be a nonconstant complete orbit.\footnote{The reduced homology of the Conley index is invariant under continuation and vanishes for the empty invariant set~\cite{Conley1978,Salamon1985}. Each hyperbolic vacuum has the index of a pointed sphere in its unstable dimension. The two vacua alone would therefore give a nonzero direct sum of reduced homology groups.}

Since $V$ increases strictly along this orbit, its two limits must be distinct vacua. The ordering of the central charges then fixes the direction of the flow by \eqref{eq:bps}.

\subsection{Existence of the six split-flux walls}
\label{app:splitwall}

For each $B_j\to A$ in Section~\ref{sec:sixwalls} we require $t_i\geq\sqrt a$ on the other five negative-flux cycles. This selects the larger volumes on these cycles. Starting from \eqref{eq:splitbox}, we increase $|n_j|$ to $16$ with the other flux ratios fixed, so $\sum_i n_i\leq0$ and $n_7=6$ throughout.

At the minimum of $b/(2\sqrt a)$ along a complete trajectory, including its limiting vacua, \eqref{eq:orientedcycleflow} gives $\sum_i2a/(bt_i)=3$ and $\sum_i(2a/(bt_i))^2\leq3+(4a/b^2)\sum_i n_i\leq3$. Applying Cauchy--Schwarz to the first six cycles there, we obtain
\begin{equation}
 \left(\frac{2a}{bt_7}\right)^2+\frac16\left(3-\frac{2a}{bt_7}\right)^2\leq3,\qquad
 \frac{2a}{bt_7}\leq\frac{3+6\sqrt2}{7}.
\end{equation}
At its own minimum, $\sqrt a/t_7$ takes the positive root in \eqref{eq:boundroots} with $n_7=6$. Since this root increases with $b/(2\sqrt a)$, we have everywhere
\begin{equation}
 2\frac{\sqrt a}{t_7}\geq\left(\frac{b}{2\sqrt a}\right)_{\!\min}
 +\sqrt{\left(\frac{b^2}{4a}\right)_{\!\min}+24}\,.
\end{equation}
Combining these inequalities at the minimum of $b/(2\sqrt a)$ gives $b/(2\sqrt a)>2.38$. On each of the five cycles, at $t_i=\sqrt a$ the first right-hand side of \eqref{eq:orientedcycleflow} is $1-b/(2\sqrt a)+|n_i|<0$ since $|n_i|\leq1.05$. A complete trajectory confined to $t_i\geq\sqrt a$ cannot reach equality. At a vacuum the two roots for each of these $t_i$ lie on opposite sides of $\sqrt a$.

At the physical fluxes this leaves only $A$ and $B_j$. Both are hyperbolic since the occupied roots are distinct and the two sign choices in \eqref{eq:splitcondition} give simple zeros. At $|n_j|=16$, reality requires $16a/b^2\leq1/16$. For either sign on cycle $j$, the left-hand side of \eqref{eq:splitcondition} minus unity is bounded below by
\begin{equation}
 5\sqrt{1-1.05/16}-2-\sqrt{1+6/16}>0 .
\end{equation}
Hence no vacuum remains. As $16a/b^2\to0$, the left-hand side minus unity tends to $4$ or $2$, uniformly over the whole range of $|n_j|$. Thus $b/\sqrt a$ is bounded above at every stationary point. At each value of $|n_j|$ the two equations are algebraic and neither holds identically, so there are only finitely many stationary points.

The common isolating neighbourhood of Appendix~\ref{app:continuation} therefore gives a connecting orbit for each $j$. Since a nonconstant gradient trajectory cannot join vacua of equal central charge, the ordering at equal flux extends by continuity to the whole connected region \eqref{eq:splitbox}. Thus each of the six flows runs from $B_j$ to $A$.

\subsection{The two vacua and the wall with unequal flux powers}
\label{app:anisordering}\label{app:neutralexist}

For the fluxes \eqref{eq:anisflux}, the two equations in \eqref{eq:anisroots} differ only in the choice of root for $t_1$. To compare their central charges at any fixed $0<\epsilon\leq1$, let us assign weights $1-\nu$ and $\nu$ to $t_1^+$ and $t_1^-$ in all sums, including $\sum_i\log t_i=0$. This interpolates between $A$ at $\nu=0$ and $B_1$ at $\nu=1$. The vacuum equation becomes
\begin{equation}
 (3-2\nu)\sqrt{1-16\epsilon a/b^2}+3\sqrt{1-16a/b^2}
 =1+\sqrt{1+48(1+\epsilon)a/b^2}.
\end{equation}
As $16a/b^2$ increases from zero to one, the left-hand side decreases strictly from above the right-hand side to below it. There is therefore a unique solution for each $0\leq\nu\leq1$.

Differentiating the volume constraint, we find that the weighted sum of $d\log t_i/d\nu$ is $\log(t_1^+/t_1^-)$. In differentiating $W_*$ the variations of $R$ and $g_s$ drop out by stationarity, while each $d\log t_i/d\nu$ enters the bracket in \eqref{eq:Wab} with coefficient $n_it_i-a/t_i=-b/2$. Including the explicit variation of the weights and using $t_1^+t_1^-=a/\epsilon$ gives
\begin{equation}
 \frac{d\log c}{d\nu}=\log\frac{t_1^+}{t_1^-}-\frac{4\epsilon}{b}(t_1^+-t_1^-)
 =\log\frac{t_1^+}{t_1^-}-2\frac{t_1^+-t_1^-}{t_1^++t_1^-}>0 .
\end{equation}
Indeed, by strict convexity the average of $1/t$ between the two roots exceeds its value at their midpoint. Thus $c_{B_1}>c_A$ for every $0<\epsilon\leq1$.

To establish the existence of the wall, we work in the invariant sector $t_2=t_3$, $t_4=t_5=t_6$ and increase $|n_1|$ from $\epsilon$ to $16$ at fixed $n_2,\ldots,n_7$. As in \eqref{eq:splitcondition}, the choice of sign in each term below is the choice of root for the corresponding volume,
\begin{equation}
 \pm\sqrt{1-16|n_1|a/b^2}\ \pm2\sqrt{1-16\epsilon a/b^2}
     \ \pm3\sqrt{1-16a/b^2}=1+\sqrt{1+16n_7a/b^2}.
\end{equation}
Only the first sign can be negative. With a minus sign for $t_4$, the left-hand side minus the right-hand side is strictly less than $2-3\sqrt{1-16a/b^2}-\sqrt{1+48a/b^2}\leq0$, where the last inequality follows by concavity for $0\leq16a/b^2\leq1$.
With a minus sign for $t_2$, using $|n_1|\geq\epsilon$ and $\epsilon\leq1$ bounds the difference by $2\sqrt{1-16a/b^2}-1-\sqrt{1+16n_7a/b^2}<0$. At $|n_1|=\epsilon$ we thus recover precisely \eqref{eq:anisroots}. Both solutions are simple and the two roots for each negative-flux cycle are distinct. Eliminating the cycle volumes therefore gives a nonsingular linearisation with real eigenvalues by the gradient form of \eqref{eq:orientedcycleflow}. Both vacua are hyperbolic in this sector.

At $|n_1|=16$ reality requires $0<16a/b^2\leq1/16$. For either choice of the first sign, the difference between the two sides is at least
\begin{equation}
 5\sqrt{15/16}-2-\sqrt{1+6/16}>0 .
\end{equation}
Hence no vacuum remains. As $16a/b^2\to0$, the two differences tend uniformly to $4$ and $2$, so $b/\sqrt a$ is bounded above at all stationary points. At each $|n_1|$ there are only finitely many such points since neither algebraic equation holds identically.

The compactness criterion of Appendix~\ref{app:continuation} now applies. $\sqrt a/t_7$ lies above $\sqrt{n_7}$, and each of the six negative coefficients has magnitude at least $\epsilon$ throughout the deformation. The stationary bound on $b/\sqrt a$ therefore gives a common positive isolating box.

At $|n_1|=16$ the invariant set is empty, while at $|n_1|=\epsilon$ the box contains precisely the two hyperbolic vacua. By Appendix~\ref{app:continuation} they are connected by a trajectory, oriented from $B_1$ to $A$ since $c_{B_1}>c_A$. The warp factor is regular as $W$ increases from its positive UV value. Thus the bounds \eqref{eq:uniformanis} apply to an existing wall at every physical flux in the sequence.

For $\epsilon=1$ we can restrict the entire deformation to $t_2=\cdots=t_6$. Relabelling the distinguished cycle from $1$ to $6$ gives the four-field wall of Section~\ref{sec:wallbvp}.

\subsection{Existence of the non-neutral wall at every flux}
\label{app:reversefold}

We follow the two vacua of Section~\ref{sec:candidate} as functions of $\epsilon$ and impose $\epsilon=1/k$ at the end. Since $t_1=t_2$, $t_3=t_5$ and $t_6=t_7$ at both ends, we work in this invariant sector and consider the region
\begin{equation}
 0<t_1\leq t_4\leq t_3\leq t_6\,.
\end{equation}
At $t_i=t_j$, \eqref{eq:riccati} gives $(t_i-t_j)'=(fg_s^3/R^{11})(n_i-n_j)t_i^2$, which is nonzero for each adjacent pair in this ordering. A trajectory contained in the region for all $\rho$ is therefore strictly ordered at every finite $\rho$.

\subsubsection*{The two critical points}
At a vacuum, the upper root of \eqref{eq:boundroots} decreases with $|n_i|$ and the lower root increases. Since $(|n_1|,|n_4|,|n_3|,|n_6|)=(5,10+\epsilon,9,1)$, the ordering requires the upper root for $\sqrt a/t_1$ and the lower roots for $\sqrt a/t_3$ and $\sqrt a/t_6$. It remains to fix the root for $t_4$. Dividing \eqref{eq:reverseroot} by $b$ and allowing either sign for this root, we obtain
\begin{equation}
 \begin{aligned}
 \pm\sqrt{1-16(10+\epsilon)a/b^2}&=D,\\
 D&=2\sqrt{1-144a/b^2}+2\sqrt{1-16a/b^2}-2\sqrt{1-80a/b^2}-1 .
 \end{aligned}
 \label{eq:reversefold}
\end{equation}
On $0\leq16a/b^2\leq1/10$, $D$ decreases and stays above $0.11$. Thus $\sqrt a/t_4$ takes the upper root, corresponding to the smaller $t_4$ as in Section~\ref{sec:candidate}. We can now solve for $\epsilon$ by squaring \eqref{eq:reversefold},
\begin{equation}
 \epsilon=\frac{1-D^2}{16a/b^2}-10 .
\end{equation}
To see why two vacua occur at the same flux, we show that $\epsilon$ has a single maximum as a function of $16a/b^2$. Expanding $D=1-\sum_{j\geq1}d_j(16a/b^2)^j$ gives $d_j=2|\binom{1/2}{j}|(9^j+1-5^j)$. The series converges throughout the interval. In the expansion of $\epsilon$ the linear and quadratic coefficients are $7/2$ and $35/4$, respectively. The coefficient of $(16a/b^2)^{n-1}$ is negative for all $n\geq4$, since
\begin{equation}
  2d_n-\sum_{j=1}^{n-1}d_jd_{n-j}<0\qquad(n\geq4).
\end{equation}
For $4\leq n\leq14$, direct substitution gives $\sum_jd_jd_{n-j}/(2d_n)>1.03$. For $n\geq15$, retain the first seven terms and their reflections. Using $d_{n-j}/d_n\geq 9^{-j}[1-(5/9)^8]$ for $1\leq j\leq7$, the ratio is bounded below by $[1-(5/9)^8]\sum_{j=1}^7d_j/9^j>1.019$. Thus the derivative of $\epsilon$ with respect to $16a/b^2$, divided by $16a/b^2$, decreases strictly. Since $\epsilon$ starts at zero with positive slope and equals $-10D^2<0$ at $16a/b^2=1/10$, it has a unique maximum $\epsilon_c=0.2302683321\ldots$ at $16a/b^2=0.07161672036\ldots$.

Thus for each $0<\epsilon<\epsilon_c$ there are precisely two vacua, both hyperbolic. Indeed $2n_it_i+b/2\ne0$ for each occupied root, and eliminating the four independent cycle volumes leaves a simple root of \eqref{eq:reversefold}. The linearisation therefore has no zero eigenvalue, and its eigenvalues are real by the gradient form of \eqref{eq:bps}. For $\epsilon>\epsilon_c$ there is no vacuum in this region.

\subsubsection*{The connection}
Fix $0<\delta<\epsilon_c$ and vary $\epsilon$ over $[\delta,0.24]$. All ordered vacua have bounded $b/\sqrt a$ on this interval since $\epsilon\to0$ as $16a/b^2\to0$. The coefficient magnitudes are at least one. The bounds of Appendix~\ref{app:continuation} therefore supply a compact positive box containing every full orbit with these critical limits in its interior. Intersect it with the closed ordering above. The strict crossing at equality excludes full orbits on the additional faces. At $\epsilon=0.24$ the resulting neighbourhood has empty invariant set. At every $\delta\leq\epsilon<\epsilon_c$ it contains precisely the two hyperbolic stationary points, so it contains a connecting orbit by Appendix~\ref{app:continuation}. For each fixed $\epsilon$ the fields stay in a compact positive region and the solution is regular for all $\rho$.

To fix the orientation, \eqref{eq:splitc} gives $d\log c/d\epsilon=2t_4/b$ at fixed $f,m,h$. For the smaller root, $t_4/b=[1-\sqrt{1-16(10+\epsilon)a/b^2}]/[4(10+\epsilon)]$ increases with $a/b^2$ at fixed $\epsilon$. The central charges agree when the two vacua merge. Integrating back from $\epsilon_c$, we see that the vacuum with smaller $a/b^2$ has the larger central charge and is therefore the UV endpoint. Since $\delta$ was arbitrary, this proves the existence of a BPS wall in the three-dimensional truncation for every $\epsilon=1/k$ with $k\geq5$.

\section{Scalar fall-offs at the fixed-ratio endpoints}
\label{app:scalarboundary}

\subsection{The scalar spectrum}
\label{app:scalarspectrum}

Let us relate the fall-offs of Section~\ref{sec:wallbvp} to the dimensions of the operators at the two ends of the flow. At a supersymmetric vacuum $\partial_I W=0$ and $W_*=2/L$. The matrix governing the linearised BPS equations \eqref{eq:wallH} therefore reduces to $\mathcal H^I{}_J=L G^{IK}\partial_K\partial_J W|_*$. Differentiating the potential in \eqref{eq:action} twice, we find
\begin{equation}
 L^2G^{IK}\partial_K\partial_J U\big|_*=(\mathcal H^2-2\mathcal H)^I{}_J\,.
\end{equation}
Thus the same eigenvectors diagonalise the linearised flow and the scalar mass matrix. For an eigenvalue $\lambda$ of $\mathcal H$, the AdS$_3$ relation $m^2L^2=\Delta(\Delta-2)$ gives, in standard quantisation,
\begin{equation}
 m_\lambda^2L^2=\lambda(\lambda-2)\,,\qquad \Delta_+=1+|1-\lambda|\,.
 \label{eq:spectrum-mass}
\end{equation}
The two powers $\lambda$ and $2-\lambda$ give the same mass, but the BPS equations select the fall-off $e^{-\lambda A}$.

Table~\ref{tab:scalar-spectrum} gives the resulting spectrum. The degeneracies have a simple geometric origin. At $A$ the first six cycles have equal volume, so there are five independent fluctuations of their relative volumes. At $B$ only five cycles remain equal, leaving four such fluctuations. For $\sum_i n_i=0$ the eight masses obey the same sum rule at both vacua, $\sum_\lambda m_\lambda^2L^2=80$.

\begin{table}[!htbp]
 \centering
 \begin{tabular}{c r r r c}
  \hline
  Extremum & $\lambda$ & $m_\lambda^2L^2$ & $\Delta_+$ & Multiplicity\\
  \hline
  $A$ & $-1.885505$ & $ 7.326139$ & $3.885505$ & 1\\
  & $-1.093836$ & $ 3.384151$ & $3.093836$ & 5\\
  & $ 3.031778$ & $ 3.128123$ & $3.031778$ & 1\\
  & $ 8.322908$ & $52.624985$ & $8.322908$ & 1\\
  \hline
  $B$ & $-1.920377$ & $ 7.528603$ & $3.920377$ & 1\\
  & $-1.469593$ & $ 5.098891$ & $3.469593$ & 4\\
  & $ 0.720164$ & $-0.921692$ & $1.279836$ & 1\\
  & $ 2.913730$ & $ 2.662363$ & $2.913730$ & 1\\
  & $ 8.164856$ & $50.335163$ & $8.164856$ & 1\\
  \hline
 \end{tabular}
 \caption{The eight untwisted scalar modes at $A$ and $B$. For each eigenvalue of the linearised BPS equations we give the mass, the operator dimension in standard quantisation and the multiplicity. The dimensions at $A$ agree with the corrected spectrum in footnote~4 of Ref.~\cite{FMT}.}
 \label{tab:scalar-spectrum}
\end{table}

At $A$ all eight operators are irrelevant~\cite{Apers,FMT}. At $B$ there is precisely one relevant scalar operator in standard quantisation. Its bulk mass, $m^2L^2\simeq-0.921692$, satisfies the AdS$_3$ stability bound $m^2L^2\geq-1$ of Ref.~\cite{BF}, as follows also from $1+m_\lambda^2L^2=(\lambda-1)^2$. At both vacua the largest dimension satisfies the massive IIA bound $\Delta_{\max}\geq(20+4\sqrt{67})/7$ of Ref.~\cite{ACW}.

\subsection{The UV deformation and the approach to the IR}
\label{app:wallboundary}

At $B$ the relevant scalar $\chi$ has $-1<m^2L^2<0$, so both fall-offs are normalisable~\cite{KW}. In terms of the warp factor of Section~\ref{sec:wallbvp}, the UV expansion as $A\to+\infty$ reads
\begin{equation}
 \Delta_-\simeq0.72016368,\qquad \Delta_+\simeq1.27983632,
 \qquad \chi=J e^{-\Delta_- A}+v e^{-\Delta_+ A}+\cdots .
 \label{eq:spectrum-falloff}
\end{equation}
The wall leaves $B$ along the mode with $\lambda=\Delta_-$, so $J\neq0$. The BPS equations also fix $v=0$. Indeed, $\Delta_+$ is absent from the BPS spectrum at $B$ and lies below $2\Delta_-$.

The fermionic partner has $m_\psi L=\lambda-1/2=0.22016368\ldots$, so both of its fall-offs are normalisable as well. The two supersymmetric pairings of the scalar and fermion data allow the following interpretations~\cite{AmselMarolf}. In standard quantisation a constant $J$ sources a relevant scalar operator of dimension $\Delta_+$, the supersymmetry descendant of a fermionic primary. In alternative quantisation the scalar is the primary of dimension $\Delta_-$ and the same slow fall-off describes a response. The bulk solution alone does not determine which boundary condition the microscopic CFT realises.

At the IR end, the sixth cycle approaches the common volume of the first five. We can determine the corresponding fall-off analytically. Since $t_1,t_6\to r$, we have $(t_1-t_6)/\log(t_1/t_6)\to r$. Using \eqref{eq:ordering} and $dA/d\rho=-W/2$ gives
\begin{equation}
 \lim_{A\to-\infty}\frac{1}{\log(t_1/t_6)}\frac{d}{dA}\log\frac{t_1}{t_6}
 =\frac{4r}{b_A}\left(1-\frac{a_A}{r^2}\right)
 =2-\frac{8a_A}{b_A r}
 =\frac{2+4\sqrt2}{7}=1.093836\ldots .
 \label{eq:spectrum-IR}
\end{equation}
Thus $\log(t_1/t_6)$ decays as $e^{-\lambda A}$ with $\lambda=-1.093836\ldots$, in agreement with Appendix~\ref{app:originalwall}. Its amplitude is nonzero since the splitting is positive at finite $A$ and its logarithmic derivative approaches the limit exponentially. The lowest scalar dimension at $A$ in Table~\ref{tab:scalar-spectrum} is $\Delta_+\simeq3.031778$, but the associated BPS eigenvalue is positive and the corresponding mode grows towards the IR. The wall preserves $t_1=\cdots=t_5$ and singles out the sixth cycle. It therefore selects one linear combination of the five irrelevant operators of dimension $\Delta_+=3.093836\ldots$ at $A$.

\subsection{The spectrum from the cycle volumes}
\label{app:scalarcalc}

To compute the eigenvalues in \eqref{eq:wallH}, let us vary $a,b$ and the shape moduli $u_i=\log t_i$ of Section~\ref{sec:model}. For a single mode we have
\begin{equation}
 (\delta\log a,\delta\log b,\delta u_i)\propto e^{-\lambda A},\qquad \sum_i\delta u_i=0\,,
\end{equation}
where the constraint follows from $\prod_i t_i=1$. At the vacuum the right-hand sides of \eqref{eq:riccati} and \eqref{eq:bflow} vanish, so the variations of their overall prefactors drop out. Using $dA/d\rho=-W/2$ and \eqref{eq:wstar}, we obtain
\begin{equation}
 \begin{aligned}
 \left(\lambda+2-\frac{8a}{bt_i}\right)\left(\delta u_i-\frac12\delta\log a\right)&=2\delta\log b-\delta\log a\,,\\
 \lambda\left(\delta\log b-\frac12\delta\log a\right)&=6\,\delta\log\frac ba+\frac{4a}{b}\sum_i\frac{\delta u_i}{t_i}\,.
 \end{aligned}
 \label{eq:spectrum-hessian}
\end{equation}

Consider first fluctuations of the relative volumes of equal cycles. These leave $a$ and $b$ fixed. Since the corresponding $\delta u_i$ sum to zero, the weighted sum in the second equation vanishes as well. The first equation then gives
\begin{equation}
 \lambda=\frac{8a}{bt_i}-2\,.
\end{equation}
This explains the multiplicities in Table~\ref{tab:scalar-spectrum}. At $A$ the first six cycles have equal volume, giving five such modes. At $B$ only the first five remain equal, giving four.

For the remaining modes we sum the first line of \eqref{eq:spectrum-hessian} over $i$ and use the second line to eliminate $\sum_i\delta u_i/t_i$. With $a\sum_i t_i^{-1}=3b/2$ we find
\begin{equation}
 2(\lambda+1)\left(\delta\log b-\frac12\delta\log a\right)=-\frac72(\lambda+2)\,\delta\log a\,.
\end{equation}
Solving the first line for each $\delta u_i$ and imposing $\sum_i\delta u_i=0$ now gives a single equation for $\lambda$,
\begin{equation}
 (\lambda+2)\sum_i\frac{bt_i}{(\lambda+2)bt_i-8a}=\lambda+1\,.
 \label{eq:secular}
\end{equation}
Clearing the distinct denominators gives a cubic at $A$ and a quartic at $B$, accounting for the remaining three and four modes, respectively. The same equation gives the dimensions in Table~\ref{tab:network} when the fluxes are split.

As a check, taking the traces in \eqref{eq:spectrum-hessian} on the subspace $\sum_i\delta u_i=0$ gives $\mathrm{tr}\,\mathcal H=4$ and $\mathrm{tr}\,\mathcal H^2=40+(64a^2/b^2)\sum_i t_i^{-2}$. Dividing \eqref{eq:cyclequadratic} by $t_i^2$ and summing gives $a\sum_i t_i^{-2}=\sum_i n_i+3b^2/(4a)$. Hence
\begin{equation}
 {\rm tr}\,\mathcal H=4,\qquad
 {\rm tr}\,\mathcal H^2=88+\frac{64a}{b^2}\sum_i n_i .
 \label{eq:spectrum-traces}
\end{equation}
For $\sum_i n_i=0$, the sum of the eight masses squared in AdS units is therefore $\sum_\lambda m_\lambda^2L^2=88-2\times4=80$, including multiplicities.

\bibliographystyle{JHEP}
\bibliography{biblio}
\end{document}